\documentclass[twocolumn]{aastex7}
\usepackage{hyperref}
\usepackage{cases}
\usepackage{float}
\usepackage{graphicx}

\begin{document}

\title{Do K-Dwarfs Really Stop Spinning Down? Insights from Zeeman Doppler Imaging of Hyades Stars
}

\author[0000-0001-5180-2271]{Federica Chiti}
\affiliation{Institute for Astronomy,
University of Hawai‘i at Mānoa,
2680 Woodlawn Dr., Honolulu, HI 96822, USA}
\email{fchiti@hawaii.edu}

\author[0000-0002-4284-8638]{Jennifer L. van Saders}
\affiliation{Institute for Astronomy,
University of Hawai‘i at Mānoa,
2680 Woodlawn Dr., Honolulu, HI 96822, USA}
\email{jlvs@hawaii.edu}

\author[0000-0002-7549-7766]{Marc H. Pinsonneault}
\affiliation{Department of Astronomy, The Ohio State University, Columbus, OH 43210, USA}
\email{pinsonneault.1@osu.edu}

\author[0000-0002-6192-6494]{Klaus G. Strassmeier}
\affiliation{Leibniz-Institute for Astrophysics Potsdam (AIP), An der Sternwarte 16, D-14482 Potsdam, Germany}
\affiliation{Institute for Physics and Astronomy, University of Potsdam, D-14476 Potsdam, Germany}
\email{kstrassmeier@aip.de}

\author[0000-0002-0551-046X]{Ilya Ilyn}
\affiliation{Leibniz-Institute for Astrophysics Potsdam (AIP), An der Sternwarte 16, D-14482 Potsdam, Germany}
\email{ilyn@aip.de}

\author[0000-0003-3061-4591]{Oleg Kochukhov}
\affiliation{Department of Physics and Astronomy, Uppsala University, Box 524, SE-75120 Uppsala, Sweden}
\email{oleg.kochukhov@physics.uu.se}

\author[0000-0003-4034-0416]{Travis S. Metcalfe}
\affiliation{Center for Solar-Stellar Connections, WDRC, 9020 Brumm Trail, Golden, CO 80403, USA}
\email{travis@wdrc.org}

\author[0000-0002-8849-9816]{Lyra Cao}
\affiliation{Department of Physics and Astronomy, Vanderbilt University, Nashville, TN 37235, USA}
\email{lyra.cao@vanderbilt.edu}

\begin{abstract}
Cool stars lose angular momentum over their lifetimes through magnetized winds, producing a tight relationship between rotation period and age. At intermediate ages ($0.6$--$3$\,Gyr), however, K-dwarfs in open clusters show an apparent stalling in this spin-down, challenging the models gyrochronology depends on and exposing gaps in our understanding of angular momentum evolution in cool stars. Two hypotheses have been proposed: a large suppression in the surface braking torque or core-envelope recoupling. In this paper we present the first Zeeman Doppler Imaging (ZDI) maps of K-dwarfs in the stalling regime, reconstructed from LBT/PEPSI spectropolarimetry of Hyades stars. We find that dipole fields, the main drivers of magnetic braking, dominate the field morphology in all stars, including stalled K-dwarfs, with strengths that scale with Rossby number as expected. Stalled stars also show elevated starspot covering fractions, mirroring the enhanced activity previously reported in stalled Praesepe K-dwarfs. Combining ZDI-derived field strengths with X-ray-based mass-loss rates, we compute instantaneous braking torques that agree with standard model predictions across the full sample, including the stalling regime. We demonstrate that a low-torque explanation requires suppressing the torque by two to three orders of magnitude, unsupported by the data. Our results disfavor a suppressed braking torque as the cause of spin-down stalling, favoring a phenomenon related to internal angular momentum transport instead.
\end{abstract}

\keywords{\uat{\uat{Stellar evolution}{1599} --- Stellar magnetic fields}{1610} --- \uat{Stellar Rotation}{1629} ---\uat{Spectropolarimetry}{1973}}

\section{Introduction} \label{sec:intro}
Averaged over their lifetimes, hot stars ($>6200\,$K, $\gtrsim 1.3\,M_{\odot}$) rotate rapidly, while cool stars ($< 6200\,$K, $\lesssim 1.3\,M_{\odot}$) do not. The standard explanation---angular momentum loss from magnetized winds in stars cool enough to have a convection zone---has been known empirically and understood theoretically for more than sixty years \citep{Schatzman1962, Kraft1967, Skumanich1972, Weber1967, Kawaler1988}. Magnetized solar-like winds are efficient, despite low mass loss rates ($\dot{M}$), because the wind behaves as if it co-rotates with the stellar magnetic field ($B$) out to the Alfv\'{e}n radius ($R_A$), amplifying the torque. The angular momentum loss rate depends steeply on rotation rate, roughly as $\dot{J} \propto \Omega^3$ \citep{Kawaler1988}. This in turn collapses a wide range of initial rotation rates into a narrow range, over a timescale that depends on the angular momentum loss timescale \citep{Pinsonneault1989}. This predicted convergence is seen in open clusters, which exhibit tight slow-rotator sequences within a few hundred Myr near solar temperatures, but progressively later toward cooler stars \citep{Barnes2003}. This convergence makes rotation a reliable stellar clock---the basis of gyrochronology \citep{Barnes2003, Gallet2015}---and for K-type stars ($\sim$0.7--0.9\,$M_{\odot}$; $T_{\rm eff} \approx 3900$--$5200$\,K), the only age-dating technique capable of reaching precisions of order 10\% \citep{Epstein2014, Meibom2015, Bouma2023}. Realizing this potential requires knowing how the magnetic field strength and the mass-loss rate scale with stellar mass and rotation rate. These two quantities set $R_A$ and therefore the braking torque, yet neither can be measured directly, so both are traditionally inferred from indirect proxies.

There are many proxies of magnetism: \citet{Skumanich1972} found chromospheric Ca\,{\sc ii} emission declining with age alongside rotation, and coronal X-ray emission was also later found to correlate with rotation \citep{Pallavicini1981}. A unified picture emerged with the recognition that stars of different masses trace a single activity sequence as a function of Rossby number ${\rm Ro} = P_{\rm rot}/\tau_{\rm cz}$, where the convective overturn timescale $\tau_{\rm cz}$ encodes the mass dependence: activity saturates at low Ro and declines steeply toward solar values at high Ro \citep{Durney1978, Noyes1984, Pizzolato2003, Wright2011}, though the parameterization of the rotation-X-ray luminosity relation in terms of Ro has been questioned \citep{Reiners2014}. \citet{Cao2022} further showed that starspot covering fractions derived from APOGEE $H$-band spectra follow the same Rossby relationship. Because these proxies of magnetism appear to scale reasonably well with Rossby number, modern braking laws often use Rossby scalings for $B$ and $\dot{M}$ (via the observed scaling with X-ray luminosity). Such scalings better reproduce the rotational behavior across the Kraft break \citep{vanSaders2013}, the mass threshold above which stars lack a deep convective envelope and surface magnetic braking becomes inefficient. These braking prescriptions also typically treat the star as a solid body, assuming that internal angular momentum transport is instantaneous \citep[e.g.,][]{vanSaders2013}.

As photometric surveys extended to older clusters and lower stellar masses, a systematic failure of this picture emerged. While F and G dwarfs in the Hyades \citep[625\,Myr;][]{Perryman1998} spin down as expected, K-type Hyades rotate too rapidly relative to younger counterparts in M35 (150\,Myr) and M34 (220\,Myr) \citep{Meibom2009, Meibom2011}. Similarly, the K-dwarf rotational sequence of NGC\,6811 (1.0\,Gyr) is statistically indistinguishable from that of Praesepe (670\,Myr) \citep{Curtis2019}, and K-dwarfs in Ruprecht\,147 (2.5\,Gyr) show comparably stalled rotation while solar-type members evolve normally \citep{Curtis2020}. Only by the age of M67 ($\sim$4.0\,Gyr) do K-dwarfs appear to resume their expected spin-down trajectory \citep{Dungee2022}. This implied multi-Gyr pause, commonly referred to as spin-down stalling, sets in at progressively later ages and persists for progressively longer durations toward lower masses. Stalled K-dwarfs are not only rotationally anomalous: \citet{Cao2023} found that Praesepe K-dwarfs display starspot covering fractions significantly higher than predicted by the standard spot--Rossby relation \citep{Cao2022}. Younger Pleiades K-dwarfs at 125\,Myr show no such enhancement and older M67 K-dwarfs at $\sim$4\,Gyr appear essentially unspotted. 

Any successful explanation of spin-down stalling must therefore account for both the rotational and magnetic anomaly. This requires one of two scenarios: either the wind removes angular momentum less efficiently than standard braking predicts, or a reservoir of angular momentum in the stellar interior replenishes the surface fast enough to offset the surface loss. Which of these is physically possible depends on whether a star can sustain radial differential rotation between its radiative core and convective envelope, which in turn depends on how the timescale for internal angular momentum transport compares to the timescale on which the wind drains the envelope \citep{Spada2020}. During the pre-main sequence phase, stars are fully convective and rotate rigidly. As they contract, a radiative core develops at the expense of the envelope, absorbing envelope material along with its angular momentum \citep{Endal1981, MacGregor1991}. Therefore, stars arrive on the main-sequence with a rapidly rotating core that is decoupled from the envelope, which is being torqued down by magnetized winds. If the transport of angular momentum retained in the core is fast, e.g. via magnetic stresses from a Tayler--Spruit dynamo \citep{Spruit2002, Fuller2019}, the star rotates as a rigid body. With no differentially stored angular momentum available to draw on, spin-down stalling requires a genuine reduction in the surface braking torque. If instead transport is slow enough to sustain radial differential rotation, the rapidly rotating radiative core can act as a reservoir, supplying angular momentum to the convective envelope and temporarily counteracting surface spin-down without any modification to the magnetic braking torque itself. Early rotational models for solar-type stars suggested that internal angular momentum transport is rapid, establishing a short timescale for the radiative core and convective envelope to recouple into a rigid body \citep[$\sim 10$,Myr;][]{MacGregor1991}. This radial differential rotation was thought to be a transient phenomenon confined to early evolution, producing no observable signatures in older field populations \citep{MacGregor1991, Krishnamurthi1997}. However, open cluster photometry later revealed that this timescale is not universal. It depends strongly on stellar mass and initial rotation rate, with very slow implied transport rates in low-mass stars \citep{Denissenkov2010, Gallet2015, Lanzafame2015}.

These two pictures of the stellar interior map directly onto the two families of explanations for spin-down stalling. In the first, which follows if the interior enforces rigid rotation, the surface braking torque is suppressed. This could be achieved if the magnetic field was dominated by complex, higher-order magnetic field geometries \citep{Reville2015, Garraffo2015a, Garraffo2016, Garraffo2018}: higher-order modes reduce the magnetic lever arm and increase the fraction of closed field lines, lowering angular momentum loss efficiency. Since the dipole component remains the dominant contributor to the spin-down torque even when significant magnetic energy resides in higher-order modes \citep{See2019b}, this scenario requires both a more complex field morphology and a weakened dipole to suppress the torque sufficiently.

The second family of solutions follows if K-dwarfs can sustain radial differential rotation between their radiative cores and convective envelopes. In this case, spin-down stalling marks the onset of core-envelope recoupling rather than its completion, with substantial shear persisting through the stall and full recoupling happening only over the following Gyr \citep{Spada2020}.  How angular momentum is redistributed between the core and the envelope remains one of the least constrained ingredients of stellar evolution theory, and no single transport mechanism reproduces the internal rotation rates measured across the H-R diagram \citep{Aerts2019}. Two broad approaches are used to model it: two-zone models, in which the radiative core and convective envelope each rotate rigidly and exchange angular momentum over a coupling timescale \citep[$\tau_{\rm ce}$;][]{MacGregor1991, Denissenkov2010, Spada2020}, and diffusive formulations that solve for the internal angular velocity profile directly within stellar interior models \citep{Pinsonneault1989, Somers2016}. 

Applied to stalling, this second scenario requires no reduction in the surface braking torque \citep{Spada2020, MacGregor1991}. The residual radial shear may itself power an enhanced dynamo \citep{Bouvier1997}, accounting for the elevated starspot covering fractions observed in stalled K-dwarfs; \citet{Cao2023} find that shear alone is insufficient, and that overactivity requires large shear accompanied by ongoing transport from the core to the envelope. While this scenario broadly reproduces stalling in Praesepe and NGC\,6811, it struggles with older clusters \citep{Curtis2020, Chiti2024} and remains agnostic about the physical mechanism responsible for internal angular momentum transport \citep{Aerts2019}.

These two pictures make opposite predictions for the surface braking torque: suppressed if the interior enforces rigid rotation, unaffected or even increased if core-envelope decoupling operates instead. Direct measurement of the large-scale dipole field that governs the torque can therefore distinguish between them, which we perform in this paper using Zeeman Doppler Imaging \citep[ZDI;][]{Semel1989, Donati1997}. ZDI reconstructs the large-scale surface field geometry from time-resolved circular polarization spectra and has not previously been applied to any stellar population in the stalling regime: \citet{See2019a} compiled 85 stars with published ZDI maps spanning the relevant range of Rossby numbers, but none occupy the effective temperature ($T_{\rm eff} \sim 4000$--$4500$\,K) and rotation period ($P_{\rm rot} \sim 15$\,days) that characterize the overactive, stalling K-dwarf population. The Hyades cluster \citep[$625\pm50\,$Myr; ][]{Perryman1998}, coeval with Praesepe but three magnitudes closer, and therefore brighter, provides the first stellar population well-suited to this test.

The Hyades is a close \citep[$m-M=3.3\pm0.01\,$mag][]{Gaia2018} and exceptionally well-studied open cluster. Its age and observed rotation periods place its K-dwarfs within the spin-down stalling regime (see Section\,\ref{sec:data}). Its members are cleanly separated into single and binary systems, allowing us to select an unbiased single-star sample. Furthermore, they are sufficiently bright for the high signal-to-noise (S/N) spectropolarimetry \citep{Strassmeier2025} that robust ZDI mapping requires. Hyades members are further supported by an unusually complete ancillary dataset: well-characterized rotation period sequences \citep{Radick1987, Radick1995, Meibom2009, Meibom2011, Douglas2016, Douglas2019} and extensive activity-rotation studies spanning chromospheric, coronal, and X-ray diagnostics \citep{Stern1995, Douglas2014, Nunez2022, Nunez2024, Khamitov2025} provide the observational context needed to interpret their spin-down behavior. Inclusion in the LEOPARD starspot catalog \citep[][; Cao et al. in prep]{Cao2022, Cao2023} enables a direct test of whether the magnetic overactivity identified in Praesepe extends to this cluster.

In this paper, we present spot covering fractions and ZDI maps for Hyades members spanning $T_{\rm eff} \approx 3800$--$6000$\,K, representing the first direct characterization of large-scale magnetic field morphology in a stellar population undergoing spin-down stalling (a previous ZDI study of five Hyades stars by \citealt{Folsom2018} targeted hotter members with $T_{\rm eff} > 5000$\,K, outside the stalling regime). By combining these ZDI-derived magnetic field strengths with empirical mass-loss estimates, we calculate instantaneous surface braking torques to determine whether magnetic braking in stalled stars is suppressed or standard. 

The paper is organized as follows: Section~\ref{sec:data} presents our Hyades sample, including literature measurements, starspot covering fractions, X-ray-based mass-loss rates, and ZDI magnetic field reconstructions; Section~\ref{sec:braking} computes instantaneous braking torques from these ZDI maps and compares them to evolutionary torques from standard spin-down models; and Section~\ref{sec:discussion} discusses how these torques compare, addresses methodological caveats, and considers the implications for spin-down stalling mechanisms.

\section{Data Sample}\label{sec:data}

\subsection{Members and Literature Data}\label{subsec:lit_data}

Our sample includes 19 Hyades single stars from \citet{Strassmeier2025} spanning the $\approx4100$--$6000\,$K $T_{\rm eff}$ range. The original sample included two additional M-dwarfs, which we exclude in this analysis due to line asymmetries in the derived Stokes $I$ and $V$ that made the ZDI reconstruction challenging. These stars were observed during three observing seasons with the PEPSI spectropolarimeter mounted on the $2\times8.4$\,m Large Binocular Telescope (LBT). All but one\footnote{The star \texttt{[RSP2011]~68} was confirmed to be single based on the absence of variations in radial velocity \citep{Folsom2018}.} were confirmed as single by passing the four binary tests described in \citet{Douglas2019}: (1) the absolute velocity deviation of each member from the cluster median value is $<2$\,km\,s$^{-1}$; (2) the photometric deviation of each star from a fiducial cluster color-magnitude diagram (CMD) is $<0.375$\,mag; (3) it is not a known literature binary \citep[][ and references therein]{Douglas2016,Douglas2019}; (4) the Gaia DR2 radial velocity error is $<2$\,km\,s$^{-1}$. 

\begin{figure}
    \centering
    \includegraphics[width=\linewidth]{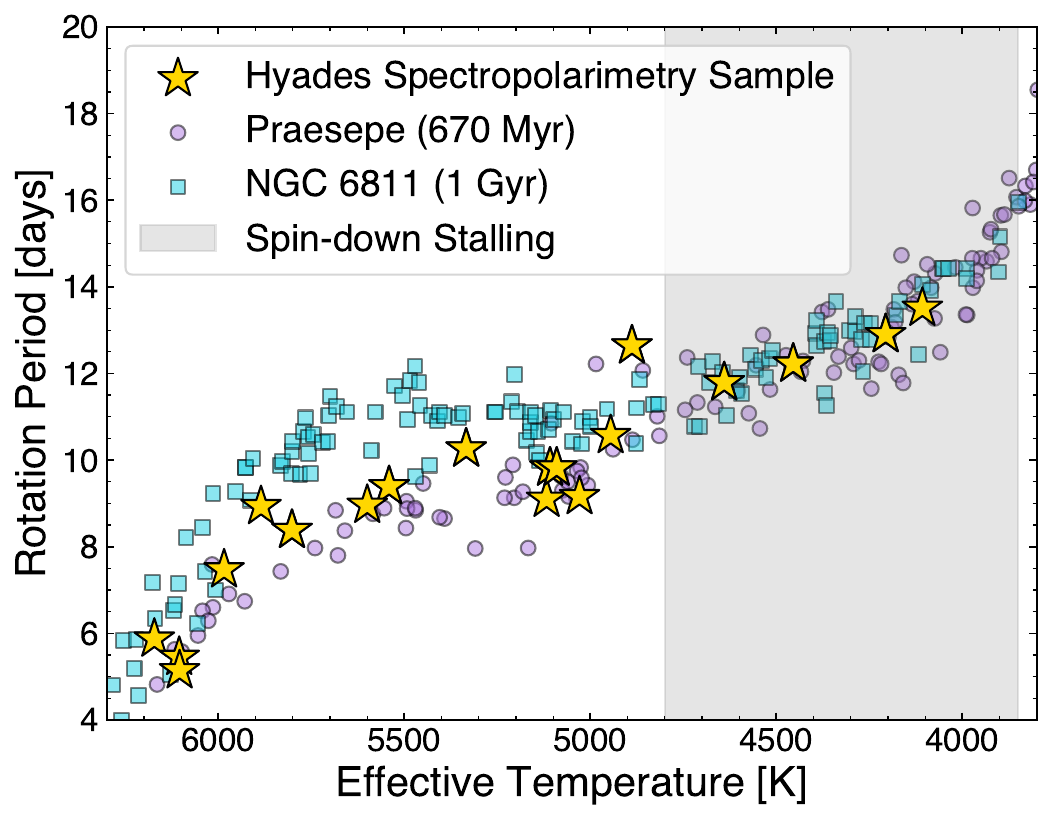}
    \caption{Our sample of single-star Hyades with spectropolarimetric time-series from \citet{Strassmeier2025} is shown against the rotational sequences of Praesepe and NGC\,6811 \citep[data from ][]{Curtis2020}.}
    \label{fig:clusters}
\end{figure}

We use the rotation periods reported in \citet{Strassmeier2025}, which are all of photometric origin and from \citet{Douglas2019}.\footnote{Except for the rotation period of \texttt{[RSP2011]~198}, which is from time-series spectropolarimetry \citep{Folsom2018}.} We derive effective temperatures using the Gaia DR3 $G_\mathrm{BP}-G_\mathrm{RP}$ color and the empirical color-temperature relation from \citet{Curtis2020}. The sample used in this work is shown in $P_{\rm rot}-T_{\rm eff}$ space in Figure~\ref{fig:clusters}, together with the coeval Praesepe cluster \citep[670 Myr, as determined from isochrone fitting;][]{Cummings2017} and NGC 6811 \citep[1.0 Gyr, derived from gyrochronology;][]{Curtis2019}. 

Rotational velocities ($v$\,sin$\,i$), needed for ZDI, are from \citet{Strassmeier2025} and were measured from the spectra using an autocorrelation function technique employing the large wavelength ranges available from the PEPSI spectropolarimeter. Typical errors are $\pm\,0.3\mathrm{\,km\,s^{-1}}$.

\subsection{Spots from APOGEE DR17 Spectroscopy}\label{subsec:spots_prop}
Using starspot measurements in the Praesepe open cluster, \citet{Cao2023} showed that stars in the stalling regime are characterized by strongly enhanced starspot covering fractions. Since the Hyades is coeval with Praesepe, we test whether the stalled K-dwarfs in the Hyades show the same overactivity pattern. 

\begin{figure}
    \centering
    \includegraphics[width=\linewidth]{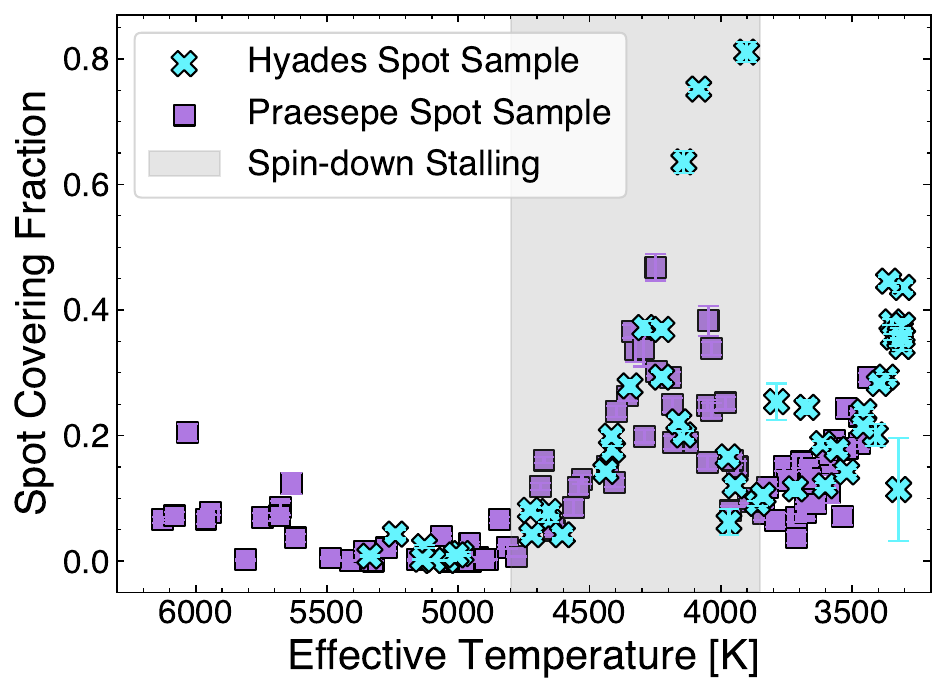}
    \caption{Spot covering fractions for Praesepe \citep{Cao2023} and Hyades as computed from APOGEE DR17 spectra. Stalled K-dwarfs exhibit elevated $f_{\rm spot}$ in both clusters.}
    \label{fig:spots}
\end{figure}

We crossmatch the single-star Hyades sequence with measured rotation periods \citep[165 stars in total; ][]{Douglas2016, Nunez2024} with the LEOPARD catalog---a catalog of dwarf starspot covering fractions derived from APOGEE DR17 high-resolution $H$-band spectra (Cao et al., in prep.) using the technique described in \citet{Cao2022, Cao2023}. Of these, 66 stars have APOGEE spectra; the remainder fall outside the APOGEE targeting footprint through DR20. To remove potential model grid-edge artifacts, we excluded sources with effective temperatures falling within 5\,K of 3000\,K, stars with $T_{\rm{eff}} \gtrsim 6000$\,K, and targets near $\log g \approx 5.5$. This leads to 53 single Hyads with a positive match within LEOPARD. As shown in Figure\,\ref{fig:spots}, Hyades K-dwarfs between $4000$ and $4440$\,K exhibit elevated spot covering fractions consistent with their Praesepe counterparts (Figure~\ref{fig:spots}). This confirms that the overactivity pattern identified by \citet{Cao2023} in the stalling regime in Praesepe extends to the Hyades and therefore, that this is a feature of K-type stars at this evolutionary stage. 

Among these 53 with measured spot properties, only 6 stars from our spectropolarimetry sample have measured spot covering fraction, $f_{\rm spot}$, and spot temperature contrast, $x_{\rm spot}$. For the remaining stars in our sample with no positive match, we assign spot properties via $T_{\rm eff}$ binning. We compute the weighted mean $f_{\rm spot}$ and $x_{\rm spot}$ in $100$\,K bins from the combined single stars in the Praesepe and Hyades LEOPARD sample (Figure~\ref{fig:spots}). Each star is then assigned the $(f_{\rm spot},\, x_{\rm spot})$ values of its $T_{\rm eff}$ bin.

\subsection{Stellar Properties from Models}\label{subsec:model_prop}
Mapping the magnetic field morphology through ZDI and computing braking torques requires knowing stellar properties such as the radius, the convective overturn timescale (and hence the Rossby number), and inclinations.
We determine these properties with the help of a grid of stellar models generated with the \texttt{YREC} stellar evolution code \citep{Pinsonneault2026}. We adopt Kurucz model atmospheres \citep{Kurucz1993}, OPAL opacities \citep{Iglesias1996}, and the OPAL equation of state \citep{Rogers1996, Rogers2002}. Our solar-calibrated model has $Z = 0.01877$, $X = 0.7083$, $\alpha_{\rm ML} = 1.94$, and ${\rm Ro}_{\odot} = 2.32$. Model grids for the cluster have initial $X = 0.69996$ and $Z =0.021799$, matching the cluster's mean metallicity of $[{\rm Fe/H}] = +0.13$ at Hyades age \citep{Heiter2014}.

As shown earlier in Section\,\ref{subsec:spots_prop}, some of the Hyades stars in our sample show significant spot covering fractions, $f_{\rm spot}$. Since starspots lower the effective temperature and inflate the stellar radius $R$ \citep{Somers2020}, elevated spot coverage also modifies the convective overturn timescale, $\tau_{cz}$, and consequently the Rossby number, ${\rm Ro} = P_{\rm rot}/\tau_{cz}$. Therefore, we derive stellar properties using nonrotating stellar models that account for the effect of stellar spots. We run models for masses between $0.30$ and $1.25\,M_{\odot}$ for each unique ($f_{\rm spot}$,\, $x_{\rm spot}$) pair in our sample, determined as described in Section~\ref{subsec:spots_prop}. Then, we interpolate $T_{\rm eff}$, $R$ and $\tau_{cz}$ as a function of age and evaluate all quantities at the age of the Hyades (we pick 625\,Myr, but these stellar properties essentially do not change on the main-sequence over the age range associated with this cluster). We then construct $T_{\rm eff}$--$R$ and $T_{\rm eff}$--$\tau_{cz}$ interpolators for all ($f_{\rm spot}$,\,$x_{\rm spot}$) pairs and evaluate them at the observed $T_{\rm eff}$ of each target, assigning each star the value of $R$ and $\tau_{cz}$ of a model with matching effective temperature and spot properties at Hyades age. The spot-corrected Rossby number is then computed with the observed period as ${\rm Ro} = P_{\rm rot}/\tau_{cz}$. We also construct an equivalent interpolator to determine the stellar mass, which we then use to compute surface gravities, $\log g$.

\begin{figure}
    \centering
    \includegraphics[width=\linewidth]{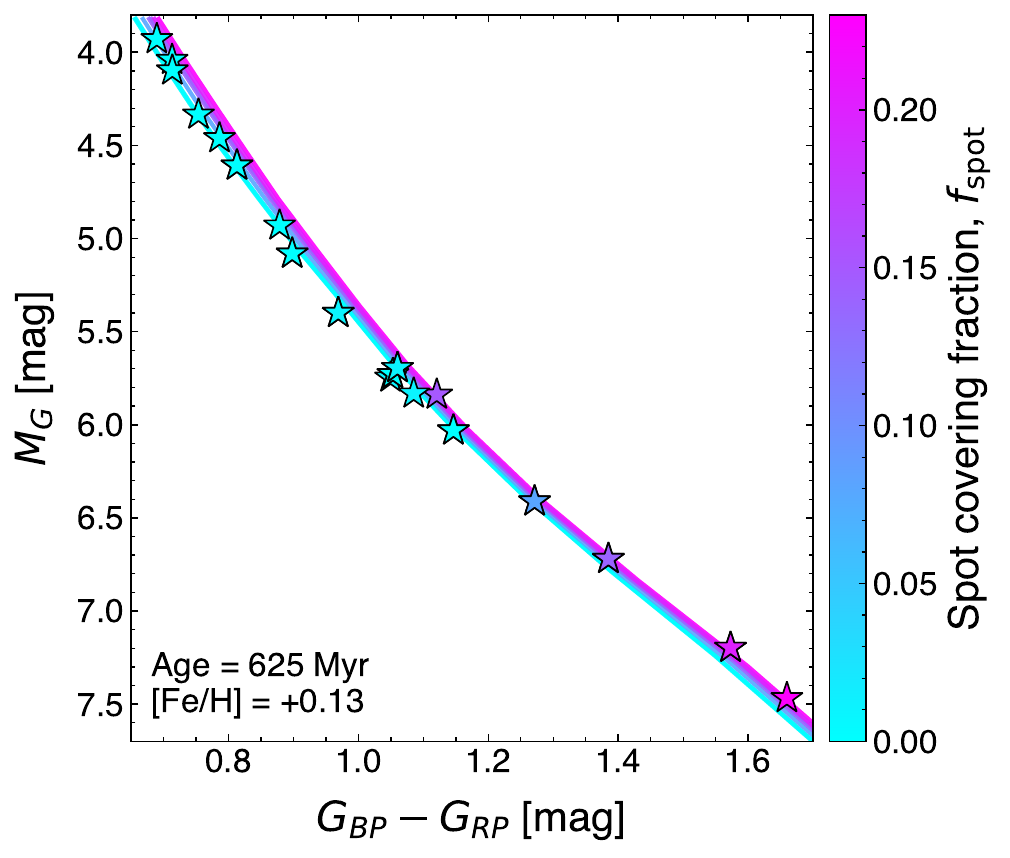}
    \caption{CMD of our Hyades sample and $\texttt{YREC}$ isochrones used to derive stellar radii and convective overturn timescales.}
    \label{cmd}
\end{figure}

A CMD of our models and data sample is shown in Figure~\ref{cmd}. The Gaia absolute magnitudes for stars in the sample were obtained from their Gaia DR3 apparent magnitudes and parallaxes, while the models' absolute G magnitudes were computed using the \texttt{YBC}\footnote{https://sec.center/YBC/index.html} database of stellar bolometric correction \citep[interstellar extinction: $A_V=0$ \citep{Reino2018}; filter sets: Gaia DR3; spectral library: ATLAS9 \& Phoenix \& COMARCS;][]{YBC}.

\subsection{X-ray Data \& Mass-Loss Rates}\label{subsec:mdot}
\begin{figure*}
    \centering
    \includegraphics[width=\linewidth]{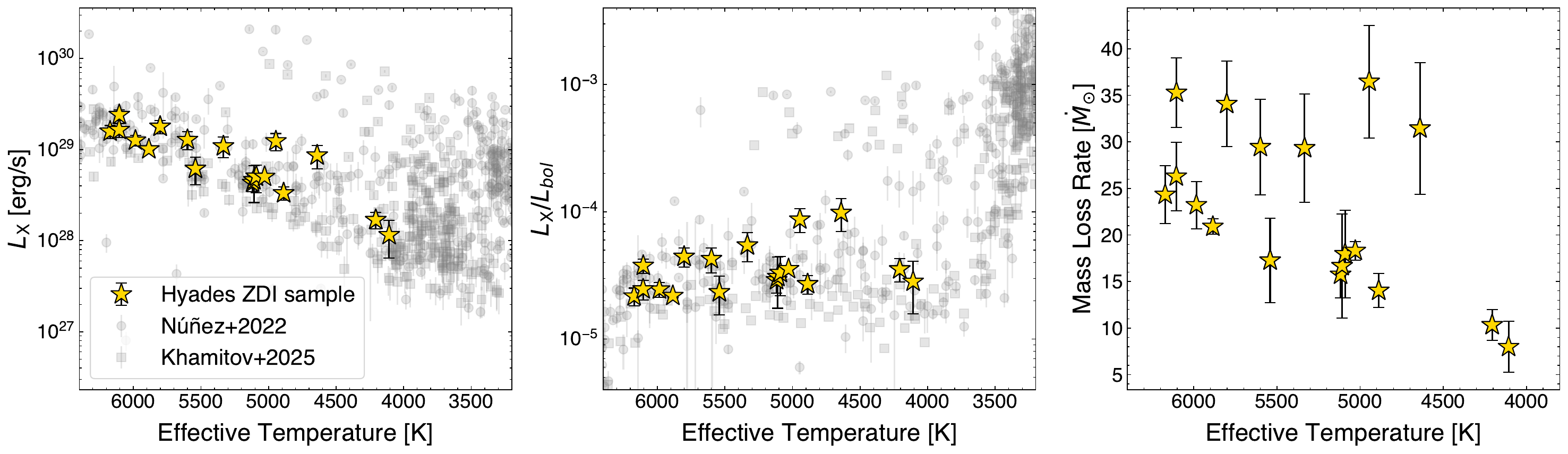}
    \caption{\textit{Left}: X-ray luminosities for our sample stars, derived from \citet{Nunez2022} fluxes and Gaia DR3 distances; other Hyads with X-ray detections from \citet{Nunez2022} and \citet{Khamitov2025} are shown in gray. \textit{Middle}: Ratio of X-ray to bolometric luminosity. For the \citet{Nunez2022} sample, we derive this ratio using our computed X-ray luminosities shown in the left panel; for \citet{Khamitov2025} sources, we adopt the ratio reported in their Table~1. \textit{Right}: Mass-loss rates derived from the X-ray--luminosity scaling of \citet{Wood2021}.}
    \label{fig:xray}
\end{figure*}
Computing the braking torques for our sample requires estimates of the rate of stellar mass loss, which carries angular momentum away from the stellar surface. Mass-loss rates cannot be directly measured for low-mass stars, so we estimate them from X-ray luminosity using the empirical scaling relation of \citet{Wood2021}. This relates $\dot{M}$ to the X-ray surface flux ($F_X$) as $\dot{M} \propto F_X^{0.77}$, where $F_X = L_X/(4\pi R^2)$. $L_X$ is the X-ray luminosity and $R$ is the stellar radius, which we derived from our spotted models (see Section~\ref{subsec:model_prop}).

Relating X-ray luminosity to mass loss is physically motivated: the winds of cool main-sequence stars originate in the corona, and coronal X-ray luminosity traces both the star's magnetic activity level and the amount of material heated to coronal temperatures. No correlation between mass-loss rate and X-ray flux is observed in the Sun over the solar activity cycle \citep{Cohen2011}, but across G-, K-, and M-type stars, mass-loss rate increases with X-ray flux, albeit with substantial scatter \citep{Wood2005, Wood2021}.

We collect X-ray data for our sample by crossmatching them with \citet{Nunez2022}, who consolidated X-ray detections from the R\"ontgen Satellite (ROSAT), the Chandra X-ray Observatory (Chandra), the Neil Gehrels Swift Observatory (Swift), and the X-ray Multi-Mirror Mission Newton (XMM) and used them to compute X-ray fluxes\footnote{Only one star, \texttt{[RSP2011]~571}, has no positive match in this catalog; we searched for it in the updated X-ray catalog of \citet{Nunez2024} and the eROSITA data of \citet{Khamitov2025} and found no match in either, and therefore exclude it from the braking torque analysis.}. We convert the X-ray fluxes ($f_X$) of our sample to X-ray luminosities using Gaia DR3 distances ($d$). Figure~\ref{fig:xray} shows the derived X-ray luminosities and their ratio to the bolometric luminosities provided by \citet{Nunez2022}. Error bars on $L_X$ are computed by propagating errors on $f_X$ and $d$. 

We anchor the $\dot{M}-F_X$ relation to solar values $F_{X,\odot} = 3.2 \times 10^4\,\mathrm{erg\,cm^{-2}\,s^{-1}}$, and $\dot{M}_\odot = 2 \times 10^{-14}\,M_\odot\,\mathrm{yr^{-1}}$ from \citet{Wood2021} and express all mass-loss rates in solar units. The resulting $\dot{M}$ are shown in Figure~\ref{fig:xray}. 

We propagate the uncertainties on $L_X$ and $R$ through the \citet{Wood2021} prescription to obtain the uncertainty on $\dot{M}$. The radius is a model output set by three observables: $T_{\rm eff}$, $f_{\rm spot}$, and $x_{\rm spot}$. Therefore, we estimate $\sigma_R$ by first-order error propagation. We interpolate the 625\,Myr stellar models to express $R$ as a smooth function of these three parameters, and differentiate this function at the observed parameters of each star. We adopt $\sigma_{T_{\rm eff}} = 50$\,K \citep{Curtis2020} and the sample medians $\sigma_{f_{\rm spot}} = 0.008$ and $\sigma_{x_{\rm spot}} = 0.005$. The median fractional uncertainty on $R$ is 1.5\%, and $T_{\rm eff}$ contributes more than 98\% of the variance for every star. We neglect the uncertainty introduced by the cluster age, because a $\pm50$\,Myr change alters the model radii by less than 0.3\%. The median fractional uncertainty on $\dot{M}$ is 16\%, and $L_X$ dominates the budget for all but the few stars with the most precise X-ray measurements.

Exploring alternative mass-loss prescriptions is beyond the scope of this paper and we defer it to future work.

\subsection{Large-scale magnetic fields from ZDI}\label{subsec:zdi_prop}

Although the mass loss rate is an important ingredient, the braking torque predominantly determined by the large-scale components of the stellar magnetic field \citep{See2017,See2018,See2019b}. Therefore, testing whether stalled stars carry torques suppressed relative to, or consistent with, standard expectations requires constraints on the field strength of such fields.

The large-scale magnetic field of a star can be reconstructed using Zeeman Doppler Imaging (ZDI), which is an inversion technique that iteratively fits a model of a star's surface to a time series of spectropolarimetric observational data. This technique relies on two physical effects. The first is the Zeeman effect, through which a magnetic field splits an atom's energy levels. This splitting separates a spectral line into polarized components, whose wavelength separation depends on the field strength, the line's magnetic sensitivity (its Land\'e factor), and its central wavelength. The second is the Doppler shift: stellar rotation shifts light from different surface regions into distinct wavelength bins. Combining these two effects over a full rotation cycle yields a surface map of the magnetic field.

ZDI relies on repeated, high S/N measurements of intensity (Stokes $I$) and polarization (linear: Stokes $Q,\,U$; circular: Stokes $V$) profiles as the star rotates, to achieve complete rotational phase coverage. Each Stokes parameter traces a different aspect of the field geometry: the Stokes $I$ profile shape is primarily sensitive to the field modulus, the Stokes $V$ amplitude traces the line-of-sight field component, and the Stokes $Q$ and $U$ parameters trace the transverse field strength and its orientation on the sky. Zeeman circular polarization, however, is up to 10$\times$ stronger than linear polarization and shows a simpler two-lobe morphology, compared to the three-lobe $Q/U$ signature \citep{Landi2004}. For this reason, as in the majority of ZDI studies, we rely on Stokes $V$ alone to reconstruct the magnetic field morphology.

\citet{Strassmeier2025} derived Stokes $I$ and $V$ profiles for the stars in our sample using the Least-Squares Deconvolution technique \citep[LSD;][]{Donati1997,Kochukhov2010}. LSD assumes that every spectral line shares a common profile shape, scaled by the line's relative strength. Under this assumption, the observed spectrum is the convolution of that common profile with a line mask, which lists the positions and relative strengths of selected atomic lines. Deconvolving the spectrum with the mask recovers the common profile as a mean line profile of Stokes $I$ and $V$ with much higher S/N than any individual line. We refer the reader to \citet{Strassmeier2025} for the full LSD procedure applied to the Hyades sample.

We reconstructed surface magnetic field maps for each star from these LSD profiles using the ZDI code \texttt{InversLSD} \citep{Kochukhov2014}, which fits synthetic Stokes profiles to the observed LSD time series. We divided the stellar surface into 1876 independent zones following the optimal sampling scheme of \citet{Piskunov2002}. For each zone, we computed synthetic local Stokes $I$ and $V$ profiles and integrated them over the visible disk at each rotational phase. We iterated this forward model against the observed LSD profiles until reaching a converged solution.

ZDI inversions are subject to a well-known degeneracy: many different surface field configurations can reproduce the same observed data equally well. We therefore require a regularization scheme, a constraint that selects the most physically plausible solution among this family of mathematically valid ones. We expressed the magnetic field as a spherical harmonic expansion, decomposing it into radial poloidal (harmonic coefficient $\alpha_{\ell m}$), horizontal poloidal ($\beta_{\ell m}$), and horizontal toroidal ($\gamma_{\ell m}$) components, where $\ell$ and $m$ denote the angular degree and azimuthal order of each mode, respectively \citep{Kochukhov2014}. Our regularization penalizes power in high-order modes through the function $\Lambda\Sigma_{\ell m}\ell^2(\alpha_{\ell m}^2+\beta_{\ell m}^2+\gamma_{\ell m}^2)$, favoring simpler, large-scale field geometries. We determined the regularization parameter $\Lambda$ iteratively, starting from a high value and reducing it progressively until further reductions no longer yielded a significant improvement in fit quality \citep{Kochukhov2017a}.

We truncated the spherical harmonic expansion at $\ell_{\mathrm{max}} = 5$ for slow rotators ($v\sin i < 5\,\mathrm{km\,s^{-1}}$), because sensitivity to small-scale magnetic structures is lost at these projected velocities \citep{Lehman2019}. For the faster rotators in our sample ($5\,\mathrm{km\,s^{-1}} < v\sin i < 10\,\mathrm{km\,s^{-1}}$), we tested expansions up to $\ell_{\mathrm{max}} = 8$ but found no significant differences in the recovered maps compared to $\ell_{\mathrm{max}} = 5$. We pre-computed local Stokes profiles using the Unno--Rachkovsky analytical solution to the polarized radiative transfer equation \citep{Landi1992}, covering field strengths from 0 to 200\,G in steps of 5\,G over grids of 15 limb angles and 15 field vector inclinations. Stellar parameters required for the ZDI modeling, including rotation period, radial velocity, and $v\sin i$, were adopted from Table~1 of \citet{Strassmeier2025}. We computed inclinations using the stellar radii derived from our spotted models in Section\,\ref{sec:data}. Limb-darkening coefficients were taken from \citet{Claret2011} using the $T_{\rm eff}$ and $\log g$ derived in Section\,\ref{subsec:model_prop}. We adopted a quadratic law computed with the least-squares method for the $V$ band. We assumed $Z=0$, the grid value closest to the Hyades $Z=+0.02$ at present age, and a microturbulent velocity of $1\,\mathrm{km\,s^{-1}}$ for all stars \citep{Strassmeier2025}. The central wavelength and effective Land\'e factor were set to reference values of 500\,nm and 1.2, respectively. For each star, we assigned each LSD profile a normalization weight equal to its S/N, as reported in \citet{Strassmeier2025}, divided by the median S/N of all profiles in the corresponding time series, so that profiles with above-average S/N were weighted more heavily in the ZDI inversion.

\begin{figure*}
    \centering
    \includegraphics[width=\linewidth]{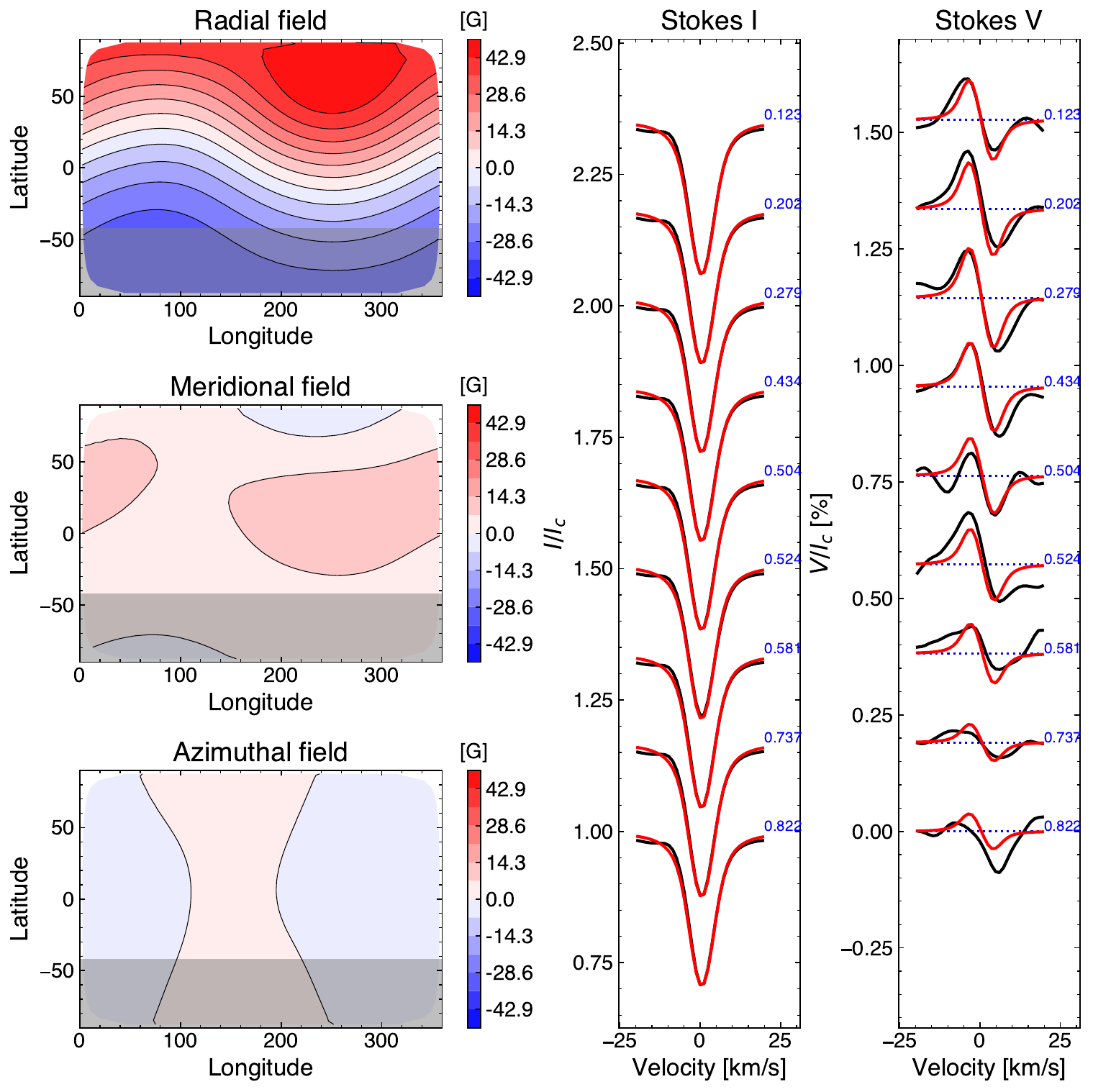}
    \caption{ZDI map of \texttt{[RSP2011]~409}. The three rectangular panels show the surface distributions of the radial, meridional, and azimuthal magnetic field components, with the color scale encoding field polarity and magnitude (in Gauss). The grey-shaded region at southern latitudes marks the portion of the stellar surface hidden from the observer due to the star's inclination angle. The two vertical panels on the right show the observed (black) and best-fit model (red) Stokes $I$ and $V$ profiles, shifted vertically for clarity; the rotational phase corresponding to each profile is labeled alongside it.}
    \label{fig:rsp409_map}
\end{figure*}

Figure~\ref{fig:rsp409_map} shows an example ZDI fit and map for \texttt{[RSP2011]~409}, and Appendix~\ref{app_sec:maps} presents these results for all stars in our sample. For 9 stars, two separate ZDI maps were reconstructed from observations spanning two seasons (2020 and 2022). We treat these seasonal maps as independent magnetic field measurements in subsequent analyses.

\begin{figure*}
    \centering
    \includegraphics[width=\linewidth]{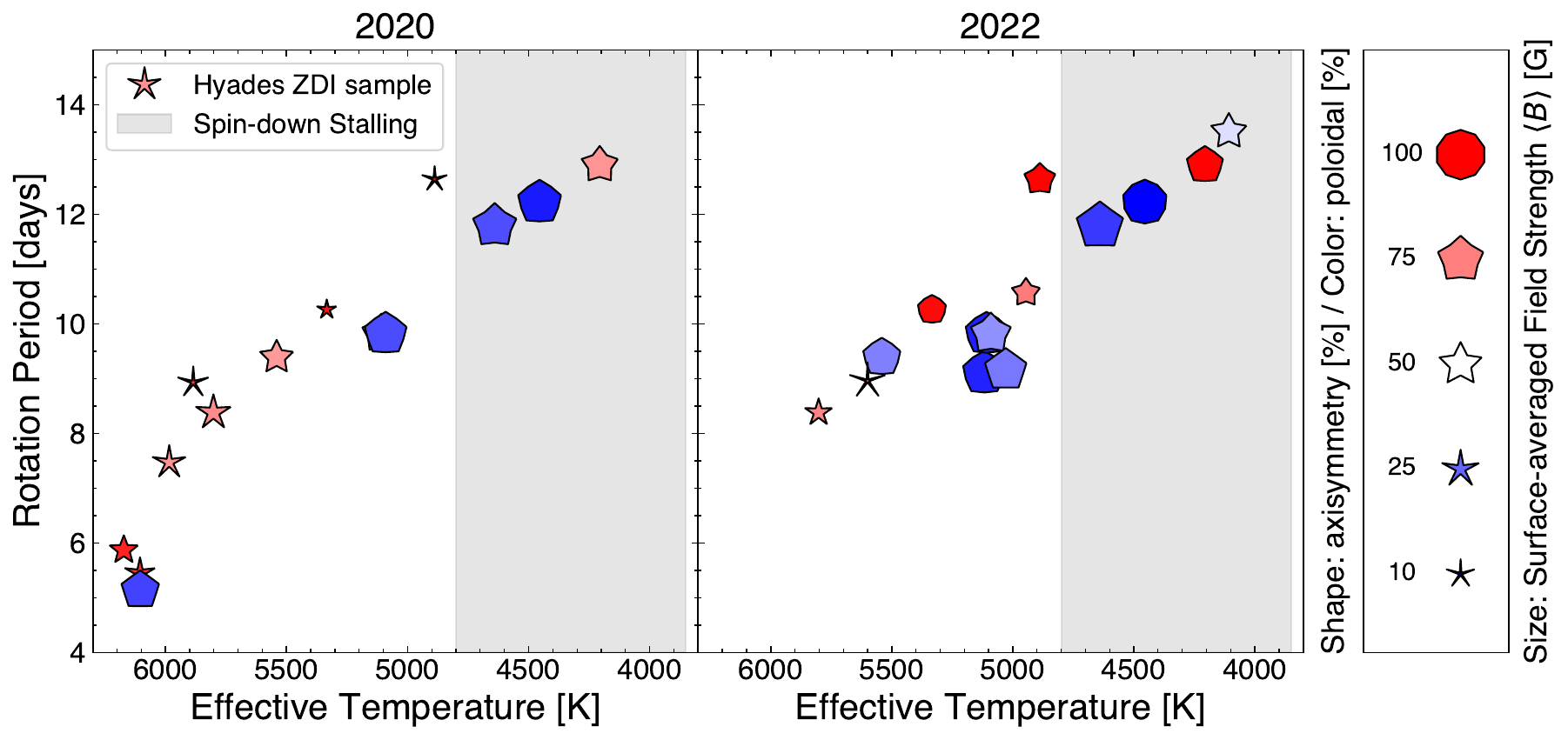}
    \caption{Large-scale magnetic field properties of Hyades stars from ZDI across two observing seasons. Marker aesthetics encode three parameters: size scales with surface-averaged field strength ($\langle B \rangle$), color maps the poloidal energy fraction (increasing from blue to red), and shape reflects the degree of axisymmetry (increasing from sharper to rounder). Stars with dual-season observations appear in both panels. The single legend scale applies to all three properties in their respective units.}
    \label{fig:confusogram}
\end{figure*}

\begin{figure}
    \centering
    \includegraphics[width=\linewidth]{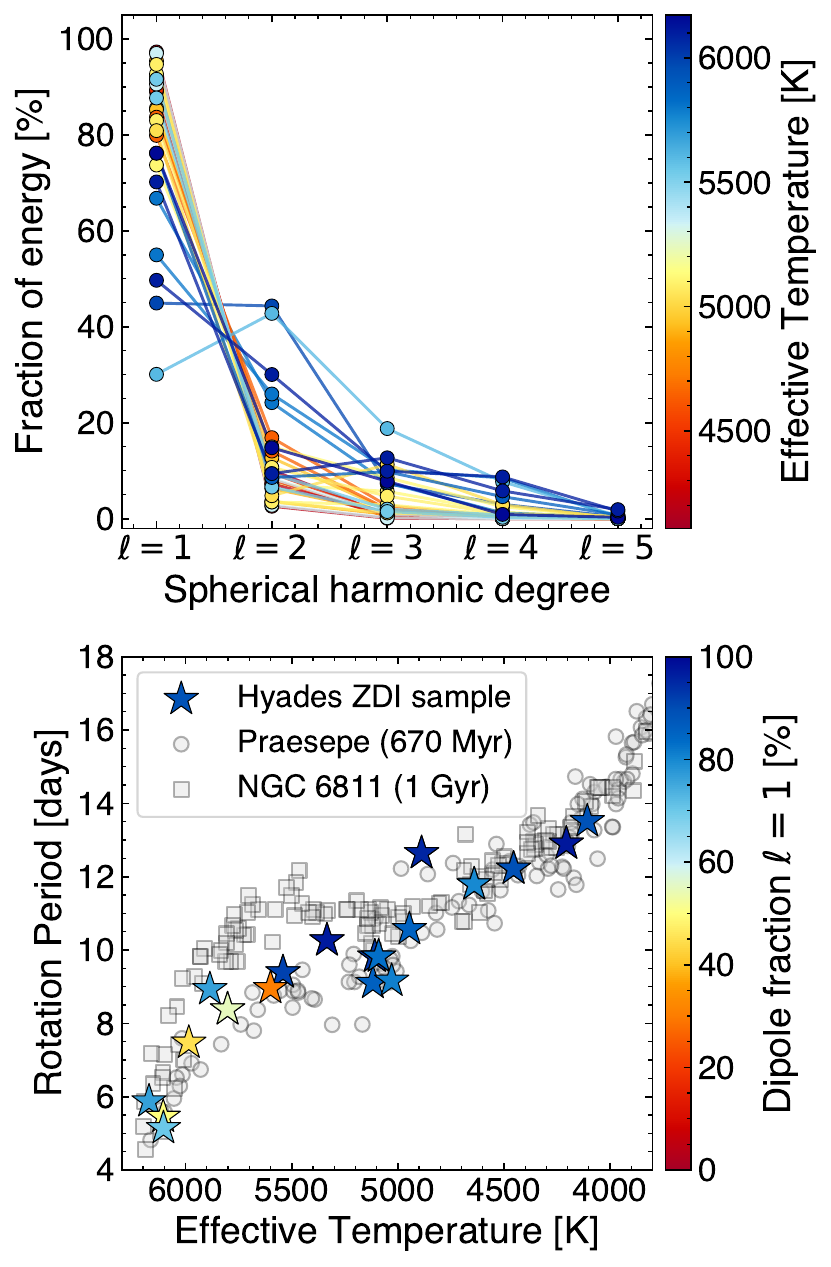}
    \caption{\textit{Top}: magnetic energy distribtion as a function of spherical harmonic degree as reconstructed from ZDI. \textit{Bottom}: K-dwarfs in the Hyades show majority of their magnetic energy stored in the dipole field component.}
    \label{fig:dipole_dominate}
\end{figure}

 The reconstructed magnetic field is decomposed into its poloidal and toroidal components following the spherical harmonic formalism of \citet{Donati2006,Kochukhov2014}. For each spherical harmonic degree $\ell$, the magnetic energy stored in the poloidal and toroidal components is computed by summing the squared field strengths over all surface elements and all azimuthal orders $m$, weighted by their respective surface areas. The total magnetic energy at each degree $\ell$ is then expressed as a fraction of the energy summed over all degrees and both components. Within each degree $\ell$, modes with $|m| = 0$ are strictly axisymmetric. These properties are illustrated in Figure~\ref{fig:confusogram}, which shows that K-dwarfs in the stalling regime have magnetic fields preferentially dominated by the toroidal components. In Figure~\ref{fig:dipole_dominate}, we show the distribution of magnetic energy in each spherical harmonic degree $\ell$. As evident from both panels, the dipole field dominates the magnetic energy budget for nearly all Hyades, especially those in the stalling regime. 

\begin{figure*}
    \centering
    \includegraphics[width=\linewidth]{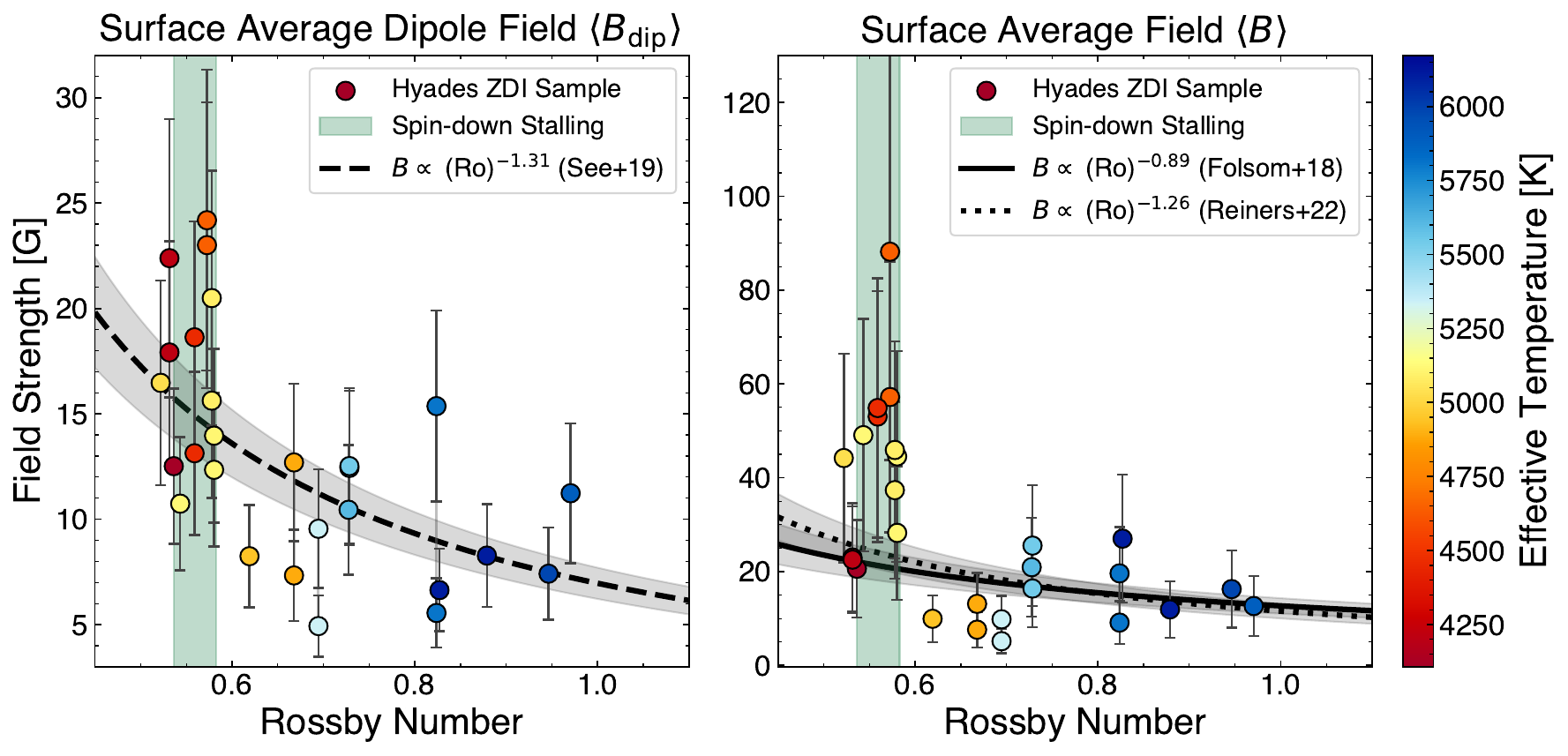}
    \caption{\textit{Left}: the surface-averaged dipole fields inferred from ZDI maps of the Hyades are consistent with a literature Rossby scaling. \textit{Right}: the surface-averaged magnetic field from ZDI is also consistent with literature Rossby scalings, except at Ro$<$0.6, which coincides with the stalling regime and where $\langle B\rangle$ appears elevated.}
    \label{fig:surf_av_fields}
\end{figure*}

To contextualize these field strengths against the broader ZDI literature, we compute the surface-averaged magnetic field, $\langle B \rangle$, as the area-weighted average of the unsigned large-scale field over the stellar surface, together with the surface-averaged unsigned field strengths of the dipole component, $\langle B_{\rm dip}\rangle$, defined as the area-weighted mean of the poloidal field magnitude for $\ell = 1$ using both the radial ($\alpha_{\ell m}$) and horizontal ($\beta_{\ell m}$) poloidal coefficients, following \citet{Folsom2018} and \citet{See2019a}. The results are shown in Figure~\ref{fig:surf_av_fields}.

The sample with its properties is provided in Table~\ref{tab:data} in Section~\ref{app_sec:data} of the Appendix. We also include the reconstructed ZDI maps for all stars in our sample in Section~\ref{app_sec:maps}.


\section{Braking Torque}\label{sec:braking}
The apparent stalling of spin-down in K-dwarfs at intermediate ages is well established. Whether a significant drop in the braking torque drives this stalling remains an open question. With our magnetic field measurements and mass-loss rate estimates in hand, we can now address it directly. In this Section, we compute instantaneous braking torques for the Hyads in our sample and compare them with predictions from standard braking models.

\subsection{Instantaneous Braking Torques of Hyads}\label{subsec:inst_torques}
The braking torque exerted by a magnetized stellar wind depends on how efficiently the wind removes angular momentum from the star, which in turn depends on the mass-loss rate and the geometry of the large-scale magnetic field: for the same field strength, a dipole field extends the wind's effective lever arm for the applied braking torque and increases angular momentum loss, while a more complex, closed field geometry shortens it \citep{Reville2015}. Capturing this dependence requires knowledge of the field geometry itself, not just its overall strength, which is precisely what our ZDI maps provide. 

We therefore compute the instantaneous braking torque with the \citet{Finley2018} prescription, which accounts for the dipolar, quadrupolar, and octupolar components reconstructed with ZDI. The torque takes the form
\begin{equation}\label{eq:torque}
\tau = \dot{M}\,\omega\,\langle R_{\rm A}\rangle^2,
\end{equation}
where $\dot{M}$ is the mass-loss rate, $\omega = 2\pi/P_{\rm rot}$ is the angular rotation frequency, and $\langle R_{\rm A}\rangle$ is the torque-averaged Alfv\'en radius, the lever arm for the spin-down torque \citep{Weber1967}.

The size of the Alfv\'en surface depends on the field strength at that surface, and a multipole of degree $\ell$ decays with distance as $r^{-[\ell+2]}$ \citep{Finley2017}. Close to the star, the combined field decays like an octupole. At intermediate distances, the field scales like the quadrupole. At large distances, only the dipole survives since it has the slowest decay. \citet{Finley2018} capture this sequence with a twice-broken power law,
\begin{numcases}{\frac{\langle R_{\rm A} \rangle}{R} = \max}
K_{\rm d} \left[ \mathcal{R}_{\rm d}^2 \, \Upsilon \right]^{m_{\rm d}}, \label{eq:2a} \\
K_{\rm q} \left[ \left( |\mathcal{R}_{\rm d}| + |\mathcal{R}_{\rm q}| \right)^2 \Upsilon \right]^{m_{\rm q}}, \label{eq:2b} \\
K_{\rm o} \left[ \left( |\mathcal{R}_{\rm d}| + |\mathcal{R}_{\rm q}| + |\mathcal{R}_{\rm o}| \right)^2 \Upsilon \right]^{m_{\rm o}}, \label{eq:2c}
\end{numcases}
in which each branch describes one regime and the maximum selects the regime that holds at the Alfv\'en surface. Here $\mathcal{R}_x = B_x/B_\star$ is the fraction of the field in component $x$, where $B_x$ is its polar strength and $B_\star = |B_{\rm d}| + |B_{\rm q}| + |B_{\rm o}|$, such that $\mathcal{R}_\mathrm{dip} + \mathcal{R}_\mathrm{quad} + \mathcal{R}_\mathrm{oct} = 1$ by construction. The wind magnetization $\Upsilon = B_\star^2 R^2/(\dot{M}\,v_{\rm esc})$ measures the field strength relative to the mass loss rate, with $v_{\rm esc} = \sqrt{2GM/R}$ the surface escape velocity of a star of mass $M$ and radius $R$. The stellar radius and mass are computed from the spotted YREC models described in Section~\ref{subsec:model_prop}. We adopt the coefficients that \citet{Finley2018} fit to their MHD wind simulations: $K_{\rm d} = 1.53$, $m_{\rm d} = 0.229$, $K_{\rm q} = 1.70$, $m_{\rm q} = 0.134$, $K_{\rm o} = 1.80$, and $m_{\rm o} = 0.087$.

In this formulation, $B_\mathrm{dip}$, $B_\mathrm{quad}$, and $B_\mathrm{oct}$ are the polar field strengths of the axisymmetric ($m=0$) dipole, quadrupole, and octupole components, i.e., the field strength of each component at the rotation/magnetic pole. Our ZDI maps, however, contain both axisymmetric and nonaxisymmetric components, so we follow the procedure of \citet{Metcalfe2022} to calculate the equivalent polar field strengths $B_\mathrm{dip}$, $B_\mathrm{quad}$, and $B_\mathrm{oct}$ directly from the maps. First, for each spherical harmonic degree $\ell$ used in the ZDI inversion, we compute the total unsigned radial magnetic flux $\Phi_\ell = \int |B_{\ell}| \, \mathrm{d}A$, where $B_{\ell}$ is the radial field component associated with degree $\ell$ and the integral is taken over the full stellar surface, accounting for both axisymmetric and nonaxisymmetric components. We then define the equivalent polar field strength as the polar field strength of a purely axisymmetric multipole of degree $\ell$ that reproduces the same total unsigned flux $\Phi_\ell$, using the analytical relations
\begin{equation}
    B_\mathrm{dip} = \frac{\Phi_\mathrm{d}}{2\pi R_\star^2}, \;
    B_\mathrm{quad} = \frac{3\sqrt{3}\,\Phi_\mathrm{q}}{8\pi R_\star^2}, \;
    B_\mathrm{oct} = \frac{10\,\Phi_\mathrm{o}}{13\pi R_\star^2},
\end{equation}
where $R_\star$ is the stellar radius derived in Section~\ref{subsec:model_prop}. Together with the mass-loss rates from Section~\ref{subsec:mdot} and the measured rotation periods, these equivalent field strengths provide all inputs needed to evaluate the instantaneous braking torques using Equations~\ref{eq:torque}--\ref{eq:2c} for each star in our sample.

\subsection{How Do Instantaneous Braking Torques Compare to Standard Evolutionary Braking Torques?}\label{sec:torques_comparison}
Instantaneous braking torques are subject to short-term (rotation-period) and medium-term (activity-cycle) variability. We therefore compare them with the long-term-averaged spin-down torques predicted by evolutionary models, to test whether stars in the stalling regime show a significant, systematic drop in braking torque relative to this expectation.

Modeling the rotational evolution of a star as a function of time requires a choice of initial conditions, together with prescriptions for the three physical processes that drive angular momentum evolution: early disk-star interactions, angular momentum loss at the stellar surface through magnetized winds (i.e., the ``braking law''), and internal angular momentum transport. For the latter, we assume solid-body rotation, i.e., efficient internal angular momentum transport that keeps the star's rotation uniform throughout its interior at all times. 

We adopt the \citet{vanSaders2013} implementation of the \citet{Matt2012} braking law. Unlike the \citet{Finley2018} prescription used in Section~\ref{subsec:inst_torques}, which derives the field geometry directly from our ZDI maps, this standard braking law uses a Rossby scaling for the magnetic field strength and mass-loss rate (see Section~\ref{sec:intro}). The magnetic field strength is assumed to scale as
\begin{equation}
    \frac{B}{B_{\odot}} = \left(\frac{P_{\mathrm{phot}}}{P_{\mathrm{phot},\odot}}\right)^{0.5}
    \left\{\begin{array}{ll}
    \left(\frac{\mathrm{Ro}_{\mathrm{sat}}}{\mathrm{Ro}_{\odot}}\right)^{-1} & \mathrm{Ro} \leqslant \mathrm{Ro}_{\mathrm{sat}} \\[2.5mm]
    \left(\frac{\mathrm{Ro}}{\mathrm{Ro}_{\odot}}\right)^{-1} & \mathrm{Ro} > \mathrm{Ro}_{\mathrm{sat}}
    \end{array}\right.
\label{eq:bfield}
\end{equation}
where $\rm Ro_{sat} = 2\pi/\omega_{sat}\tau_{cz,\odot}$, with $\omega_{sat}$ representing the saturation threshold for stellar activity and $\rm \tau_{cz,\odot}=9.47\times10^5\,s$ representing the solar convective overturn timescale in our model grid. 
For the mass-loss rate, we motivate a linear $\dot{M}-L_X$ scaling based on the \citealt{Wood2005} scaling ($\dot{M}\propto L_X^{0.77}$, as described in Section~\ref{subsec:mdot}). We use the \citet{Pizzolato2003} relation between X-ray luminosity and Rossby number to cast this scaling in terms of rotation:
\begin{equation}
    \frac{\dot{M}}{\dot{M}_{\odot}}=\left(\frac{L_{\rm bol}}{L_{\rm bol,\odot}}\right) \left\{\begin{array}{ll}
    \left(\frac{\mathrm{Ro}_{\rm sat}}{\mathrm{Ro}_{\odot}}\right)^{-2} & \mathrm{Ro} \leqslant \mathrm{Ro}_{\rm sat} \\
    \left(\frac{\mathrm{Ro}}{\mathrm{Ro}_{\odot}}\right)^{-2} & \mathrm{Ro} > \mathrm{Ro}_{\rm sat}
    \end{array}\right.
\label{eq:mdot}
\end{equation}
Combining these two scalings, the braking torque is parameterized as
\begin{equation}\label{eq:djdt}
\tau = f_K K_M \,\omega
\left\{\begin{array}{ll}
\left(\frac{\mathrm{Ro}_{\mathrm{sat}}}{\mathrm{Ro}_{\odot}}\right)^{-2} & \mathrm{Ro} \leqslant \mathrm{Ro}_{\mathrm{sat}} \\[2.5mm]
\left(\frac{\mathrm{Ro}}{\mathrm{Ro}_{\odot}}\right)^{-2} & \mathrm{Ro} > \mathrm{Ro}_{\mathrm{sat}}
\end{array}\right.
\end{equation}
where $\omega$ is the rotation rate. $K_M$ is the structural and evolutionary factor
\begin{equation}
\resizebox{\columnwidth}{!}{
    $\frac{K_M}{K_{M, \odot}}=c(\omega)\left(\frac{R}{R_{\odot}}\right)^{3.1}\left(\frac{M}{M_{\odot}}\right)^{-0.22}\left(\frac{L}{L_{\odot}}\right)^{0.56}\left(\frac{P_{\mathrm{phot}}}{P_{\mathrm{phot}, \odot}}\right)^{0.44}$}
\label{km}
\end{equation}
with luminosity $L$, mass $M$, radius $R$, photospheric pressure $P_{\mathrm{phot}}$, and $c(\omega)$ the centrifugal correction of \citet{Matt2012}. $f_K$ is a normalization constant, tuned to reproduce the observed rotation at a known age.

We calibrate $f_K$ by reproducing the solar rotation period ($P_{\rm rot}=25.4$\,d at 4.568\,Gyr) with a \texttt{YREC} $1\,M_{\odot}$, solar-metallicity, non-spotted model computed with the grid physics described in Section~\ref{subsec:model_prop}. We set the initial rotation period to 8.13\,days, the disk-locking timescale to 0.28\,Myr, and the saturation rate to $3.394\times 10^{-5}$, values fit by \citet{vanSaders2013} to a sample of young clusters and the Sun to reproduce early-time rotation; each parameter matters at ages $<100$\,Myr but has a negligible effect by solar age. We compute the rotational evolution with the \texttt{rotevol} code \citep{vanSaders2013} and fit for the value of $f_K$ that reproduces the solar rotation rate at solar age, obtaining $f_K = 6.33$.

Because the Sun may be affected by weakened magnetic braking \citep[WMB; ][]{vanSaders2016}, we repeat this calibration against the converged slow-rotator sequence of Sun-like stars in the NGC~6819 \citep[2.5\,Gyr;][]{Rosvick1998, Basu2011} cluster, young enough to be unaffected by WMB. This yields $f_K = 6.68$, changing the resulting torque as a function of $T_{\rm eff}$ by less than 0.03\% relative to the solar-calibrated value. Given this insensitivity, we adopt $f_K = 6.33$ for the remainder of this work.

To obtain the average evolutionary torque at Hyades age as a function of $T_{\rm eff}$, we use non-spotted models of stars in the range $0.3-1.2\,M_{\odot}$ from the grid described in Section~\ref{subsec:model_prop}. Following the motivation and methodology of \citet{Chiti2024} (Section 2.2.1), we set the disk-locking timescale to Upper Sco age (10\,Myr) for all stars; since our sample stars are old enough to have converged onto the tight, slow-rotating sequence, we set the initial rotation periods to the $90^{\rm th}$ percentile of the Upper Sco rotation period distribution. We then run \texttt{rotevol} with the calibrated braking law of Equation~\ref{eq:djdt} to obtain the rotation period and braking torque at Hyades age, repeating this process for three ages spanning the range associated with the cluster.

\begin{figure}
    \centering
    \includegraphics[width=\linewidth]{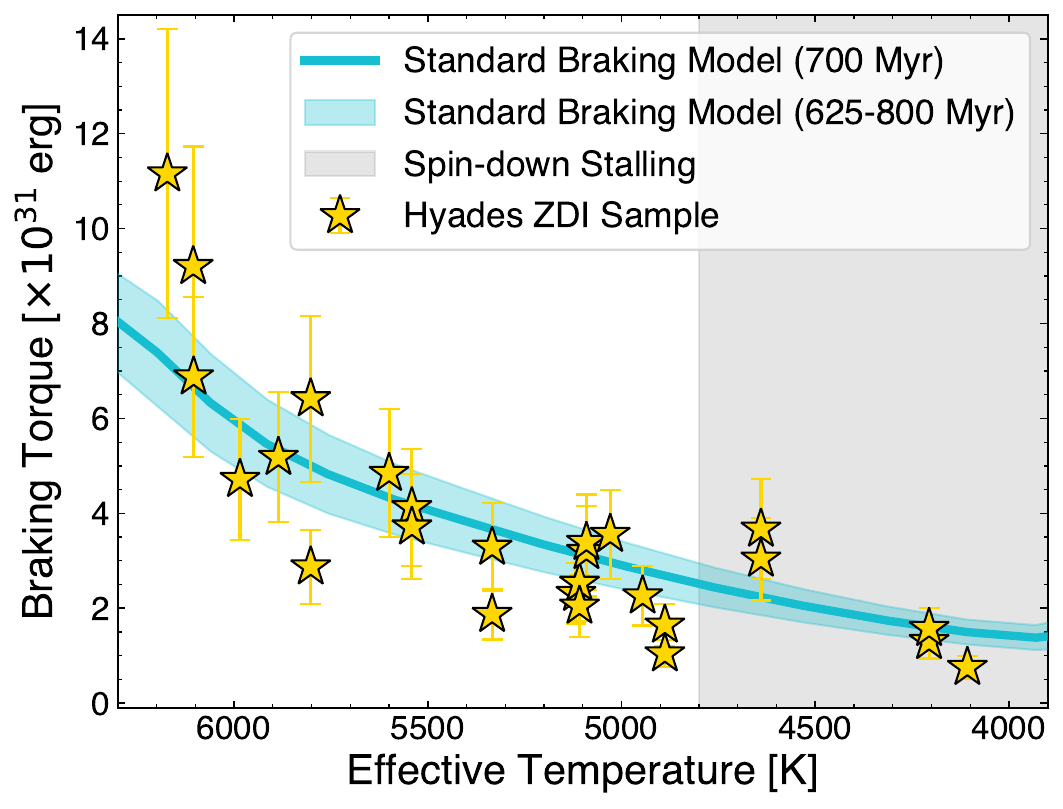}
    \caption{Instantaneous magnetic braking torques computed from ZDI magnetic field reconstructions agree with evolutionary torques predicted by standard spin-down models across the entire effective temperature range of our Hyades sample, including within the spin-down stalling regime.}
    \label{fig:torques}
\end{figure}

Figure~\ref{fig:torques} compares the instantaneous torques of our Hyades sample, computed in Section~\ref{subsec:inst_torques}, with the evolutionary torques from this standard braking model. The error bars on the Hyades stars are not formal uncertainties, which we cannot compute since, as discussed in Section~\ref{subsec:zdi_prop}, ZDI does not currently provide formal uncertainties on the measured magnetic field strengths. We instead use the dispersion of our sample about the $B$--$T_{\rm eff}$ trend as a proxy for both measurement uncertainty and this intrinsic, activity-driven variability in the braking torque. For each field component ($B_\mathrm{dip}$, $B_\mathrm{quad}$, $B_\mathrm{oct}$), we fit a quadratic trend against $T_{\rm eff}$ across our sample and compute the fractional root mean square (RMS) of the residuals about this fit, $f_{\rm rms} = \mathrm{RMS}(B - B_{\rm fit})/\mathrm{RMS}(B)$. We adopt $f_{\rm rms} \times B$ as the uncertainty on each star's polar field strength, so that stars with stronger fields carry proportionally larger absolute uncertainties. We then propagate these field strength uncertainties, together with the mass-loss rate uncertainties from Section~\ref{subsec:mdot}, through Equations~\ref{eq:torque}--\ref{eq:2c} to obtain the final uncertainty on the braking torque for each star.

Overall, the instantaneous braking torques of our Hyades sample follow the spin-down torque trend predicted by the standard braking law across the sample's entire temperature range, with no drastic drop in braking torque for K-dwarfs in the stalling regime.

\subsection{What Torque Suppression Is Required to Reproduce the Stalling Between Hyades and NGC~6811?}\label{subsec:required_torque}

We find good agreement between the instantaneous torques derived from our Hyades ZDI sample and the evolutionary torques predicted by a standard braking law at Hyades age. This raises a natural follow-up question: if one were to invoke torque suppression---rather than a change in the underlying model physics---to explain spin-down stalling, by how much must the torque be suppressed relative to the standard braking law to reproduce observations? Over the age interval between the Hyades and the older NGC~6811 cluster (1.0\,Gyr), the G-type stars spin down as expected from standard braking, while the K-type stars are stalled. We therefore ask, at each $T_{\rm eff}$, how strongly the torque must be suppressed relative to standard braking to carry the Hyades sequence onto the NGC\,6811 sequence. Solving for this suppression factor across the full $T_{\rm eff}$ range allows us to make a statement about the relative torques in the K-dwarfs regime as opposed to the G-dwarfs regime. The comparison between the two is less sensitive to our choice of model than the suppression factor itself, since a different grid or braking law would shift the torques in both regimes in the same direction. The two clusters differ slightly in composition, with the Hyades at $\rm [Fe/H] = +0.13$ \citep{Heiter2014} and NGC\,6811 near solar at $+0.04$ \citep{Molenda2014}. This offset is too small to affect the comparison. Among the G-type stars in the $5500$--$6000$\,K range, evolving two model grids that differ only in metallicity from Hyades age to 1\,Gyr shifts the predicted period by $0.08$--$0.15$\,d, against $2.1$--$2.6$\,d of spin-down over the same interval. We can therefore treat the two sequences as a single population in composition.

To compute the suppressed torque, we use the same stellar model grid as in the previous subsection, but calibrate $f_K$ individually for each track rather than adopting the solar-calibrated value. We fit smooth splines to the observed rotation period as a function of $T_{\rm eff}$ for two cluster sequences (Figure~\ref{fig:clusters}): the combined Hyades/Praesepe sequence, and the NGC~6811 sequence, blending between the two data sets where individual-cluster sampling is sparse.  

For each model track, we set the disk-locking timescale to the Hyades age and assign a rotation period at this age from a smoothing-spline fit to the Praesepe/Hyades slow-rotator sequence \citep{Curtis2020}. An analogous spline fit to the NGC\,6811 slow-rotator sequence \citep{Curtis2019}, evaluated at the same $T_{\rm eff}$, provides the target period at $1\,$Gyr; within the stalled regime, where the two clusters' period--$T_{\rm eff}$ sequences are observed to overlap, we smoothly blend the NGC\,6811 spline toward the Praesepe spline as $T_{\rm eff}$ decreases through $\sim4790\,$K. Tracks for which the NGC\,6811 spline returns a period equal to or shorter than the Praesepe period are assigned zero torque, since suppressing the torque entirely is the only way for this standard model to reproduce a lack of period evolution. For the remaining tracks, we use \texttt{rotevol} to evolve each star forward from Hyades age to $1\,$Gyr, assuming the \citet{vanSaders2013} braking law and solid-body evolution. We apply Brent's root-finding method to determine the value of $f_K$ at each $T_{\rm eff}$ that reproduces the NGC\,6811 target period. With $f_K(T_{\rm eff})$ in hand, we evaluate the suppressed torque needed at each $T_{\rm eff}$ at Hyades age to evolve and match the observed NGC\,6811 sequence at 1.0\,Gyr.

\begin{figure}
    \centering
    \includegraphics[width=\linewidth]{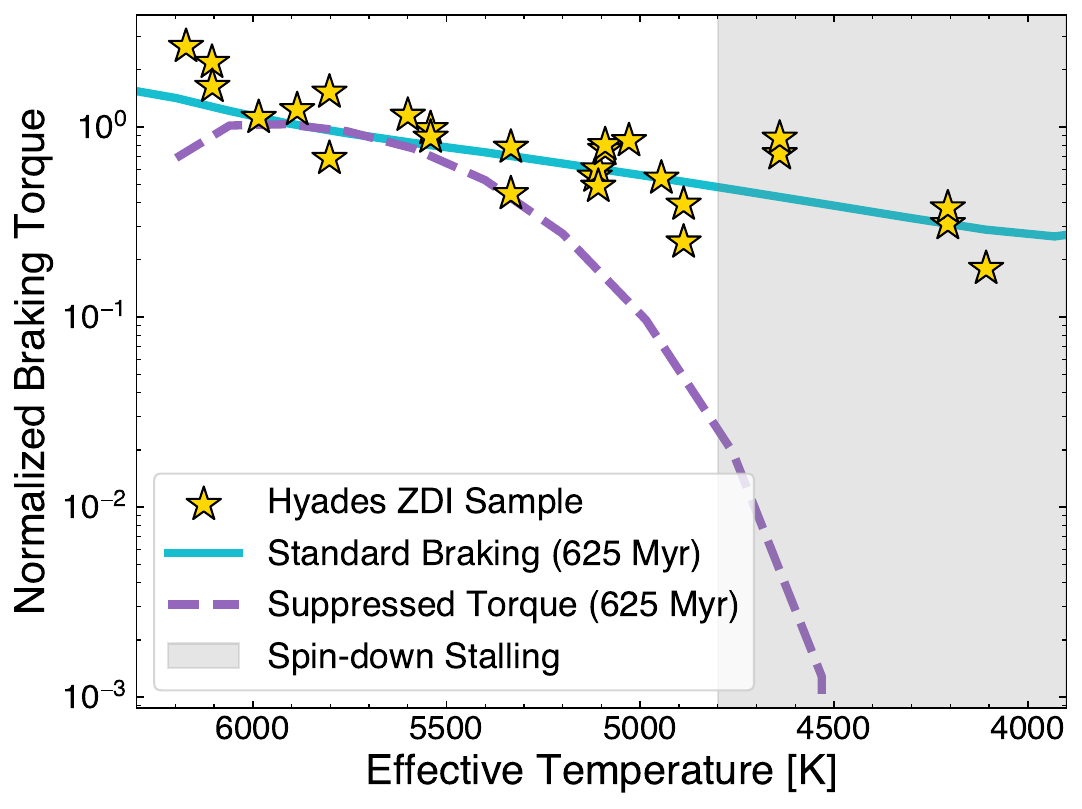}
    \caption{Normalized instantaneous magnetic braking torque as a function of $T_{\rm eff}$. Yellow stars represent instantaneous torques derived from our Hyades ZDI sample. The solid teal line indicates the standard spin-down model evaluated at the age of the Hyades ($625\,\text{Myr}$), while the purple dashed line shows the suppressed torque required by the same model at $625\,\text{Myr}$ to match the observed rotational sequence of the older NGC~6811 cluster ($1.0\,\text{Gyr}$). All torque values are normalized to their respective predictions at $T_{\rm eff} = 5850\,\text{K}$. The gray shaded region denotes the spin-down stalling regime.}
    \label{fig:required_log}
\end{figure}

Figure~\ref{fig:required_log} compares three torques as a function of $T_{\rm eff}$ at Hyades age: the braking torque from a standard spin-down model (corresponding to the teal solid line in Figure~\ref{fig:torques}), the suppressed torque scenario to reproduce the Hyades-to-NGC~6811 rotational evolution, and the instantaneous torque inferred from ZDI for our Hyades sample. These torques are not built from directly comparable field strengths: the evolutionary torque is scaled against an equipartition mean field strength (Equation~\ref{eq:bfield}), which represents the star's total mean surface field with no restriction on spatial scale, whereas the instantaneous torque depends on the equivalent polar field strength derived from ZDI, which reconstructs only the large-scale field accessible through circular polarization. Because oppositely oriented flux from small-scale structure cancels in this reconstruction, ZDI-recovered field strengths are known to represent only a fraction, typically a few percent up to $\sim$25\%, of a star's total unsigned surface flux \citep{See2019b}. Therefore, we place all three torques on a common scale by normalizing each to its own value at $5850$\,K. At this temperature $f_K$ is essentially constant with $T_{\rm eff}$ and the suppressed torque scenario therefore coincides with the unsuppressed standard prediction; normalizing at neighboring temperatures does not change our results. For G-type stars ($T_{\rm eff}\gtrsim5500$\,K), all three torques agree closely. As we enter the K-dwarf stalling regime, however, the ZDI-inferred torques continue to track the standard braking model, while the torque in the suppressed scenario drops two to three orders of magnitude below both. The suppression a standard model would need to reproduce the observed stalling is far larger than the data allow.

\begin{figure*}
    \centering
    \includegraphics[width=\linewidth]{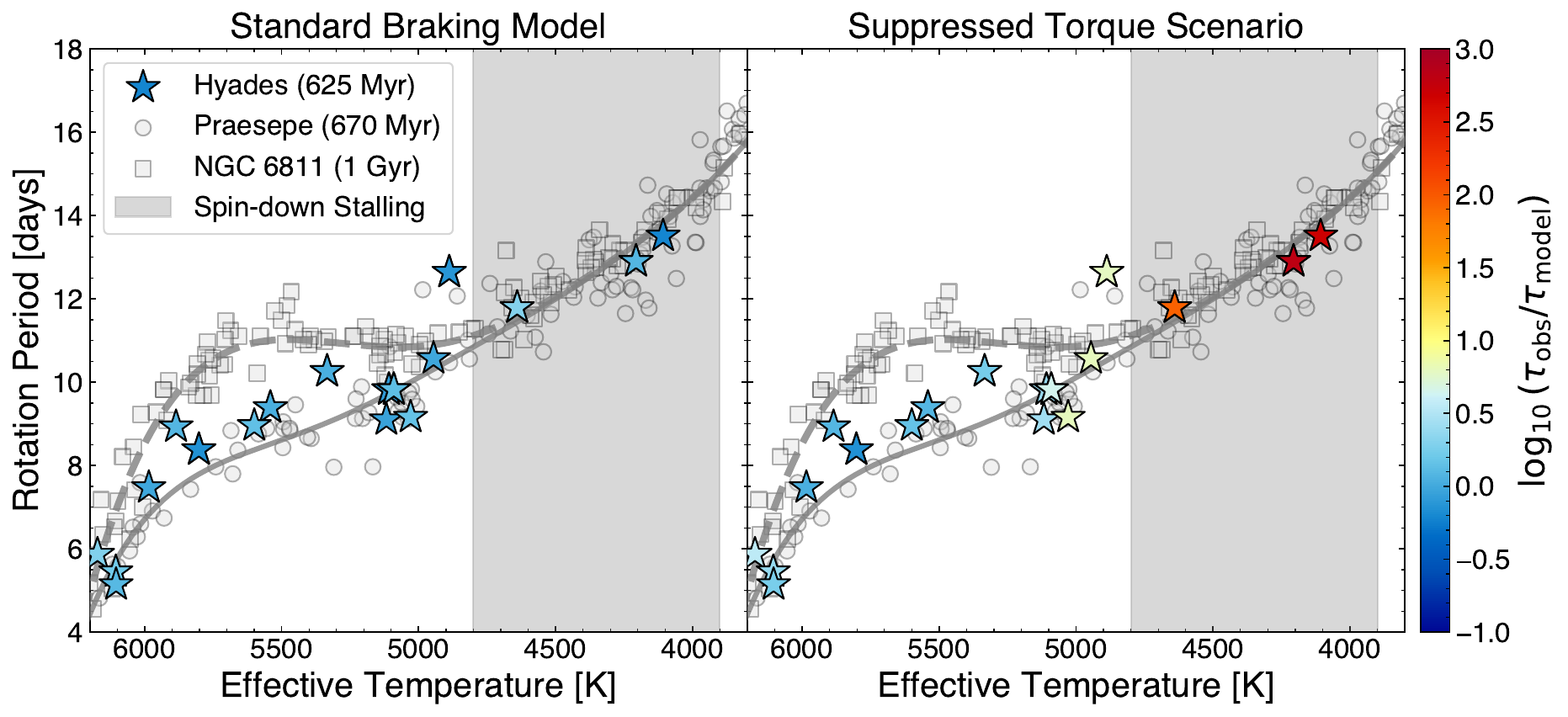}
    \caption{Color coding indicates the ratio of the ZDI-derived torque ($\tau_{\rm obs}$) to the torque predicted by the model ($\tau_{\rm model}$). \textit{Left}: ZDI-informed torques agree closely with those from a standard model across all $T_{\rm eff}$ ($\log_{10}(\tau_{\rm obs}/\tau_{\rm model}) \approx 0$). \textit{Right}: The ZDI-informed torques are compared to those of a modified standard spin-down model, where the normalization $f_k$ is tuned such that the model reproduces the rotational evolution from Hyades/Praesepe to NGC 6811 (the suppressed torque scenario in Figure~\ref{fig:required_log}). In the spin-down stalling regime (gray shaded region), a strong mass-dependent discrepancy emerges (red stars), where standard models require torque suppression by up to three orders of magnitude.}
    \label{fig:torques_compare}
\end{figure*}

Figure~\ref{fig:torques_compare} shows the same result directly on the $P_{\rm rot}-T_{\rm eff}$ diagram. Each Hyades star is color-coded by $\log_{10}(\tau_{\rm obs}/\tau_{\rm model})$, the ratio of its ZDI-inferred torque to the model prediction, shown against the standard braking model (left) and the suppressed torque scenario (right). Against the standard model, this ratio remains close to unity across the full $T_{\rm eff}$ range, including the stalled regime. Against the suppressed torque scenario, the ratio also holds near unity above $\approx5000$\,K, but grows to two to three orders of magnitude below it: by construction, the torque must be suppressed to nearly zero to keep rotation periods from evolving between the Hyades/Praesepe and NGC~6811 ages, and the observed, ZDI-inferred torques of our Hyades sample show no such suppression. Therefore, based on this data, a standard braking model with a suppressed torque is not a viable explanation for the stalling observed in our sample.

\section{Discussion and Conclusion}\label{sec:discussion}
K-dwarfs in open clusters at intermediate ages ($0.6$--$3$\,Gyr) show an apparent stalling in spin-down, a departure from standard rotational-evolution models that undermines rotation-period--age relations in this regime and points to a gap in our understanding of angular momentum evolution in cool stars. What drives spin-down stalling, however, remains an open question.

Two scenarios have been proposed. In the first, the surface braking torque itself weakens, as would occur if the dipole field (or mass loss), which dominates the torque, loses strength. In the second, the surface torque and dipole field remain consistent with standard model predictions, and interior angular momentum transport instead replenishes the surface, counteracting the loss and producing the appearance of stalling. These two scenarios make opposite predictions for the strength of the braking torque and the dipole field, offering a direct observational test between them.

We presented the first magnetic field morphology and strength measurements of K-dwarfs in the stalling regime, obtained from ZDI inversions of Stokes $I$ and $V$ profiles derived from LBT/PEPSI high-resolution spectropolarimetry of single Hyades member stars ($600$--$800$\,Myr). Using these dipole, quadrupole, and octupole field strengths, we computed braking torques for our Hyades sample and compared them with the predictions of standard spin-down models. Across the full temperature range, including the stalling regime, the observed torques are consistent with standard models, and show no evidence for torque suppression.

\subsection{Stalled K-Dwarfs Show No Evidence of a Suppressed Braking Torque}

The magnetic field morphology of our sample is dominated by the dipole component, which carries $>80\%$ of the total magnetic energy, including for the K-dwarfs showing rotational stalling (Figure~\ref{fig:dipole_dominate}). 
Comparing our derived $\langle B_{\rm dip}\rangle$ against Rossby-number scalings compiled from the ZDI literature (Figure~\ref{fig:surf_av_fields}), we find these dipole fields to be of normal strength across the full Rossby range of our sample, including the stalled K-dwarfs: we see no evidence of dipole weakening. The total surface-averaged field, $\langle B\rangle$, is instead elevated by a factor of 2--4 relative to the same literature scalings at $\mathrm{Ro}<0.6$ ($4000\lesssim T_{\rm eff}\lesssim5200$\,K), but this enhancement is driven by strong toroidal fields rather than the dipole. While the strong toroidal fields are noteworthy in their own right, they do not directly participate in magnetic braking, which is governed by the poloidal, dipole component of the field. The unsigned average longitudinal field computed by \citet{Strassmeier2025} shows the same trend as $\langle B \rangle$.

Using the equivalent polar field strengths inferred from our ZDI maps (Section~\ref{subsec:inst_torques}) together with mass-loss rates derived from ancillary X-ray data for the cluster, we compute instantaneous braking torques with the \citet{Finley2018} braking law, which explicitly accounts for the effect of magnetic field morphology on spin-down. Because instantaneous torques are subject to short- and medium-term variability, we also compute the evolutionary torque expected from a standard braking model (the \citealt{vanSaders2013} law, assuming solid-body rotation) at Hyades age. Across the full $T_{\rm eff}$ range of our sample, including the stalling regime, the instantaneous and evolutionary torques agree: stalled K-dwarfs show no evidence of a weakened braking torque, and their surface spin-down rates are consistent with standard model predictions.

Given this evidence of ongoing, unsuppressed braking, we then asked what torque a standard model would actually need at Hyades age to keep K-dwarf rotation periods essentially unchanged by NGC~6811 age (1.0\,Gyr). Tuning a temperature-dependent suppression factor to evolve the Hyades/Praesepe rotation sequence into that of NGC~6811 under the \citet{vanSaders2013} braking law and keeping the same model physics, we find that the suppressed torque is two to three orders of magnitude lower than what we observe. \citet{Garraffo2015a} suggested that increasing the magnetic complexity of the large-scale magnetic fields on the stellar surface can lead to an effective suppression of both mass and angular momentum loss by two to three orders of magnitude. While this would explain the discrepancy highlighted in Figures~\ref{fig:required_log} and \ref{fig:torques_compare}, our data show no evidence on an increasing complexity of the field morphology during stalling. Therefore, we suggest that a modest torque suppression cannot explain the observed stalling; only a suppression far more extreme than the data allow would suffice, making it an implausible explanation for the stalling.

\subsection{Mass-Loss Rate Uncertainties Are Unlikely to Explain the Torque Discrepancy}

Mass-loss rates cannot be directly measured for cool stars and are instead inferred from proxies; in this work, we use the X-ray luminosity scaling of \citet{Wood2021} to estimate $\dot{M}$. This scaling is calibrated on a sample of 30 G-, K-, and M-type stars spanning ranges of age and rotation period different from our Hyades sample, raising the question of whether an incorrect $\dot{M}$ scaling, rather than an absence of torque suppression, could explain the discrepancy between the observed torques and those required by a standard spin-down model to explain stalling.

We first quantify how large such an error would need to be. In Figure~\ref{fig:required_log}, the instantaneous torque of our Hyades sample (yellow stars) and the suppressed torque from a standard spin-down model (purple dashed curve) differ at most by a factor of $\sim1000$ in the stalling regime. Since both curves are normalized to their value at 5850\,K, this corresponds to a factor of $\approx165$ in \textit{absolute} torque. If this discrepancy were due entirely to an incorrect $\dot{M}$ scaling, closing it would require suppressing $\dot{M}$ by a factor of $165^{1/0.542} \approx 10^4$ relative to \citet{Wood2021}, since $\tau \propto \dot{M}^{1-2m_d}$ with $m_d = 0.229$ \citep{Finley2018}. This is a large suppression factor to attribute to $\dot{M}$ alone.

Neither X-ray variability nor a different choice of X-ray-to-$\dot{M}$ scaling can plausibly supply a factor of this size. \citet{Khamitov2025} measured X-ray variability of a factor of 1--3 across 30\,yr of ROSAT and eROSITA data for Hyades stars in our sample's $T_{\rm eff}$ range; propagated through $\dot{M} \propto F_X^{0.77}$, a factor-of-3 change in $F_X$ shifts $\dot{M}$ by at most a factor of 2.3, which in turn changes the torque by only a factor of 1.6. Adopting an alternative scaling moves the estimate in the wrong direction: the steeper relation of \citet{Wood2005} ($\dot{M} \propto F_X^{1.34}$, calibrated on a small sample of G- and K-type stars only) predicts \textit{higher} mass-loss rates for stars in the stalling regime, which would increase the instantaneous torques and widen, rather than close, the discrepancy with the suppressed torque scenario.

There is a physical mechanism that could suppress mass-loss rates at the high activity levels of the overspotted, stalled K-dwarfs, but not by enough to close the gap either. Active stars preferentially host high-latitude and polar spots \citep{Strassmeier2002}. \citet{Garraffo2015b} modeled the effect of spot latitude on wind-driven angular momentum loss directly: moving spots to high latitude closes down the large-scale open field at mid- and high latitudes, suppressing mass and angular momentum loss, but only by a factor of a few.

None of these effects, individually or combined, approaches the two-to-three-orders-of-magnitude suppression in $\dot{M}$ that would be required to reconcile the observed and suppressed torques. While mass-loss rate uncertainties do propagate into our instantaneous torque estimates, they cannot account for the discrepancy between the torques we observe in the Hyades and those that a the standard model would require to explain the evolution to NGC~6811 age without a change in the underlying physics.

\subsection{ZDI Uncertainties Would Likely Strengthen, Not Undermine, Our Conclusions}\label{subsec:zdi_reliable} 

With mass-loss rate uncertainties alone unlikely to drive the discrepancy between the observed Hyades torques and the suppressed torque scenario to reproduce the stalling, we turn to the other key input in our Hyades torque estimates: the dipole, quadrupole, and octupole field strengths recovered from ZDI. 

A key question for the torque estimates presented in this work is how reliably ZDI recovers these field strengths, on which the \citet{Finley2018} braking law depends. ZDI reconstructs only the large-scale field component accessible through circular polarization and is known to underestimate field strength even in the low-order modes that enter the braking torque. Using synthetic ZDI reconstructions of 3D global magnetic field simulations, \citet{Lehmann2019} showed that the reconstructed magnetic energy in the lowest-order modes falls roughly one order of magnitude below the true large-scale field energy, with the degree of underestimation increasing for lower inclination angles and less active stars. \citet{See2020} translated this into a torque bias, showing that ZDI-inferred spin-down torques are relatively accurate for strong-field stars but may be underestimated by up to a factor of $\sim$10 for stars with the weakest reconstructed fields.

The Hyades K-dwarfs in our sample are slowly rotating and overactive, and their total reference field $B_\star = B_{\rm dip} + B_{\rm quad} + B_{\rm oct}$ exceeds the strongest field strengths tested by \citet{See2020}. Extrapolating their trend to this regime, the ZDI-inferred torques reported here are likely relatively accurate. Even if the recovered dipole field strengths are lower limits on the true values, this would only reinforce our central conclusion: we do not observe a weakening of the dipole field that would cause stalled K-dwarfs to brake less efficiently.

\citet{Hackman2024} lend further support to this conclusion. Applying ZDI to direct numerical MHD simulations, they found that the radial field component, which dominates the low-order dipole mode entering the \citet{Finley2018} braking law, is the most reliably recovered component in all cases, with reconstruction quality improving systematically with field strength and observational data quality. The high S/N and dense rotational phase coverage of our LBT/PEPSI spectropolarimetric observations \citep{Strassmeier2025} place our ZDI maps in the regime where \citet{Hackman2024} find the most accurate reconstructions.

A further concern is whether the braking torque could instead be dominated by strong high-order field modes that ZDI misses entirely. \citet{See2019b} showed that spin-down is dipole-dominated whenever the stellar mass-loss rate falls below a critical threshold $\dot{M}_{\rm crit}$, which depends on the field geometry, stellar radius, and stellar mass; \citet{See2020} subsequently showed that ZDI-based estimates of $\dot{M}_{\rm crit}$ are themselves likely underestimated, meaning the true critical mass-loss rate is higher than inferred. Using Equation~3 of \citet{See2019b}, we compute $\dot{M}_{\rm crit}$ for each target and find $\dot{M} < \dot{M}_{\rm crit}$ for every star in our Hyades ZDI sample: the braking torque is already dipole-dominated under this conservative, ZDI-based estimate, and would remain so if $\dot{M}_{\rm crit}$ is in fact higher. Strong high-order field components missed by ZDI are therefore unlikely to drive the angular momentum loss for any star in our sample.

Section~\ref{subsec:required_torque} showed that the ZDI-inferred torques already exceed the suppressed torque required to evolve Praesepe-age K-dwarfs onto the NGC\,6811 slow-rotator sequence under a standard braking law with solid-body rotation (Figure~\ref{fig:torques_compare}). If ZDI underestimates the dipole field strength, the true surface torques are higher than we measure, widening this discrepancy rather than closing it. Accounting for ZDI biases would therefore strengthen, not weaken, the conclusions we present below. 

Taken together, these results argue against a weakening of the surface braking torque as the cause of spin-down stalling in K-dwarfs. The magnetic field morphology of stalled K-dwarfs in our sample is dipole-dominated, and their dipole field strengths are consistent with population-level Rossby-number scalings, showing no evidence of the dipole weakening required by the suppressed torque scenario. Correspondingly, the instantaneous torques we derive from these magnetic fields measurements agree with the evolutionary torques predicted by a standard spin-down model with solid-body rotation: under this model, stars with these torques should continue spinning down at the rate observed outside the stalling regime. Reconciling a standard, solid-body model with the observed stalling, without altering its underlying physics, instead requires suppressing the torque by two to three orders of magnitude at Hyades age, a suppression the ZDI-inferred torques of our sample do not support.

This work therefore supports the core-envelope recoupling model for spin-down stalling in K-dwarfs. In this scenario, surface braking proceeds as expected from standard braking laws, while angular momentum transported from the core to the envelope replenishes the surface, counteracting this loss and producing the observed stalling. The stalling thus marks the epoch at which the wind-braking and coupling timescales become comparable rather than the completion of recoupling; substantial core-envelope shear persists throughout this phase and is drained only over the following Gyr \citep{Spada2020}. This residual shear offers a natural explanation for the overactivity observed in both Praesepe and the Hyades, which \citet{Cao2023} find to require large core-envelope shear together with ongoing angular momentum transport. Testing this alternative scenario directly will require incorporating physically motivated internal angular momentum transport mechanisms into stellar evolutionary models, and assessing their relative viability in reproducing the observed spin-down stalling in K-dwarfs, which is part of our future work.

\vspace{10mm}
Based on data acquired with the Potsdam Echelle Polarimetric and Spectroscopic Instrument (PEPSI) using the Large Binocular Telescope (LBT). The LBT is an international collaboration among institutions in the United States, Italy, and Germany. 

F.C. would like to thank Zach Claytor, Dhvanil Desai, Jamie Tayar and Yaguang Li for helpful discussions. F.C. and J.v.S. acknowledge support from NSF grant AST-2507889. M.H.P. acknowledges support from NASA grant 80NSSC24K0622 and NSF grant AST-2507891. O.K. acknowledges support by the Swedish Research Council (grant agreement no. 2023-03667) and the Swedish National Space Agency. T.S.M.\ acknowledges NSF grant AST-2507890.

\vspace{5mm}
\facilities{LBT (PEPSI)}
\software{\texttt{InversLSD} \citep{Kochukhov2014}, \texttt{YREC} \citep{Pinsonneault2026}, \texttt{rotevol} \citep{vanSaders2013,Pinsonneault2026}}

\appendix
\clearpage
\onecolumngrid
\section{Hyades Sample Data}\label{app_sec:data}
\startlongtable
\begin{deluxetable*}{ll}
\tablewidth{0pt}
\tablecaption{Column Descriptions for the Hyades ZDI Sample Table \label{tab:data}}
\tablehead{
\colhead{Label} & \colhead{Contents}
}
\startdata
Star\_Name & [RSP 2011] catalog ID number \\
DR3\_Name & Gaia DR3 ID number\\
HIP & Hipparcos catalog ID number \\
2MASS & 2MASS point-source catalog ID number \\
RAdeg\_J2016 & Right ascension, J2016 [deg] \\
DEdeg\_J2016 & Declination, J2016 [deg] \\
RAdeg\_J2000 & Right ascension, J2000 [deg] \\
DEdeg\_J2000 & Declination, J2000 [deg] \\
Plx & Gaia DR3 parallax [mas] \\
e\_Plx & Uncertainty on parallax [mas] \\
Gmag & Gaia DR3 $G$-band magnitude [mag]\\
e\_Gmag & Uncertainty on $G$ magnitude [mag]\\
BPmag & Gaia DR3 $\rm BP$-band magnitude [mag]\\
e\_BPmag & Uncertainty on $\rm BP$ magnitude [mag]\\
RPmag & Gaia DR3 $\rm RP$-band magnitude [mag]\\
e\_RPmag & Uncertainty on $\rm RP$ magnitude [mag]\\
BP-RP & Gaia DR3 $\rm BP-RP$ color index [mag]\\
Teff & Effective temperature from color-temperature relation of \citet{Curtis2020} [K]\\
Mass & Stellar mass from spotted \texttt{YREC} models [$M_{\odot}$] \\
Radius & Stellar radius from spotted \texttt{YREC} models [$R_{\odot}$] \\
Lum & Stellar luminosity from spotted \texttt{YREC} models [$L_{\odot}$] \\
TauCZ & Convective overturn timescale from spotted \texttt{YREC} models [s] \\
Rossby & Spot-corrected Rossby number, ${\rm Ro}=\rm P_{\rm rot}/\tau_{cz}$ \\
vsini & Projected rotational velocity, $v\sin i$ [km\,s$^{-1}$] \\
i & Stellar inclination angle used in the ZDI inversion [deg] \\
Prot & Rotation period, $\rm P_{\rm rot}$ [d] \\
fspot & Starspot covering fraction, $f_{\rm spot}$ \\
xspot & Starspot temperature contrast, $x_{\rm spot}$ \\
Lx\_erg\_s & X-ray luminosity, $L_X$ [erg\,s$^{-1}$] \\
Lx\_Lbol & Ratio of X-ray to bolometric luminosity, $L_X/L_{\rm bol}$ \\
Lx\_err\_erg\_s & Uncertainty on $L_X$ [erg\,s$^{-1}$] \\
Lx\_Lbol\_err & Uncertainty on $L_X/L_{\rm bol}$ \\
Mdot\_final & Mass-loss rate, $\dot{M}$ [$\dot{M_{\odot}}$] \\
Mdot\_err\_final & Uncertainty on $\dot{M}$ [$\dot{M_{\odot}}$]\\
Obs\_Year & Observing season of the spectropolarimetric time series (2020 or 2022) \\
All\_Ep & Total fractional poloidal magnetic energy, summed over all degrees [\%] \\
All\_Et & Total fractional toroidal magnetic energy, summed over all degrees [\%] \\
All\_m\_lt\_half & Total fractional energy from modes with $|m|<\ell/2$, summed over all degrees [\%] \\
All\_m\_ge\_half & Total fractional energy from modes with $|m|\geq\ell/2$, summed over all degrees [\%] \\
All\_m\_eq\_zero & Total fractional axisymmetric ($m=0$) energy, summed over all degrees, $E_{m=0}$ [\%] \\
B\_surf\_av & Surface-averaged unsigned magnetic field strength, $\langle B\rangle$ [G] \\
Br & Radial field strength [G] \\
Bz & Longitudinal field strength [G] \\
beta & Magnetic obliquity: tilt angle of the dipole axis relative to the rotation axis [deg] \\
Bdip\_surf\_av & Surface-averaged dipole field strength, $\langle B_{\rm dip}\rangle$ [G] \\
Bquad\_surf\_av & Surface-averaged quadrupole field strength, $\langle B_{\rm quad}\rangle$ [G] \\
Boct\_surf\_av & Surface-averaged octupole field strength, $\langle B_{\rm oct}\rangle$ [G] \\
L1\_Bpole & Equivalent polar field strength of the $\ell=1$ (dipole) component, $B_{\rm dip}$ [G] \\
L2\_Bpole & Equivalent polar field strength of the $\ell=2$ (quadrupole) component, $B_{\rm quad}$ [G] \\
L3\_Bpole & Equivalent polar field strength of the $\ell=3$ (octupole) component, $B_{\rm oct}$ [G] \\
sigma\_L1\_Bpole & Uncertainty on the $\ell=1$ polar field strength [G]\\
sigma\_L2\_Bpole & Uncertainty on the $\ell=2$ polar field strength [G]\\
sigma\_L3\_Bpole & Uncertainty on the $\ell=3$ polar field strength [G]\\
Torque\_FM18\_surf & Instantaneous braking torque from the \citet{Finley2018} prescription (Equation~\ref{eq:torque}) [erg]\\
Torque\_FM18\_surf\_err & Uncertainty on the instantaneous braking torque [erg]\\
\enddata
\tablecomments{This table is available in its entirety in CSV format as supplementary data.}
\end{deluxetable*}
\clearpage
\section{ZDI Maps}\label{app_sec:maps}
\begin{figure}[htbp]
    \centering
    \includegraphics[width=0.5\linewidth]{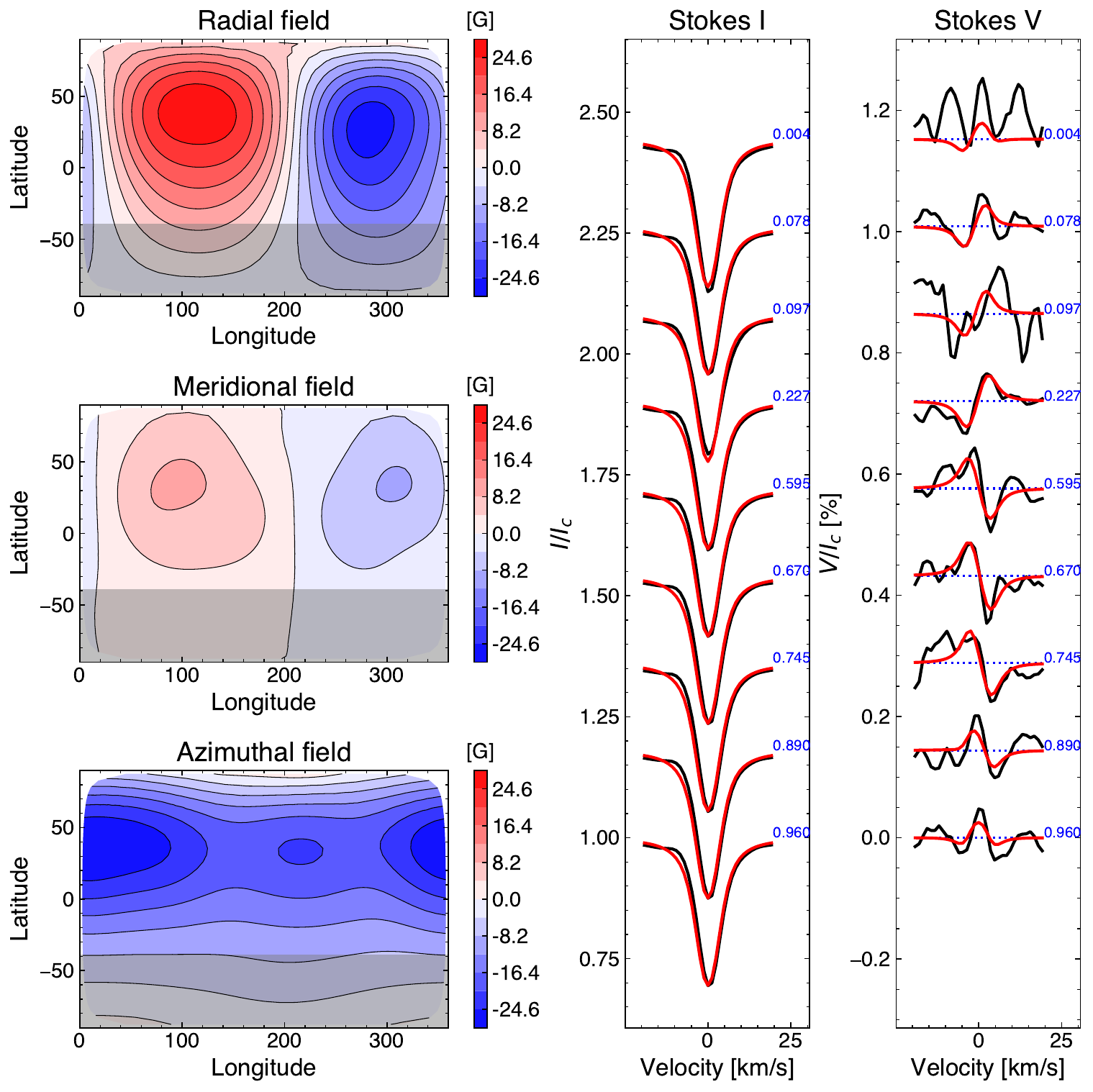}
    \caption{Same as in Figure~\ref{fig:rsp409_map} but for RSP~133, observed in 2022.}
    \label{fig:zdi_133_2020}
\end{figure}

\begin{figure}[htbp]
    \centering
    \includegraphics[width=0.5\linewidth]{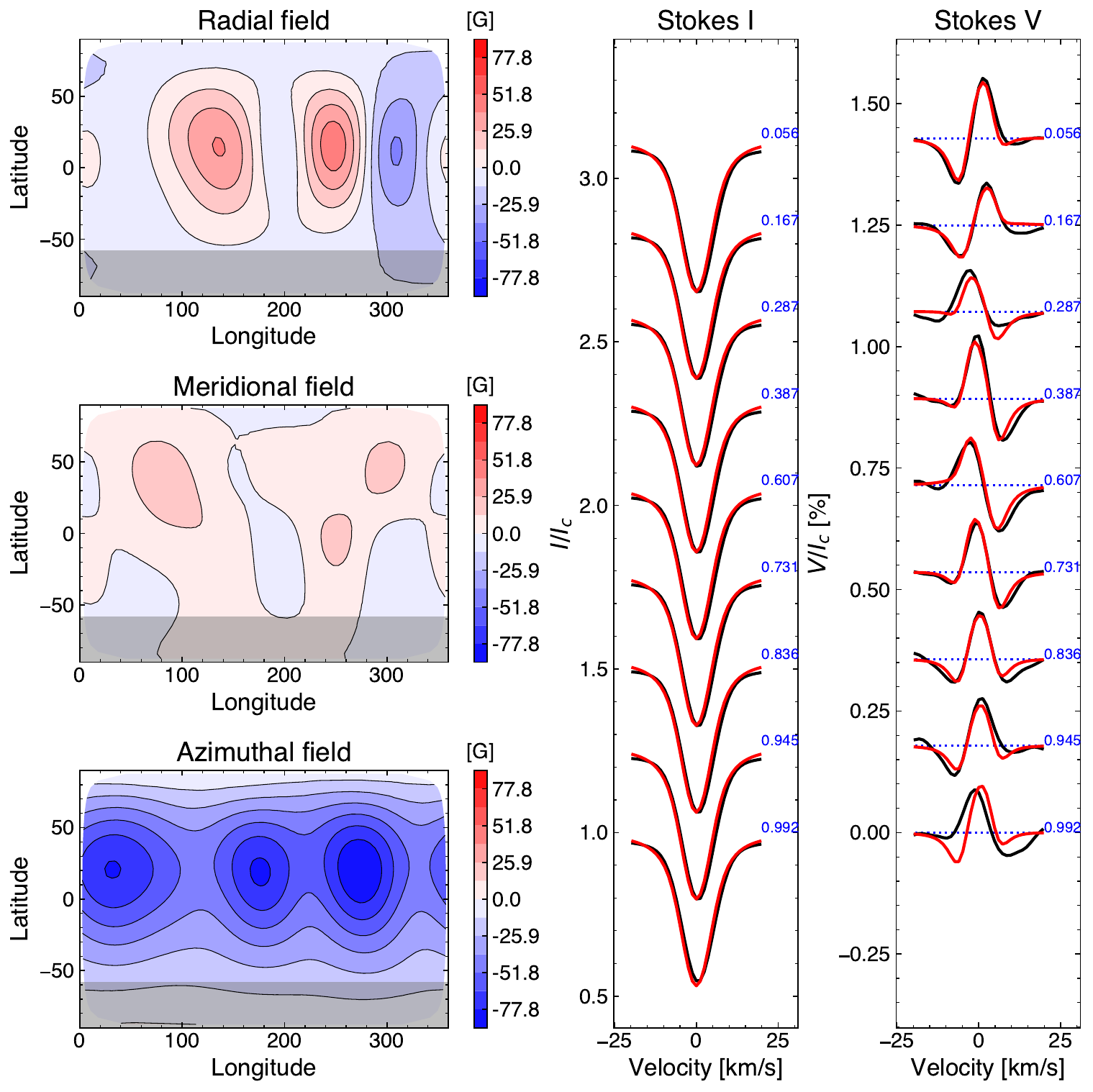}
    \caption{Same as in Fig.~\ref{fig:zdi_133_2020}, but for RSP~134 in 2022.}
    \label{fig:zdi_134_2020}
\end{figure}

\begin{figure}[htbp]
    \centering
    \includegraphics[width=0.5\linewidth]{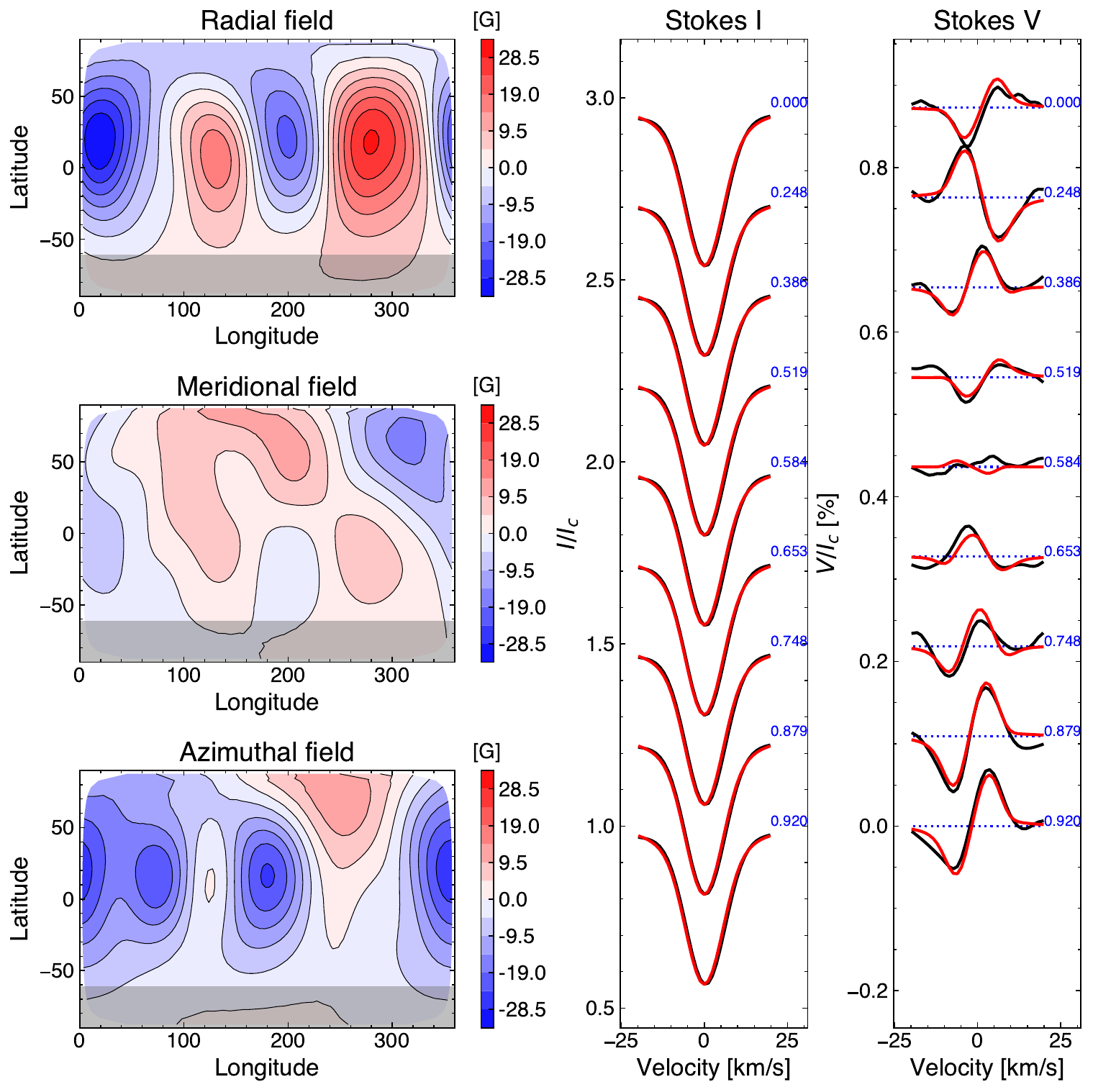}
    \caption{Same as in Fig.~\ref{fig:zdi_133_2020}, but for RSP~137 in 2020.}
    \label{fig:zdi_137_2020}
\end{figure}

\begin{figure}[htbp]
    \centering
    \includegraphics[width=0.5\linewidth]{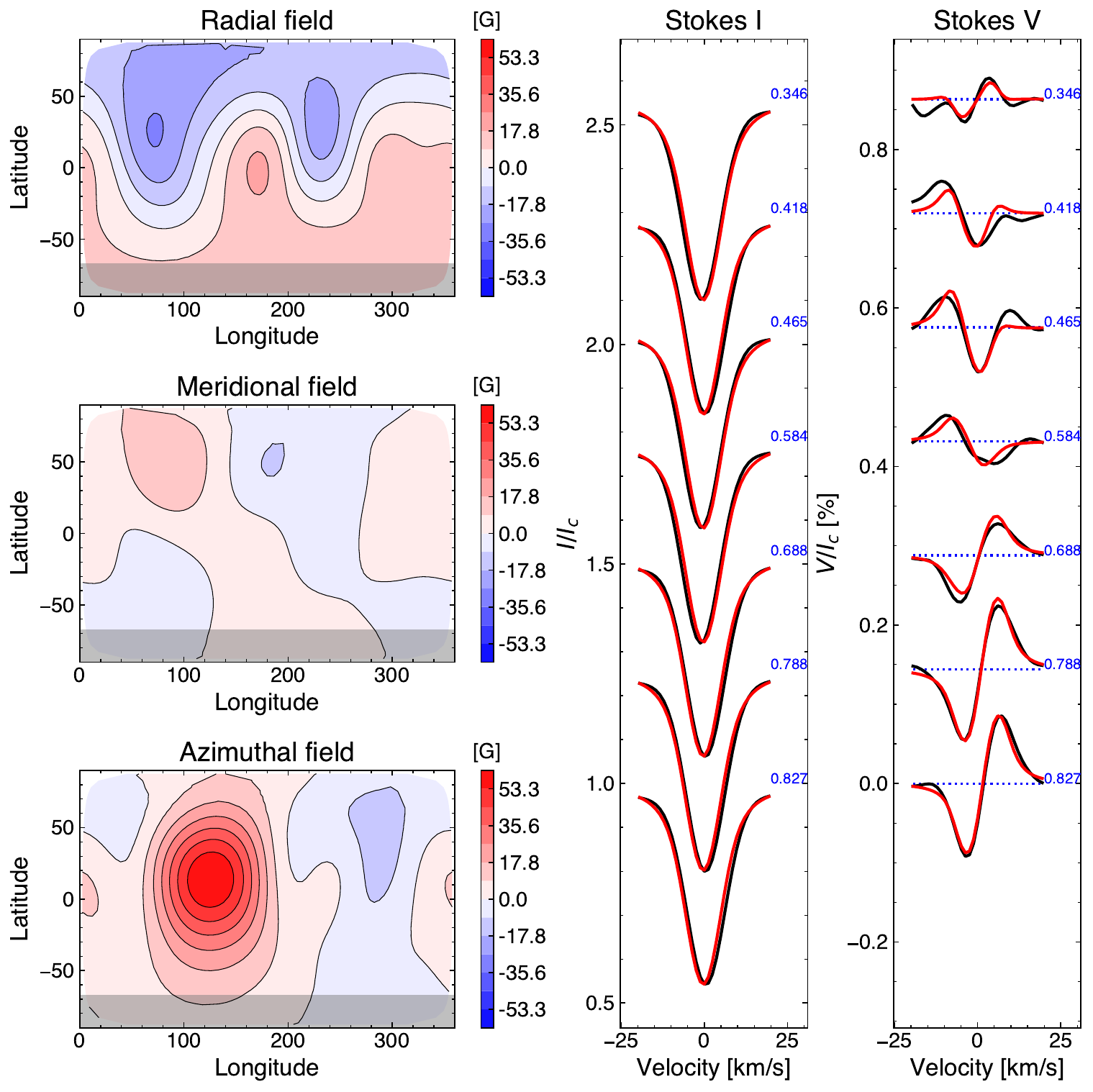}
    \caption{Same as in Fig.~\ref{fig:zdi_133_2020}, but for RSP~177 in 2020.}
    \label{fig:zdi_177_2020}
\end{figure}

\begin{figure}[htbp]
    \centering
    \includegraphics[width=0.5\linewidth]{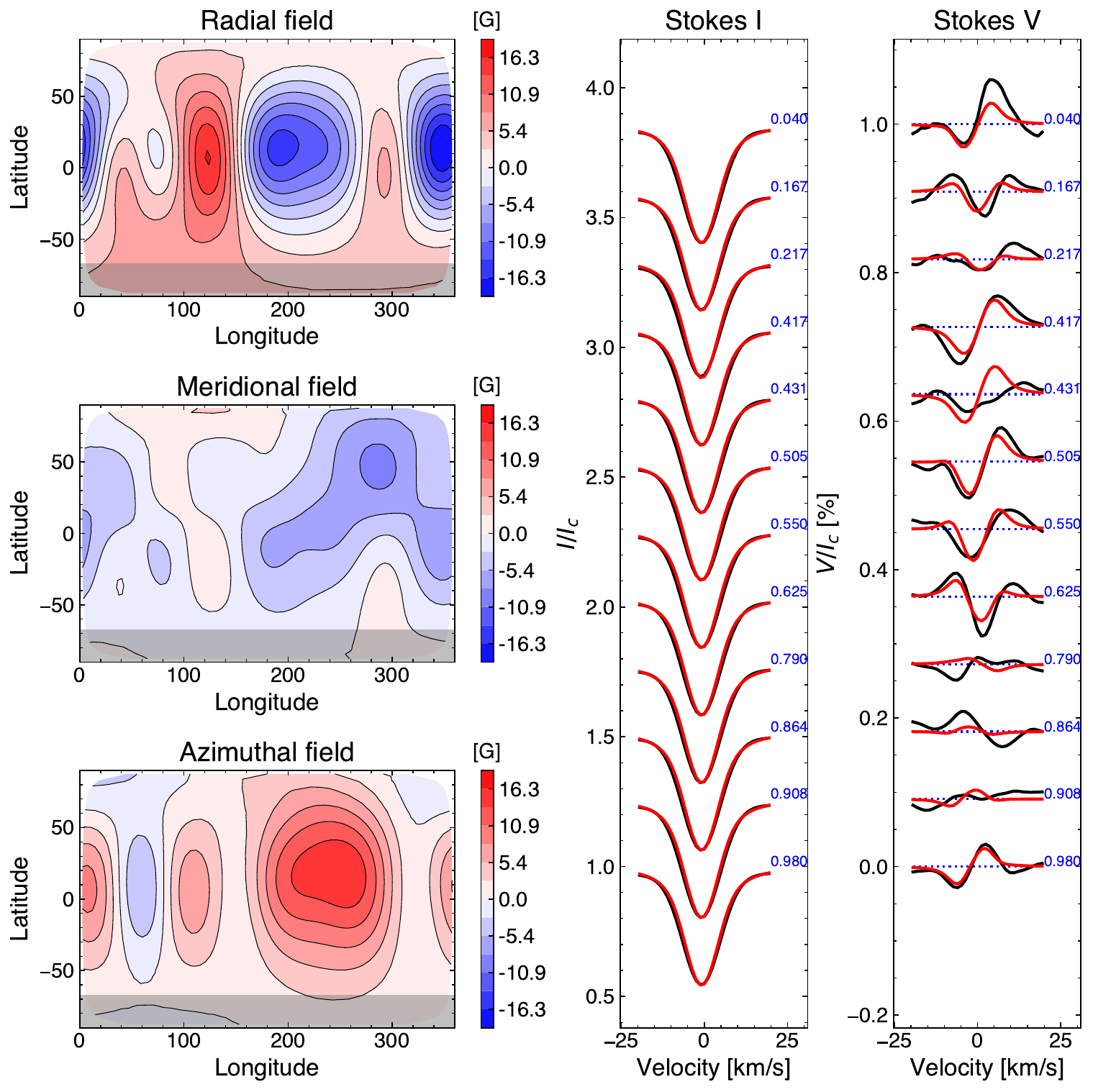}
    \caption{Same as in Fig.~\ref{fig:zdi_133_2020}, but for RSP~177 in 2022.}
    \label{fig:zdi_177_2022}
\end{figure}

\begin{figure}[htbp]
    \centering
    \includegraphics[width=0.5\linewidth]{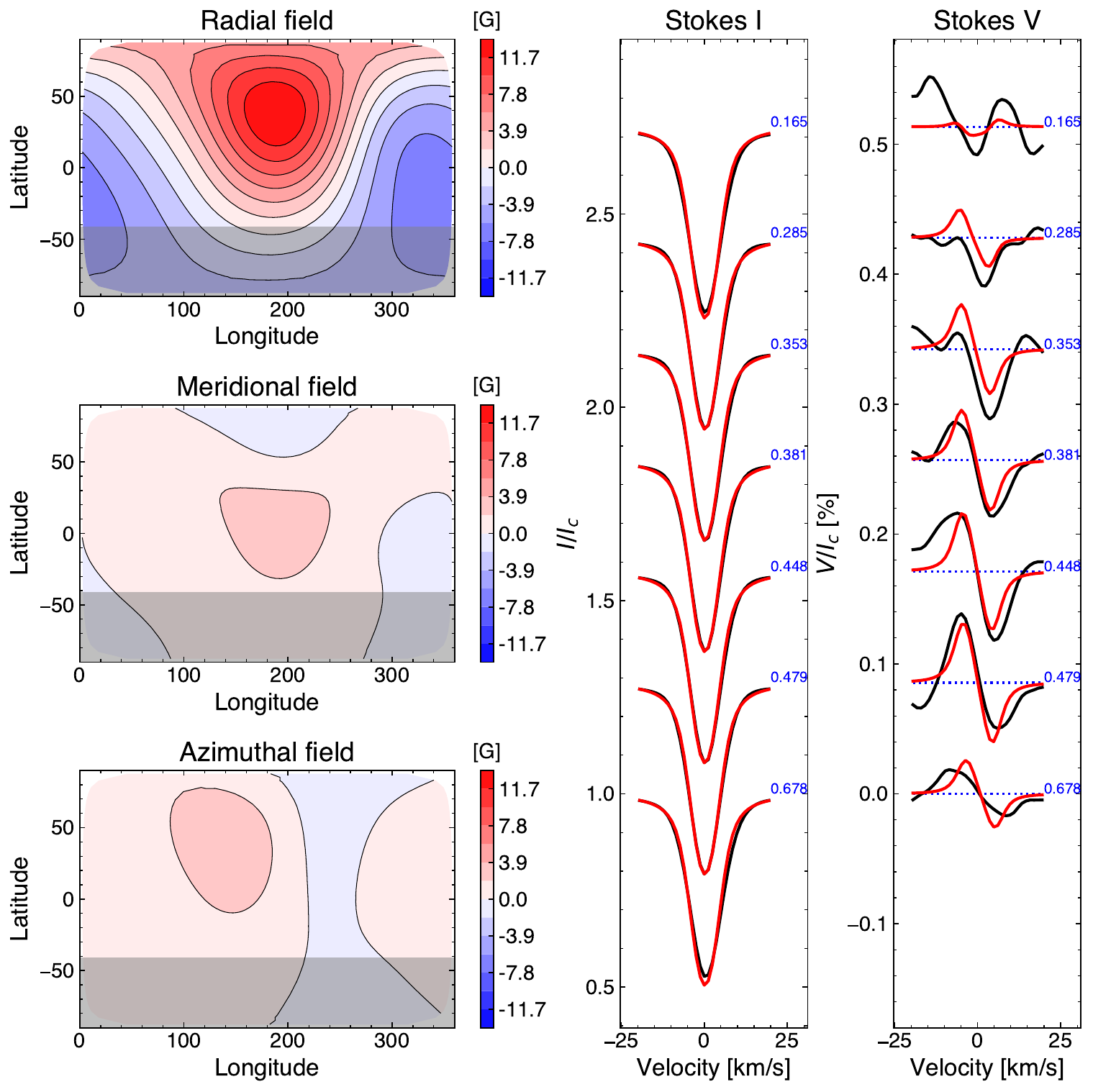}
    \caption{Same as in Fig.~\ref{fig:zdi_133_2020}, but for RSP~198 in 2020.}
    \label{fig:zdi_198_2020}
\end{figure}

\begin{figure}[htbp]
    \centering
    \includegraphics[width=0.5\linewidth]{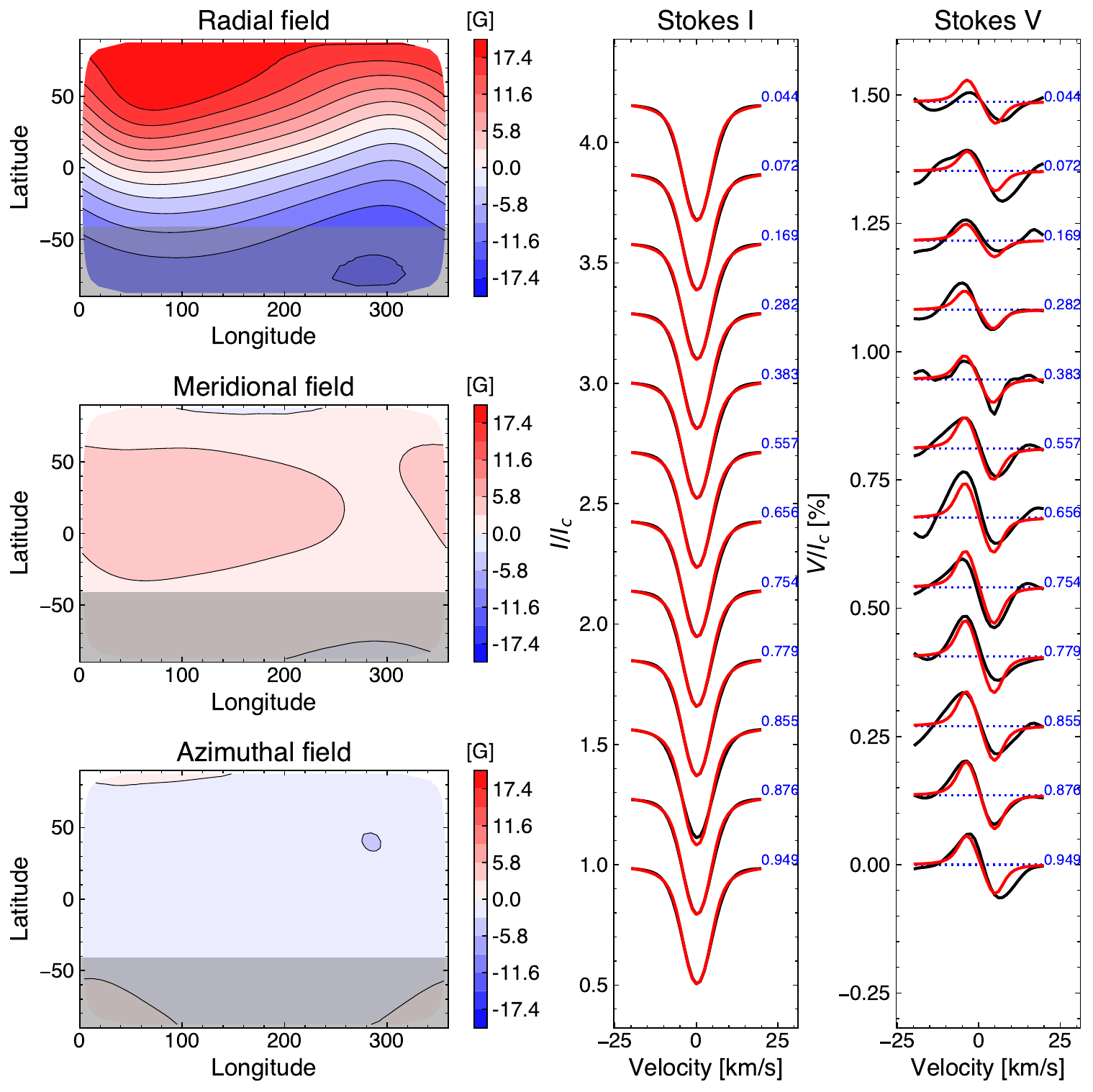}
    \caption{Same as in Fig.~\ref{fig:zdi_133_2020}, but for RSP~198 in 2022.}
    \label{fig:zdi_198_2022}
\end{figure}

\begin{figure}[htbp]
    \centering
    \includegraphics[width=0.5\linewidth]{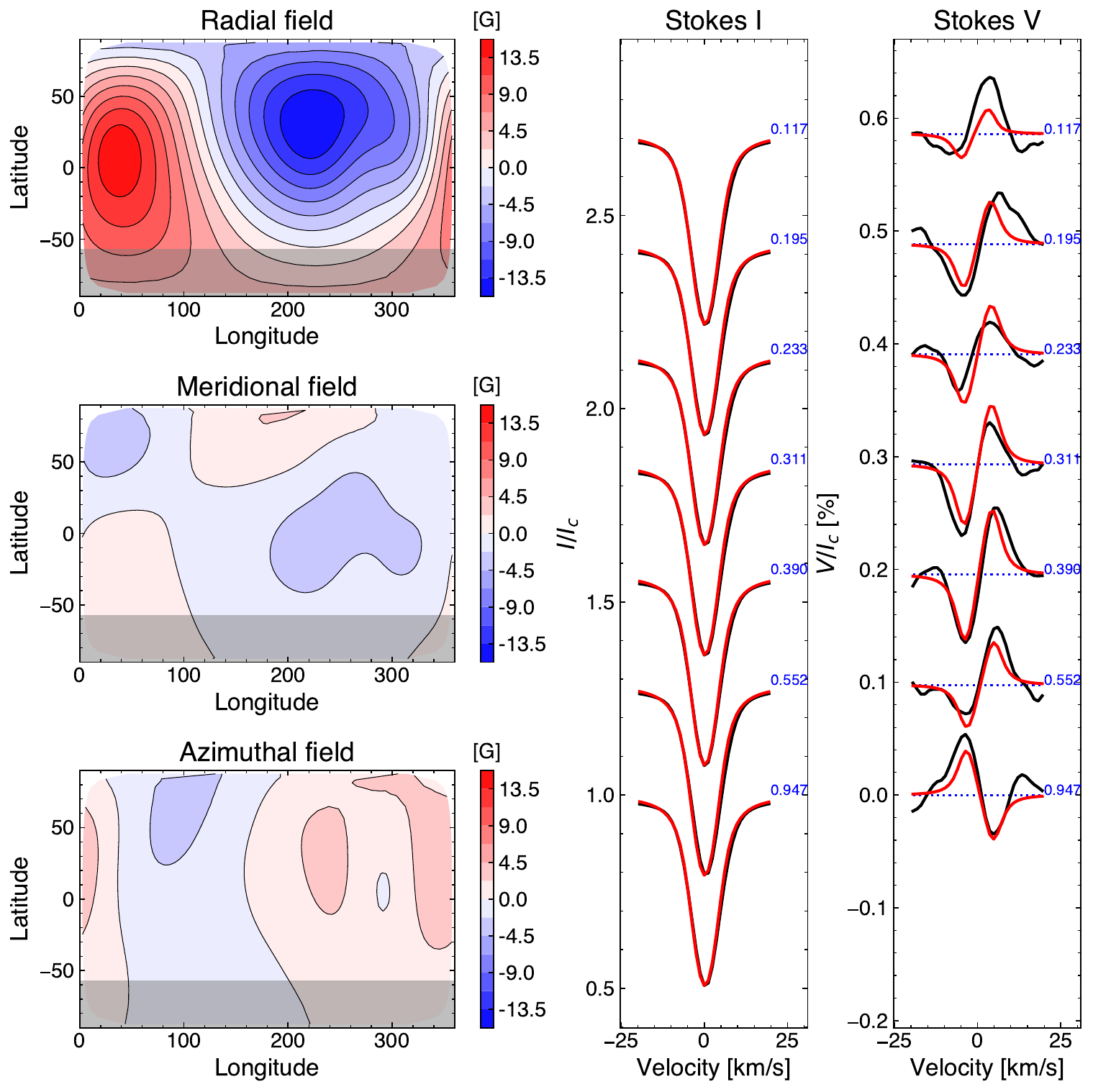}
    \caption{Same as in Fig.~\ref{fig:zdi_133_2020}, but for RSP~216 in 2020.}
    \label{fig:zdi_216_2020}
\end{figure}

\begin{figure}[htbp]
    \centering
    \includegraphics[width=0.5\linewidth]{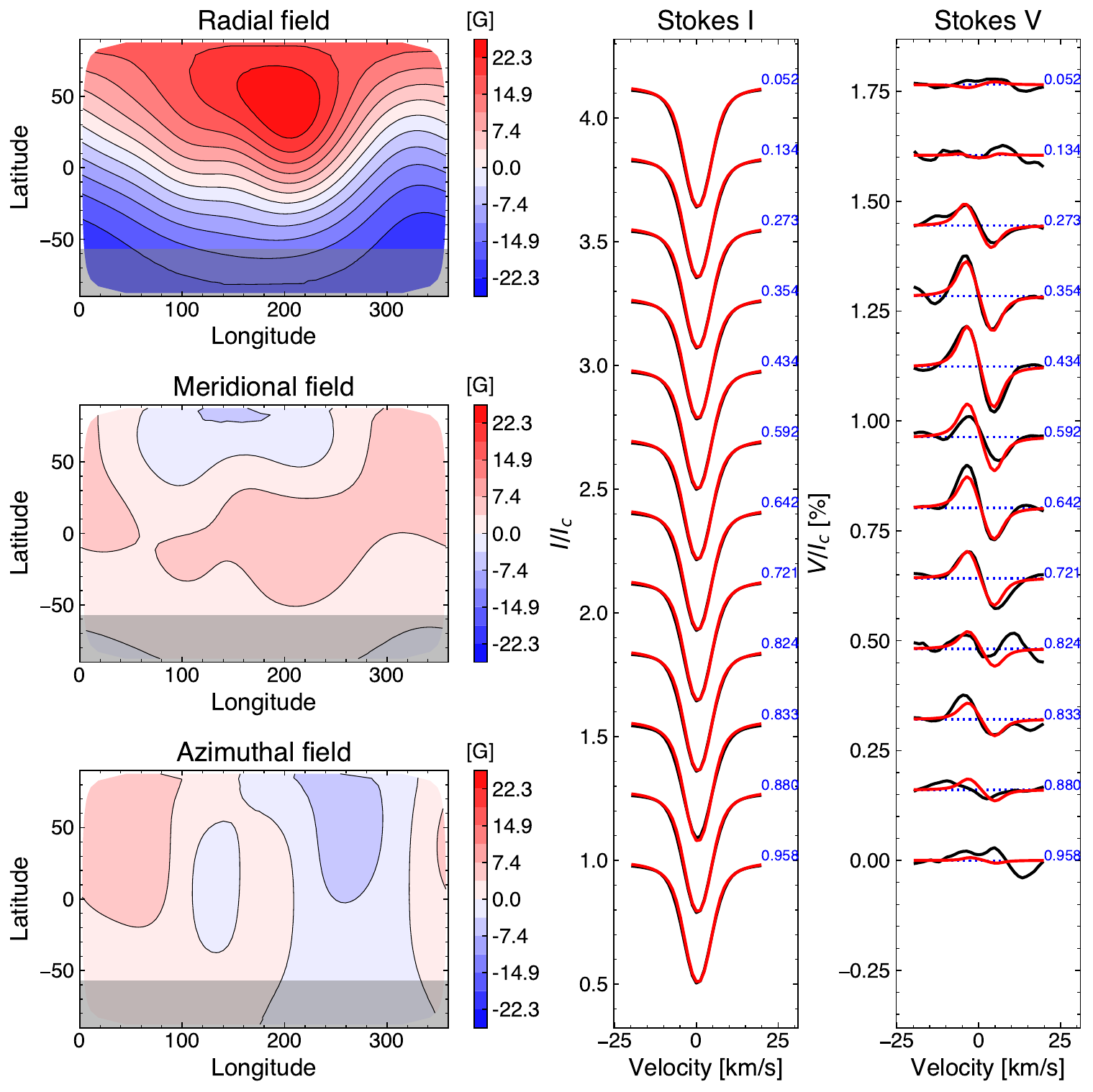}
    \caption{Same as in Fig.~\ref{fig:zdi_133_2020}, but for RSP~216 in 2022.}
    \label{fig:zdi_216_2022}
\end{figure}

\begin{figure}[htbp]
    \centering
    \includegraphics[width=0.5\linewidth]{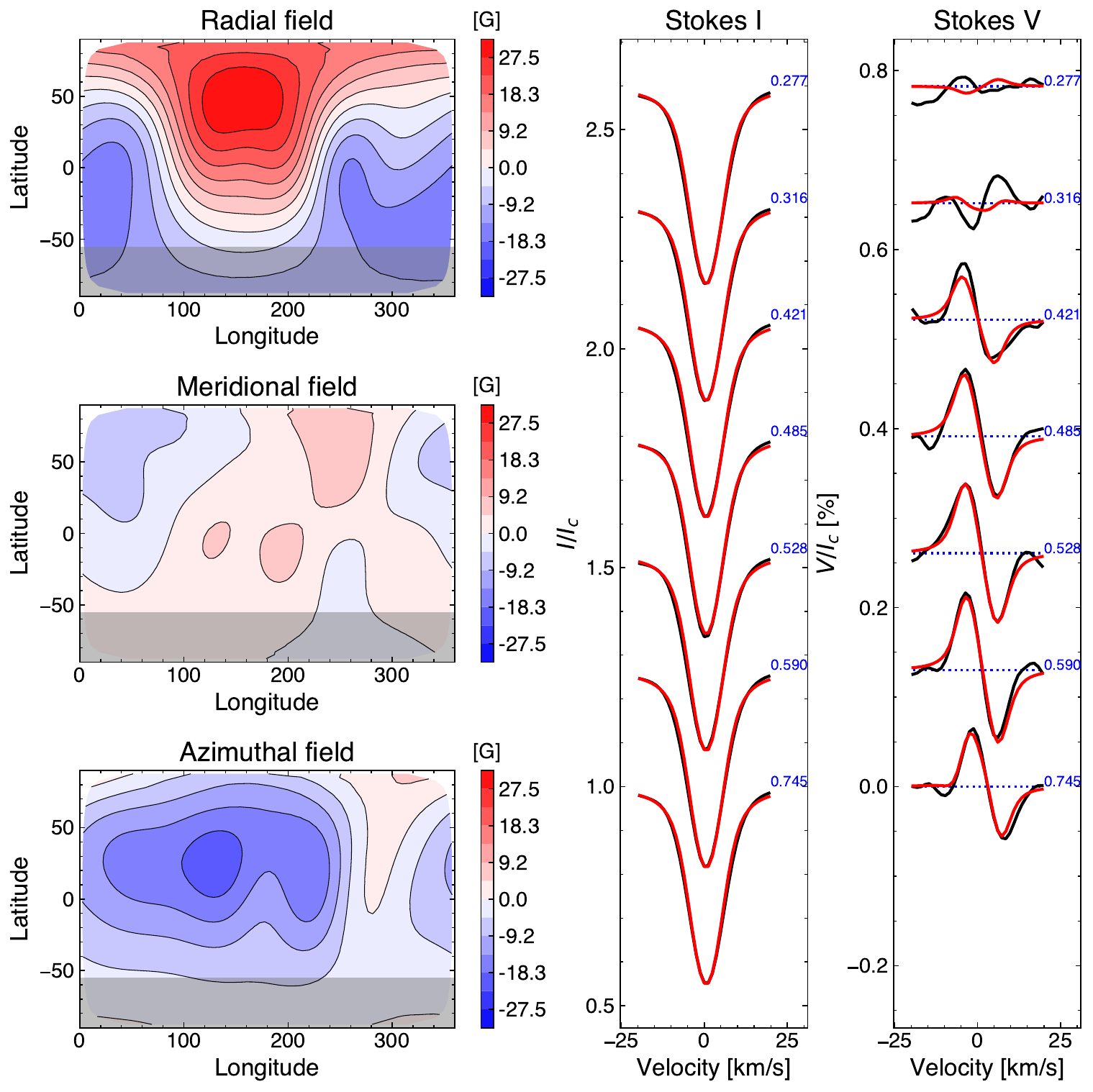}
    \caption{Same as in Fig.~\ref{fig:zdi_133_2020}, but for RSP~225 in 2020.}
    \label{fig:zdi_225_2020}
\end{figure}

\begin{figure}[htbp]
    \centering
    \includegraphics[width=0.5\linewidth]{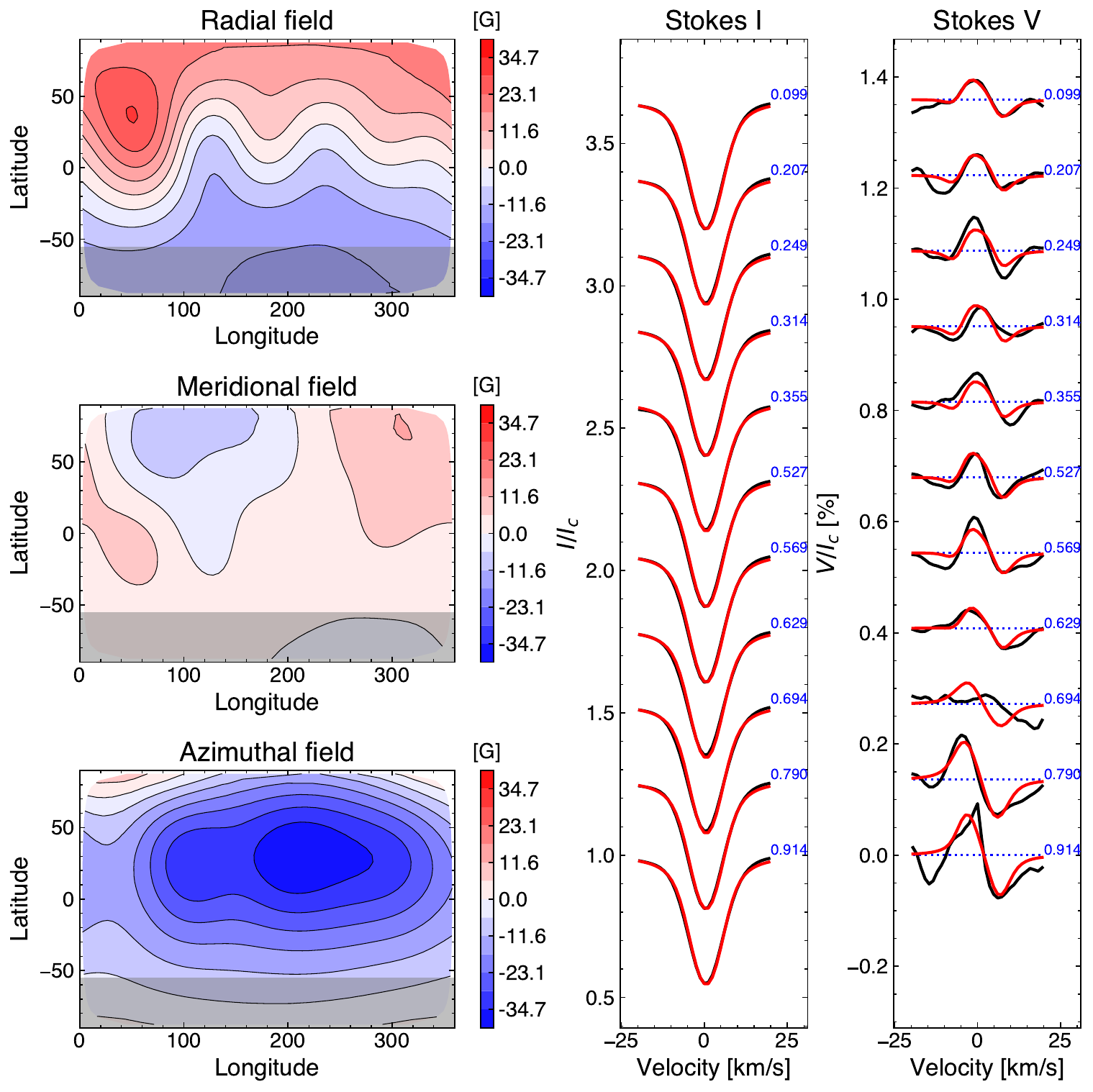}
    \caption{Same as in Fig.~\ref{fig:zdi_133_2020}, but for RSP~225 in 2022.}
    \label{fig:zdi_225_2022}
\end{figure}

\begin{figure}[htbp]
    \centering
    \includegraphics[width=0.5\linewidth]{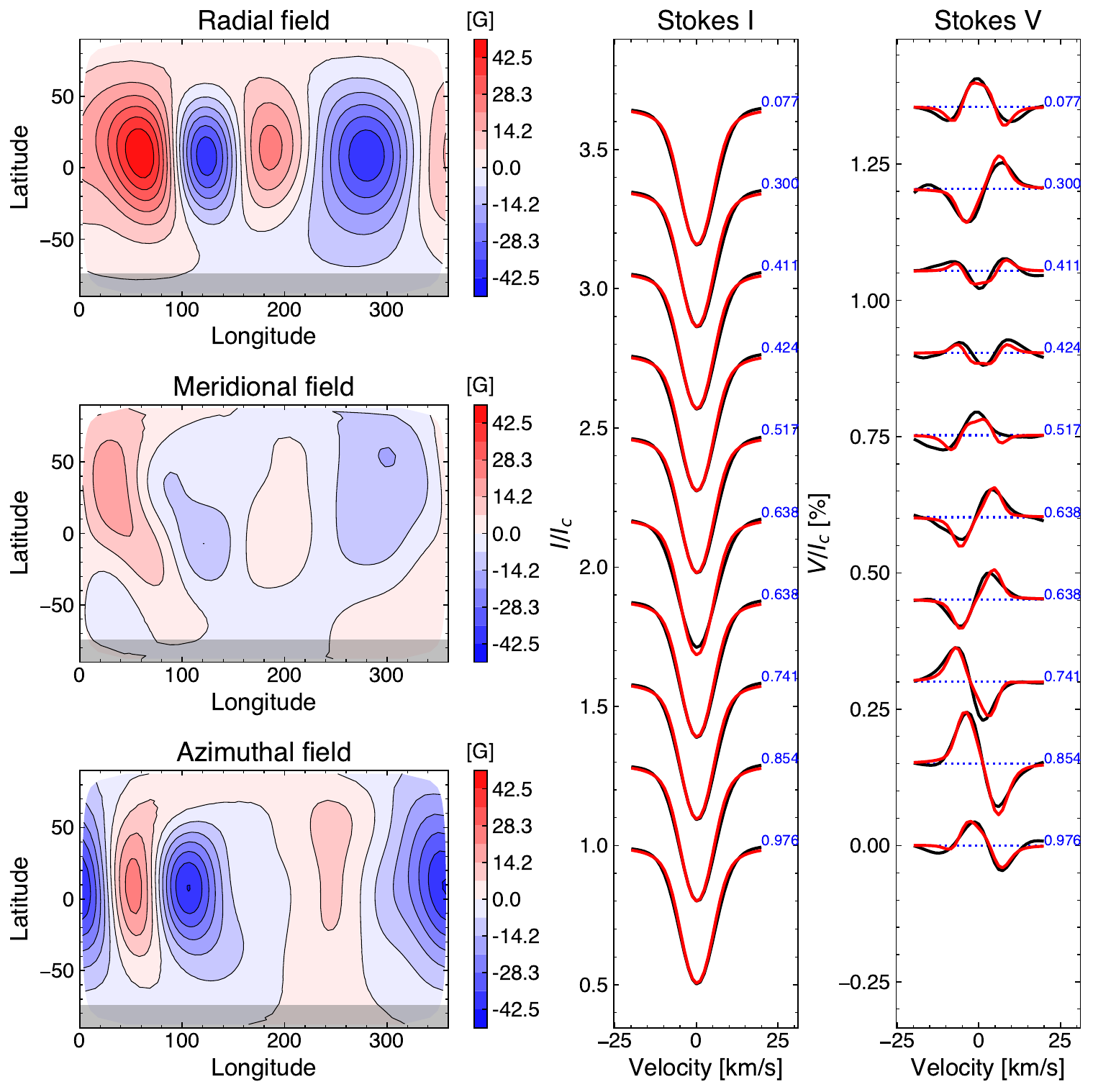}
    \caption{Same as in Fig.~\ref{fig:zdi_133_2020}, but for RSP~227 in 2022.}
    \label{fig:zdi_227_2020}
\end{figure}

\begin{figure}[htbp]
    \centering
    \includegraphics[width=0.5\linewidth]{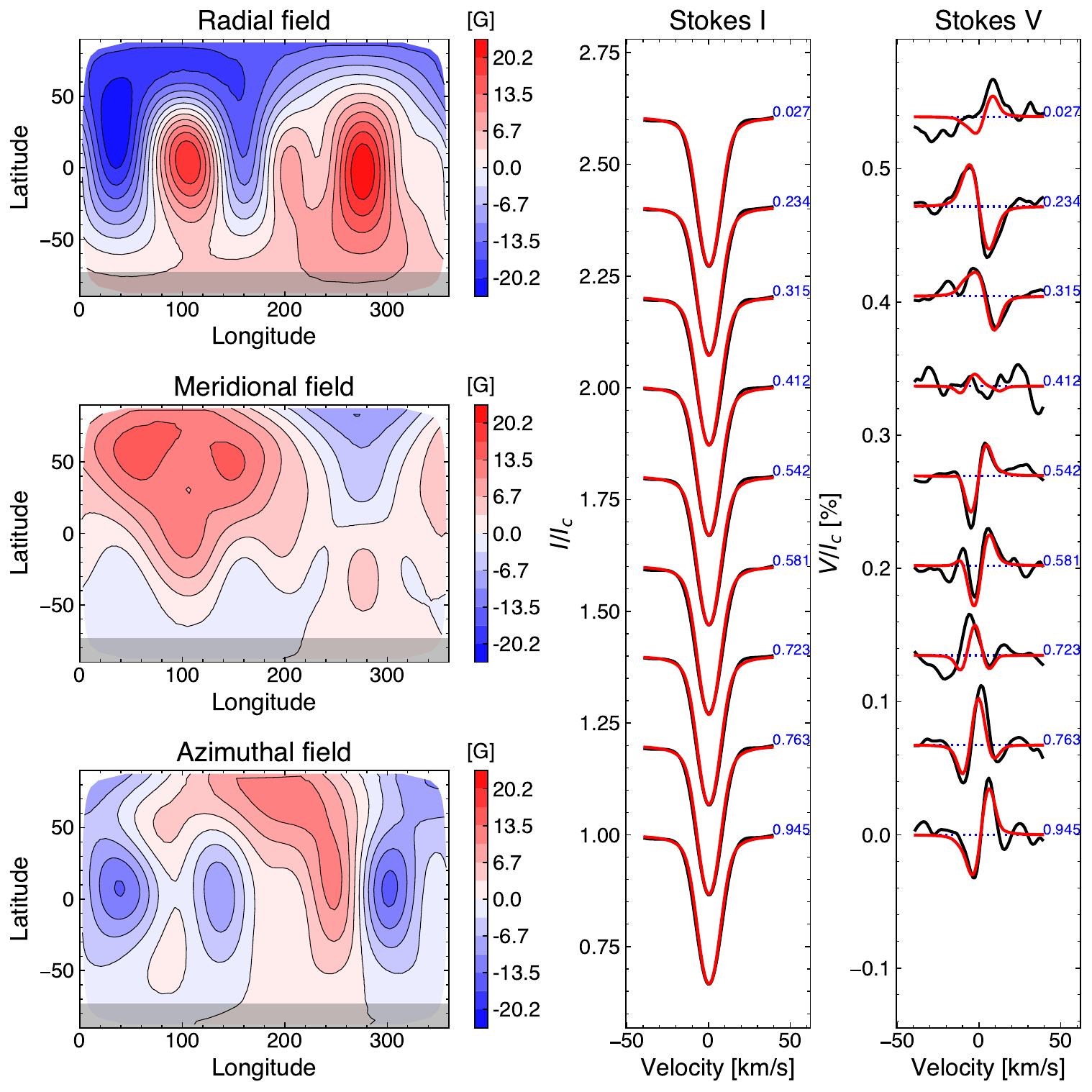}
    \caption{Same as in Fig.~\ref{fig:zdi_133_2020}, but for RSP~233 in 2020.}
    \label{fig:zdi_233_2020}
\end{figure}

\begin{figure}[htbp]
    \centering
    \includegraphics[width=0.5\linewidth]{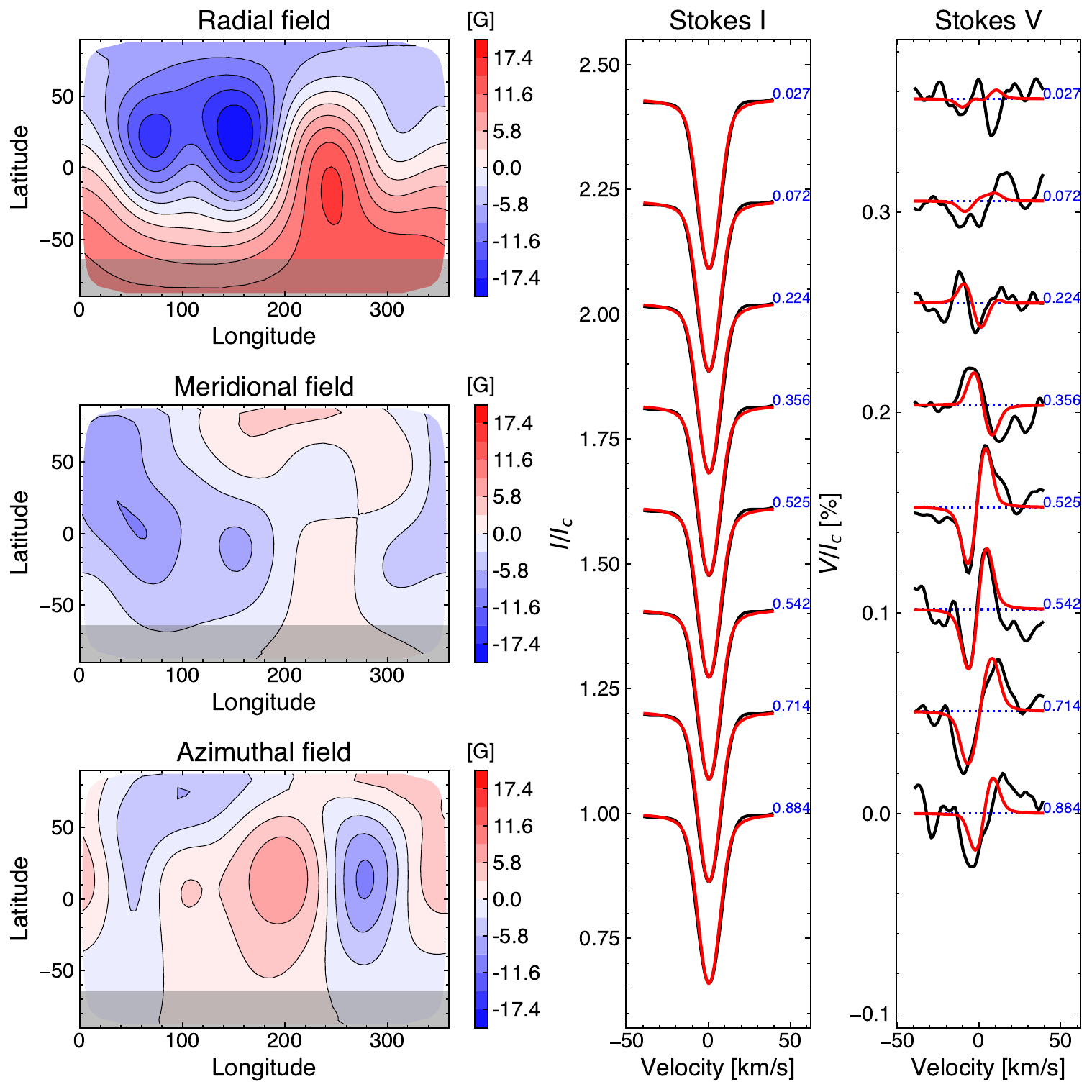}
    \caption{Same as in Fig.~\ref{fig:zdi_133_2020}, but for RSP~340 in 2020.}
    \label{fig:zdi_340_2020}
\end{figure}

\begin{figure}[htbp]
    \centering
    \includegraphics[width=0.5\linewidth]{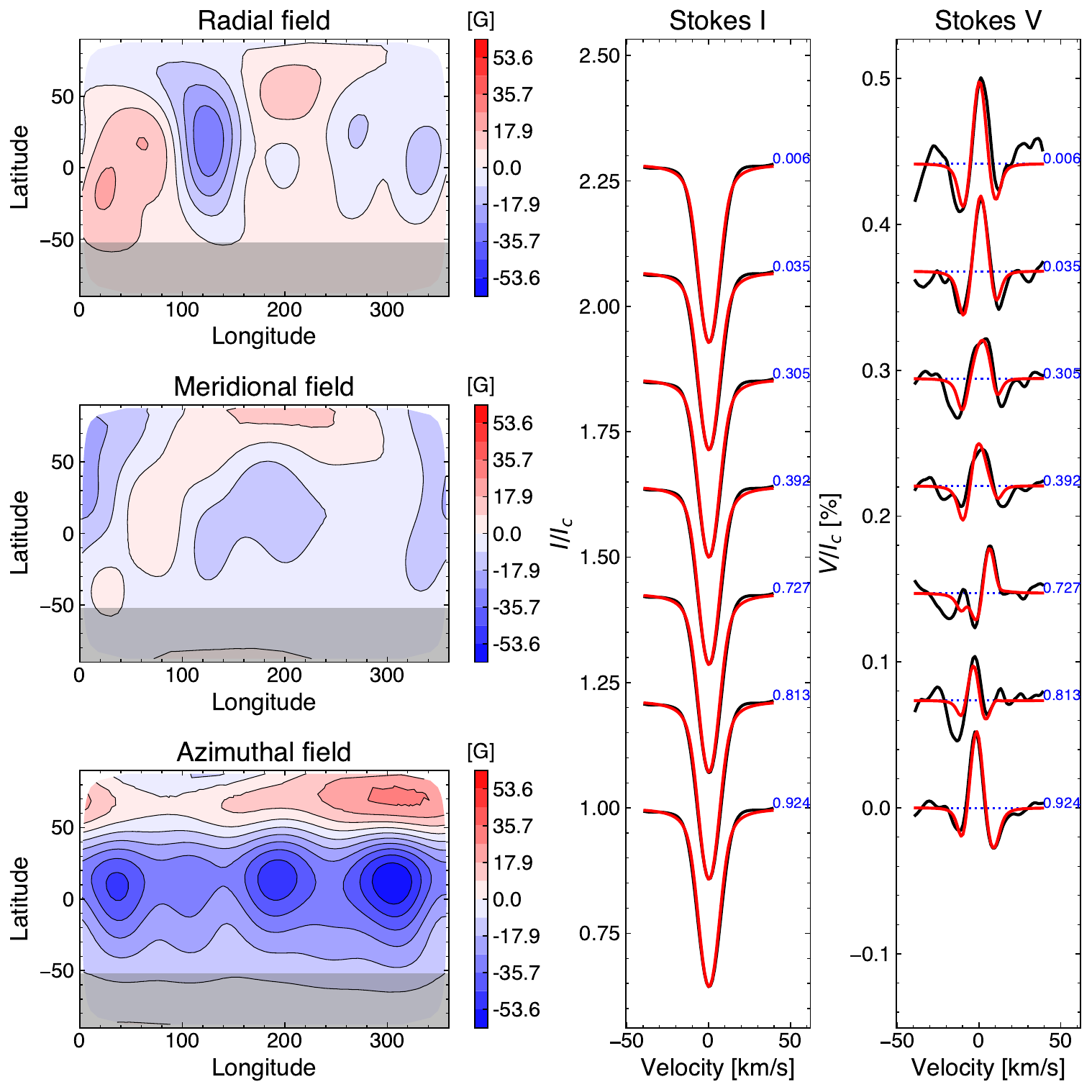}
    \caption{Same as in Fig.~\ref{fig:zdi_133_2020}, but for RSP~344 in 2020.}
    \label{fig:zdi_344_2020}
\end{figure}

\begin{figure}[htbp]
    \centering
    \includegraphics[width=0.5\linewidth]{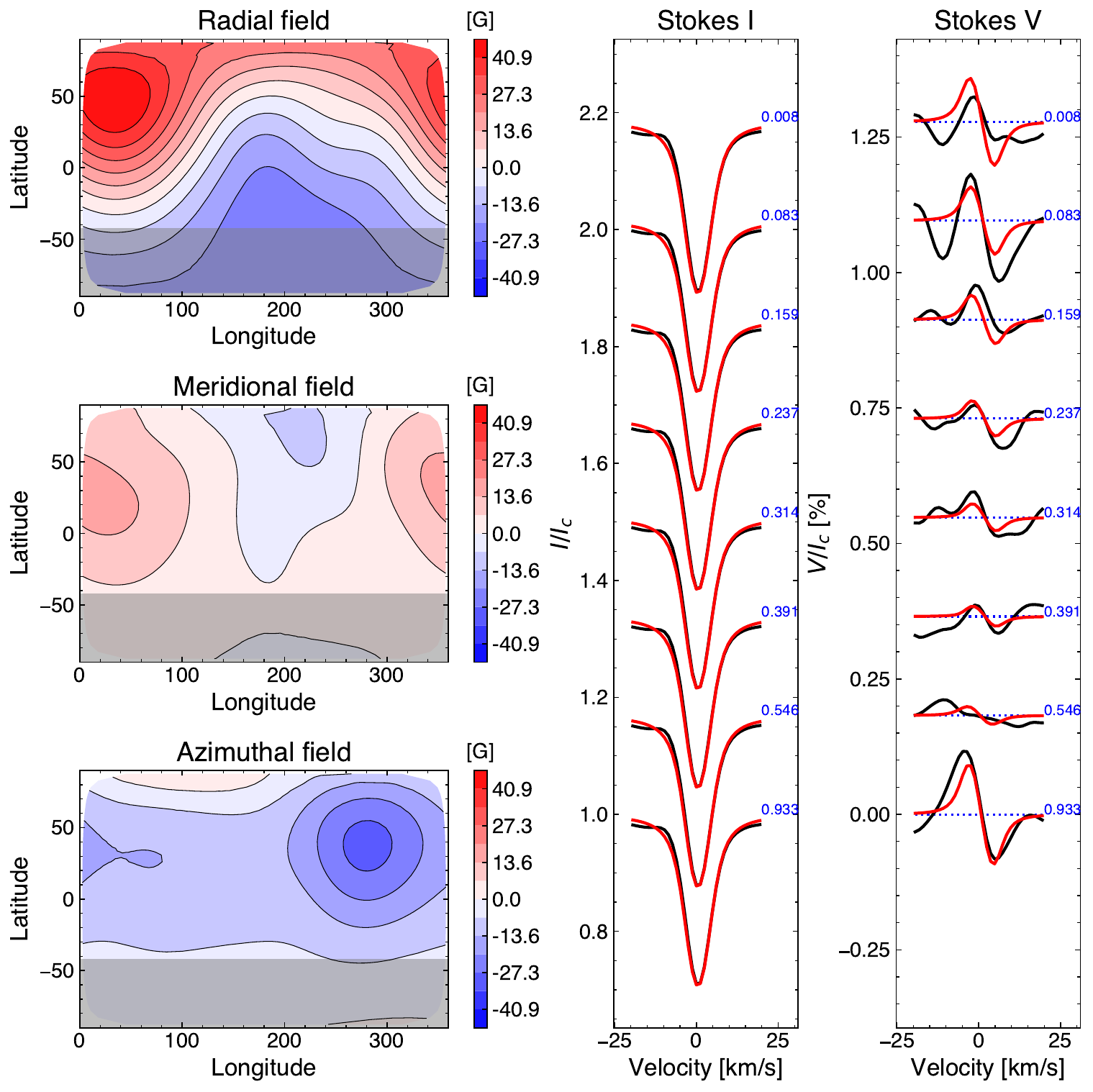}
    \caption{Same as in Fig.~\ref{fig:zdi_133_2020}, but for RSP~409 in 2020.}
    \label{fig:zdi_409_2020}
\end{figure}

\begin{figure}[htbp]
    \centering
    \includegraphics[width=0.5\linewidth]{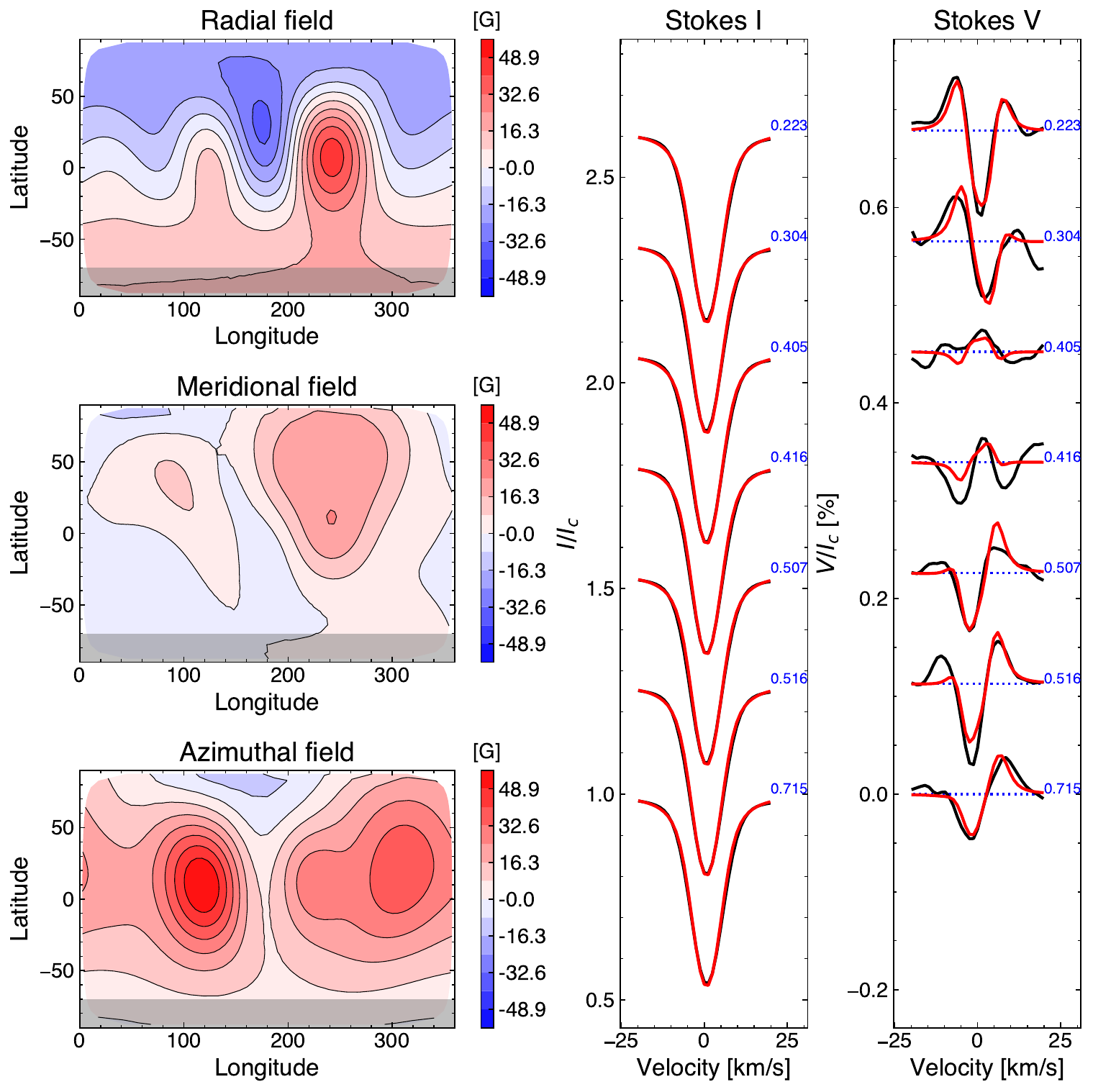}
    \caption{Same as in Fig.~\ref{fig:zdi_133_2020}, but for RSP~429 in 2020.}
    \label{fig:zdi_429_2020}
\end{figure}

\begin{figure}[htbp]
    \centering
    \includegraphics[width=0.5\linewidth]{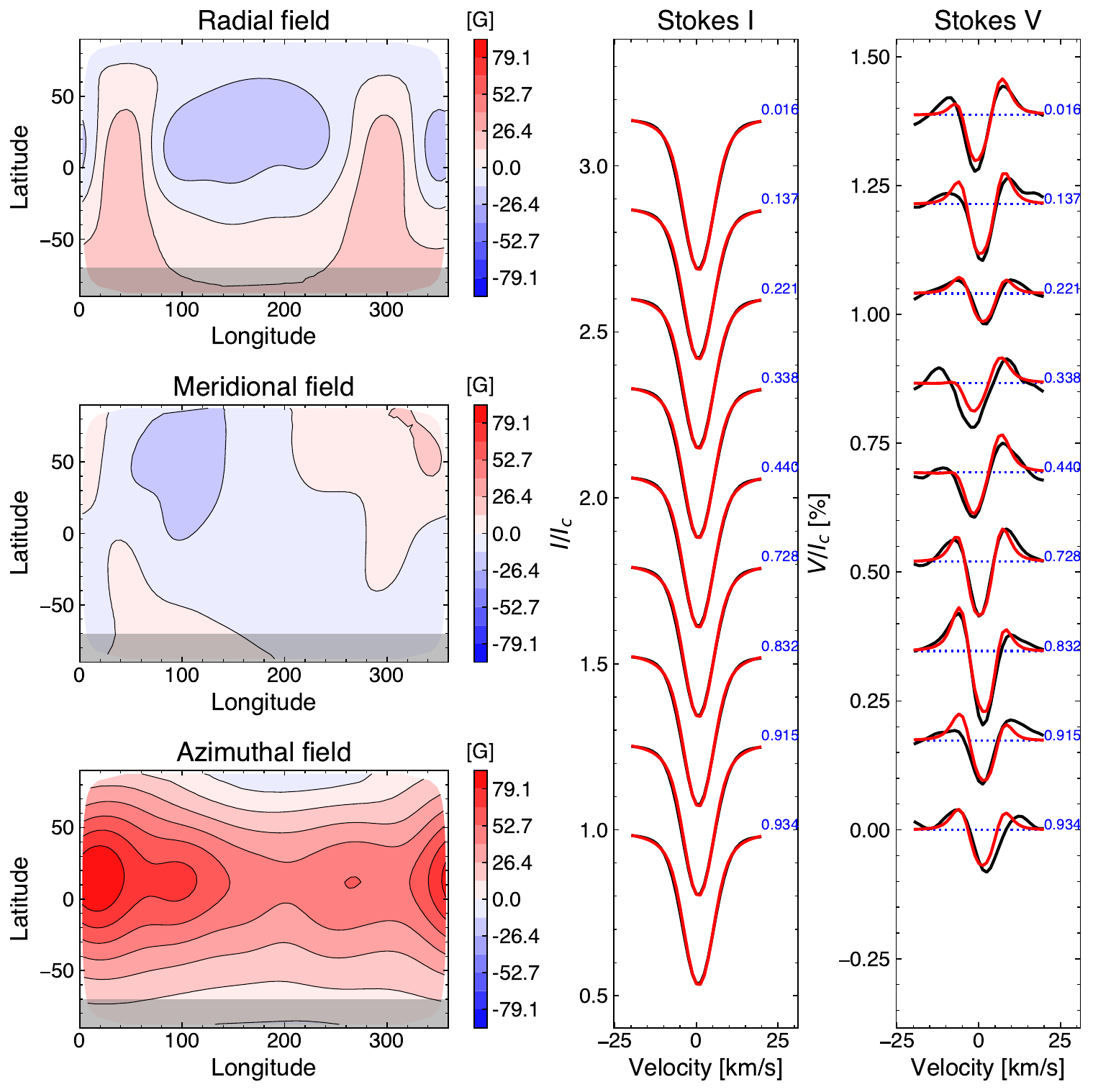}
    \caption{Same as in Fig.~\ref{fig:zdi_133_2020}, but for RSP~429 in 2022.}
    \label{fig:zdi_429_2022}
\end{figure}

\begin{figure}[htbp]
    \centering
    \includegraphics[width=0.5\linewidth]{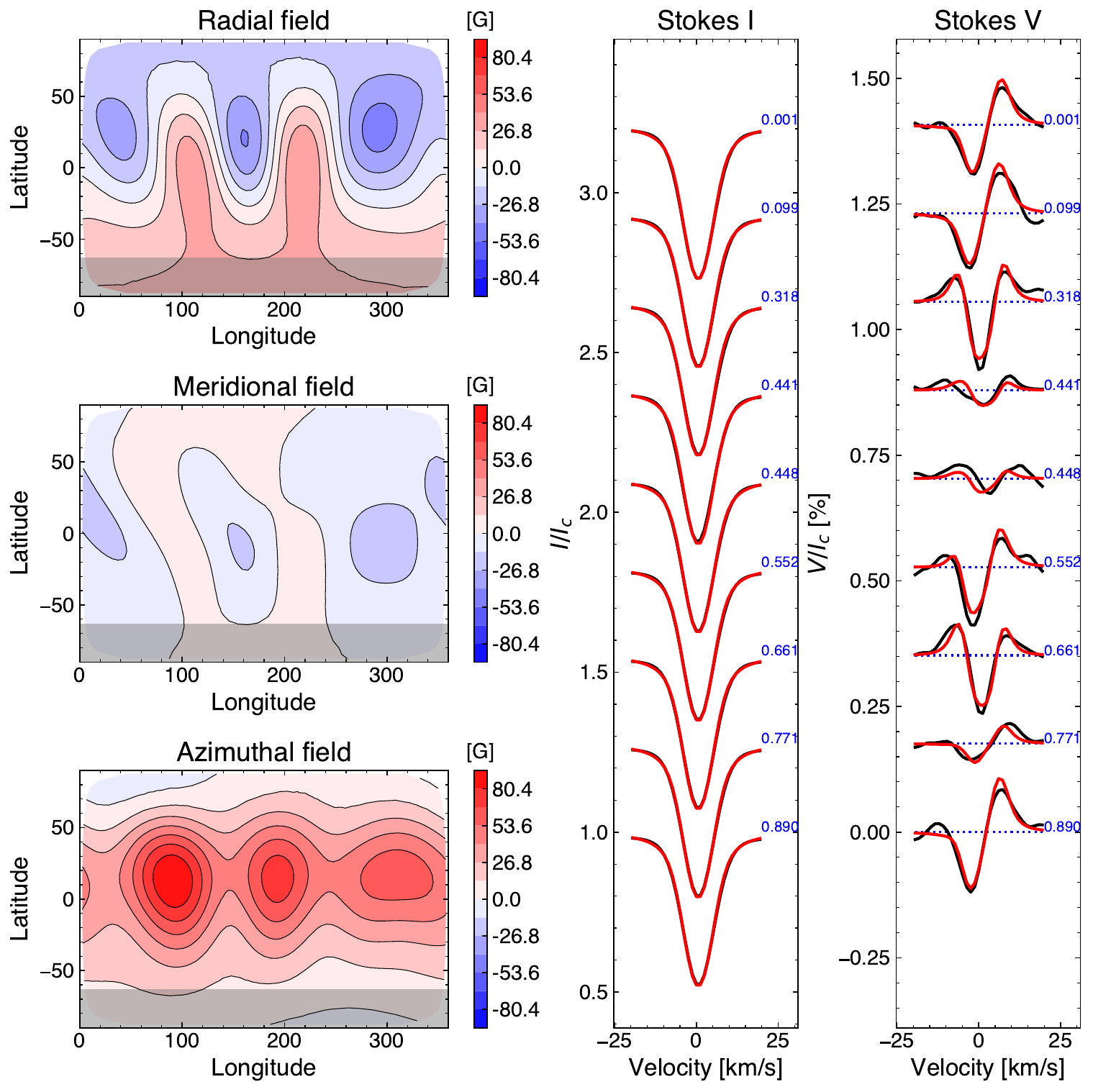}
    \caption{Same as in Fig.~\ref{fig:zdi_133_2020}, but for RSP~439 in 2022.}
    \label{fig:zdi_439_2020}
\end{figure}

\begin{figure}[htbp]
    \centering
    \includegraphics[width=0.5\linewidth]{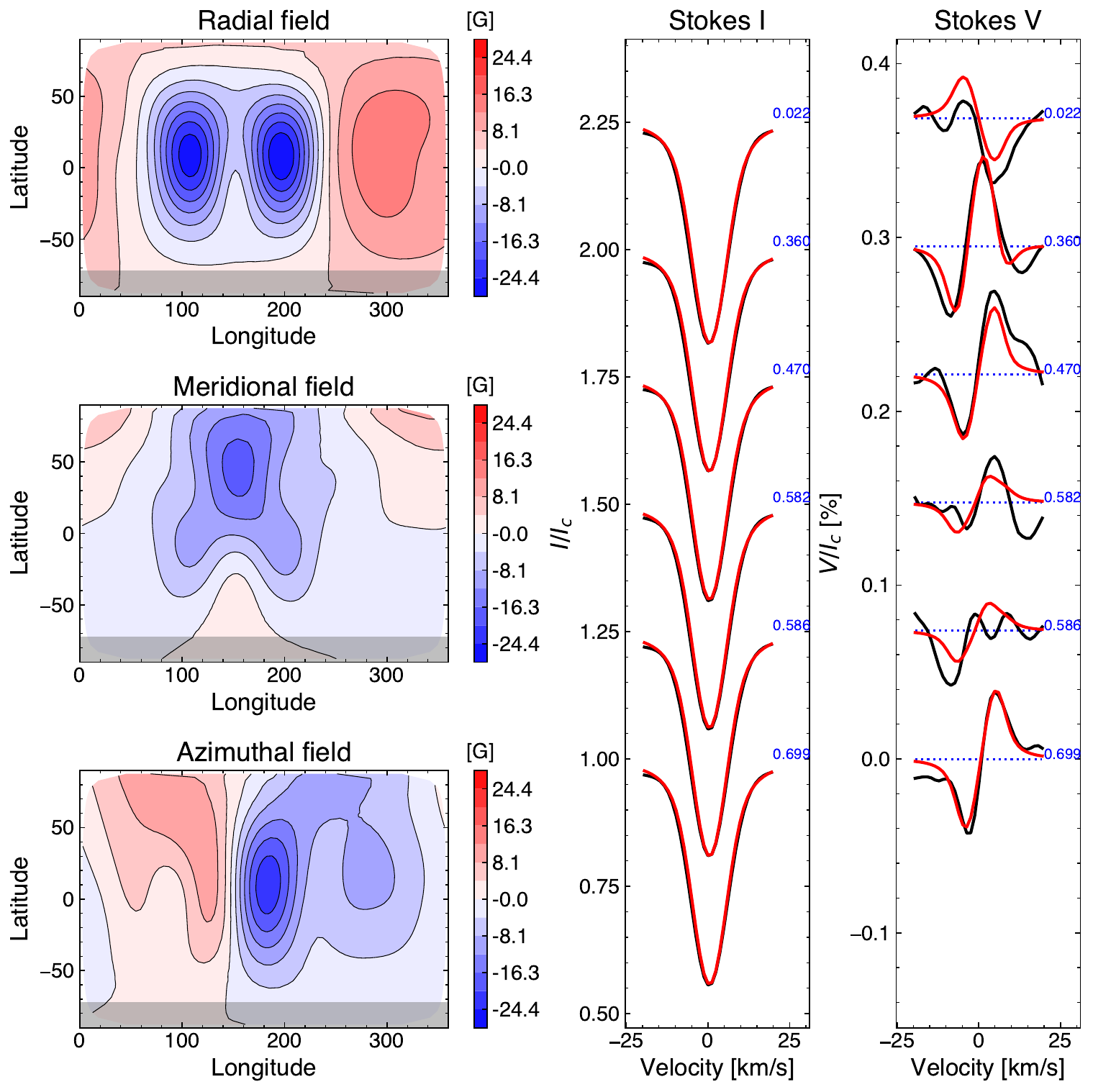}
    \caption{Same as in Fig.~\ref{fig:zdi_133_2020}, but for RSP~440 in 2020.}
    \label{fig:zdi_440_2020}
\end{figure}

\begin{figure}[htbp]
    \centering
    \includegraphics[width=0.5\linewidth]{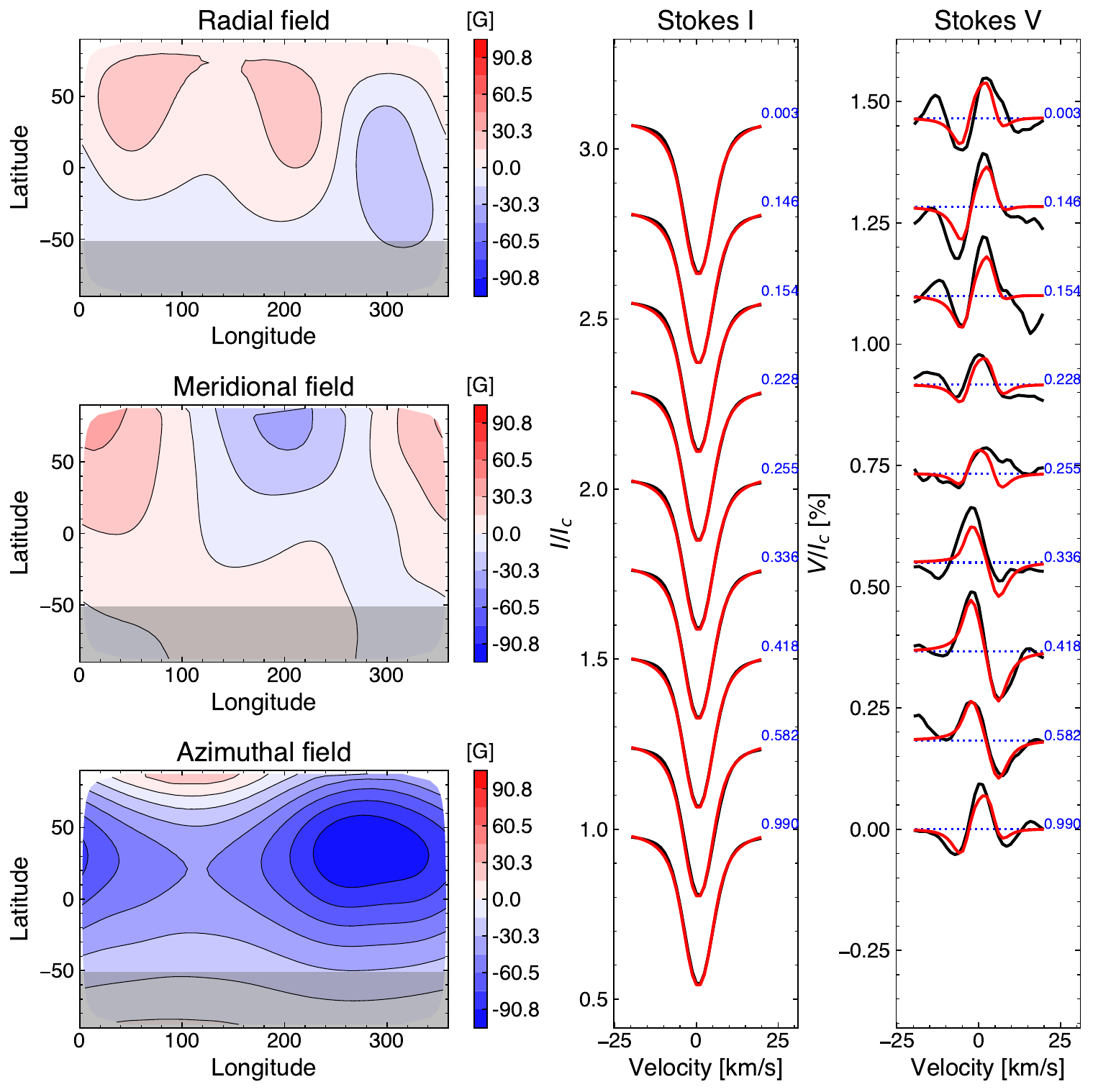}
    \caption{Same as in Fig.~\ref{fig:zdi_133_2020}, but for RSP~571 in 2020.}
    \label{fig:zdi_571_2020}
\end{figure}

\begin{figure}[htbp]
    \centering
    \includegraphics[width=0.5\linewidth]{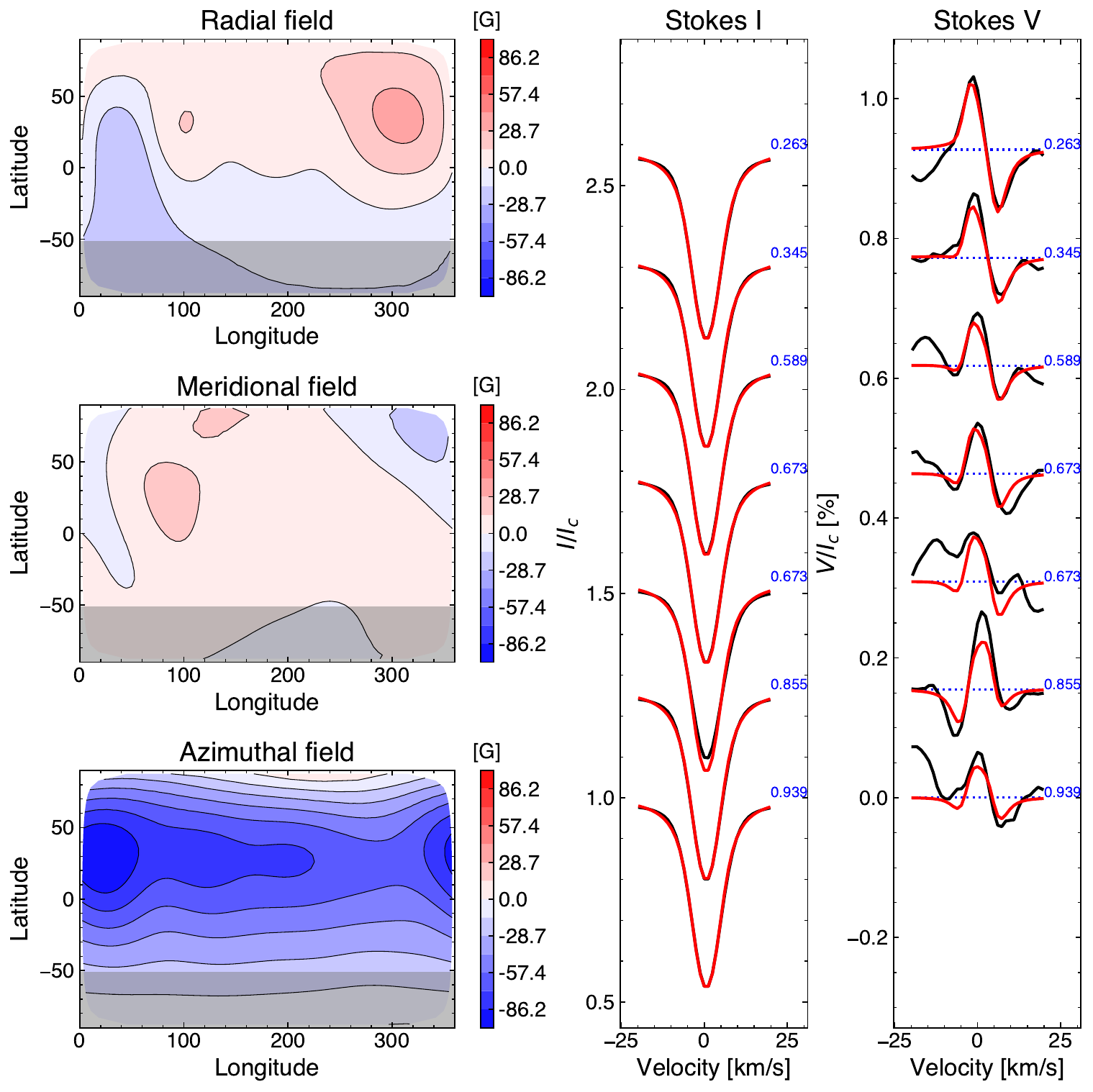}
    \caption{Same as in Fig.~\ref{fig:zdi_133_2020}, but for RSP~571 in 2022.}
    \label{fig:zdi_571_2022}
\end{figure}

\begin{figure}[htbp]
    \centering
    \includegraphics[width=0.5\linewidth]{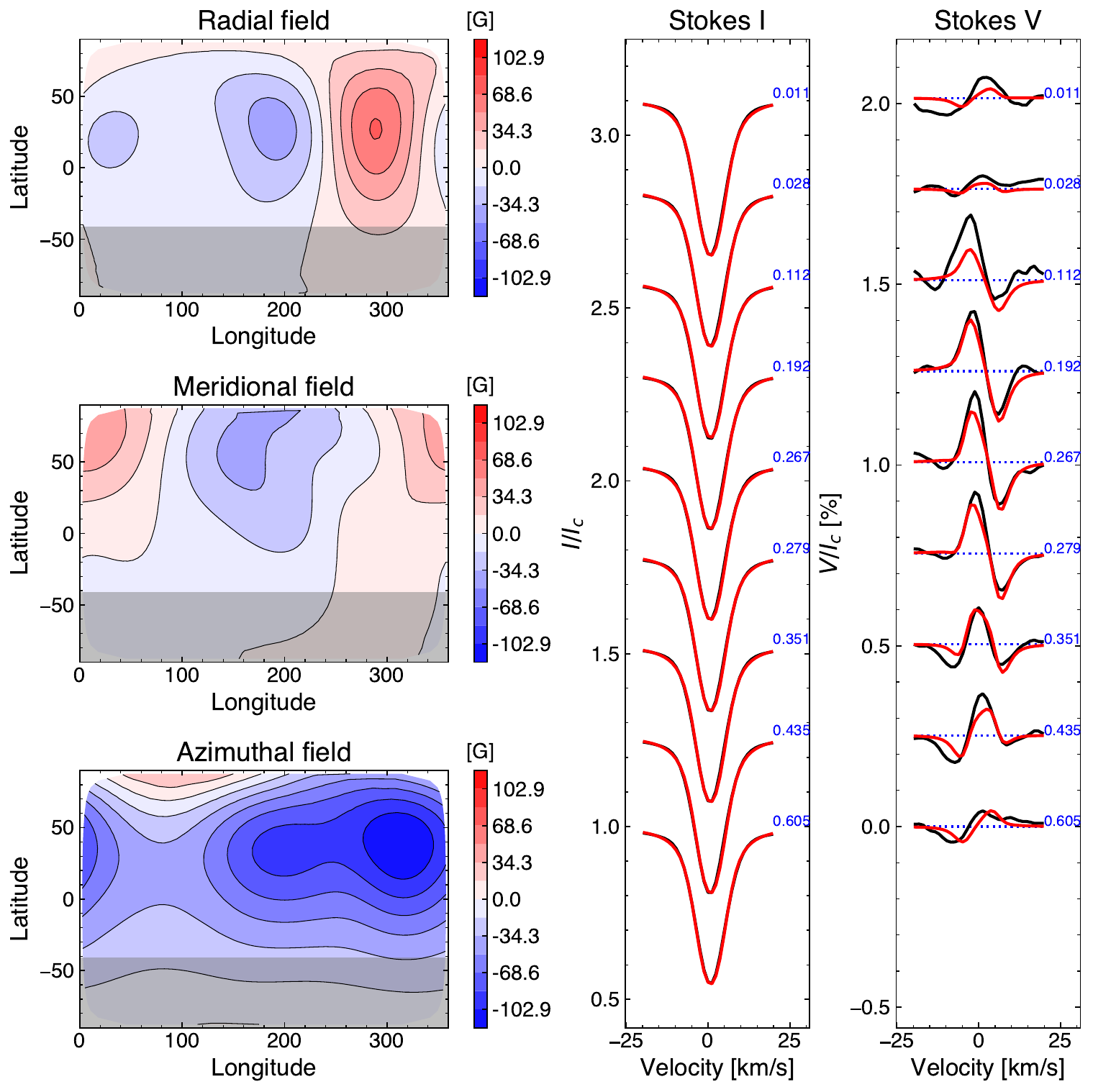}
    \caption{Same as in Fig.~\ref{fig:zdi_133_2020}, but for RSP~587 in 2020.}
    \label{fig:zdi_587_2020}
\end{figure}

\begin{figure}[htbp]
    \centering
    \includegraphics[width=0.5\linewidth]{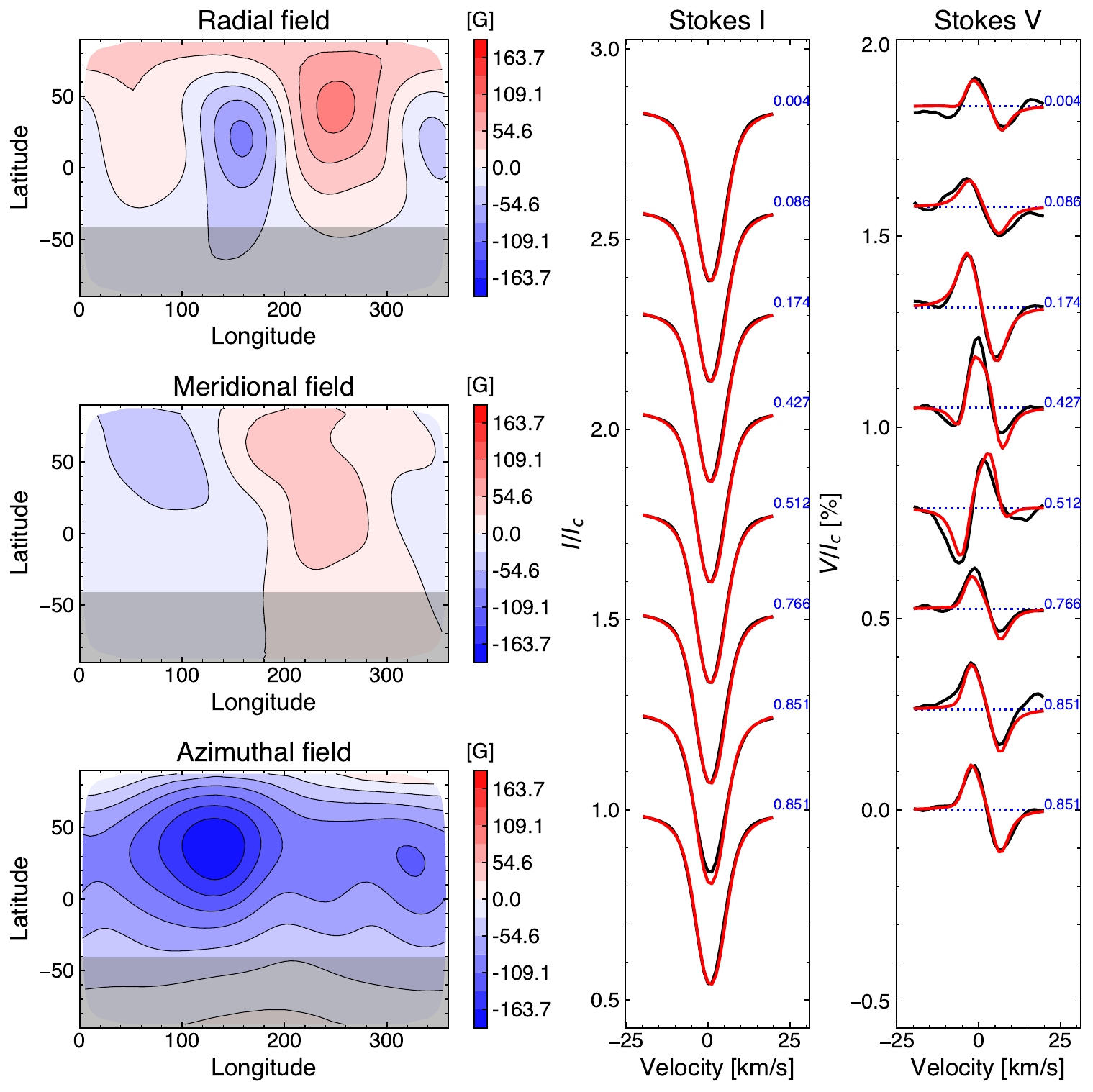}
    \caption{Same as in Fig.~\ref{fig:zdi_133_2020}, but for RSP~587 in 2022.}
    \label{fig:zdi_587_2022}
\end{figure}

\begin{figure}[htbp]
    \centering
    \includegraphics[width=0.5\linewidth]{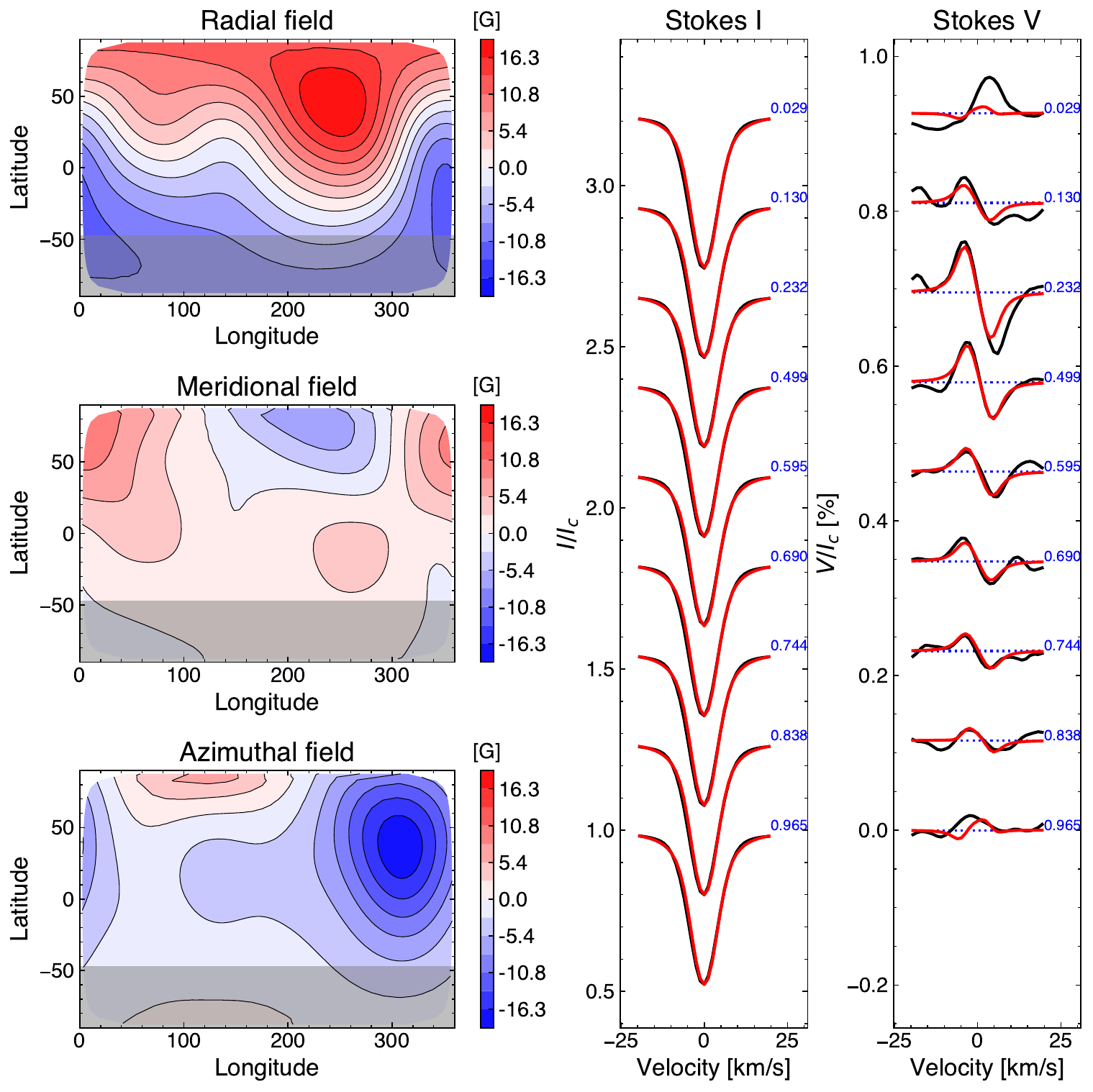}
    \caption{Same as in Fig.~\ref{fig:zdi_133_2020}, but for RSP~68 in 2022.}
    \label{fig:zdi_68_2020}
\end{figure}

\begin{figure}[htbp]
    \centering
    \includegraphics[width=0.5\linewidth]{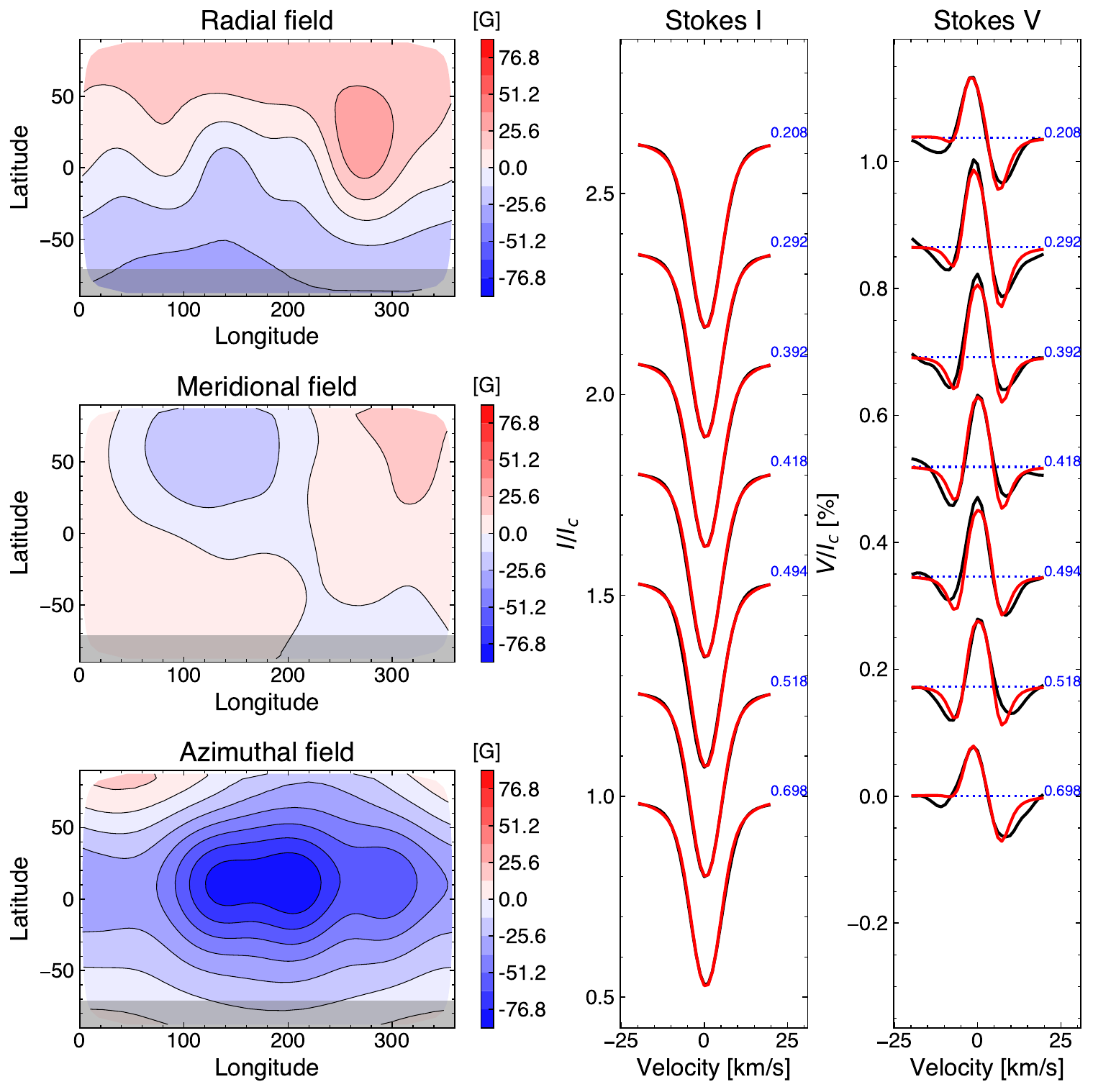}
    \caption{Same as in Fig.~\ref{fig:zdi_133_2020}, but for RSP~95 in 2020.}
    \label{fig:zdi_95_2020}
\end{figure}

\begin{figure}[htbp]
    \centering
    \includegraphics[width=0.5\linewidth]{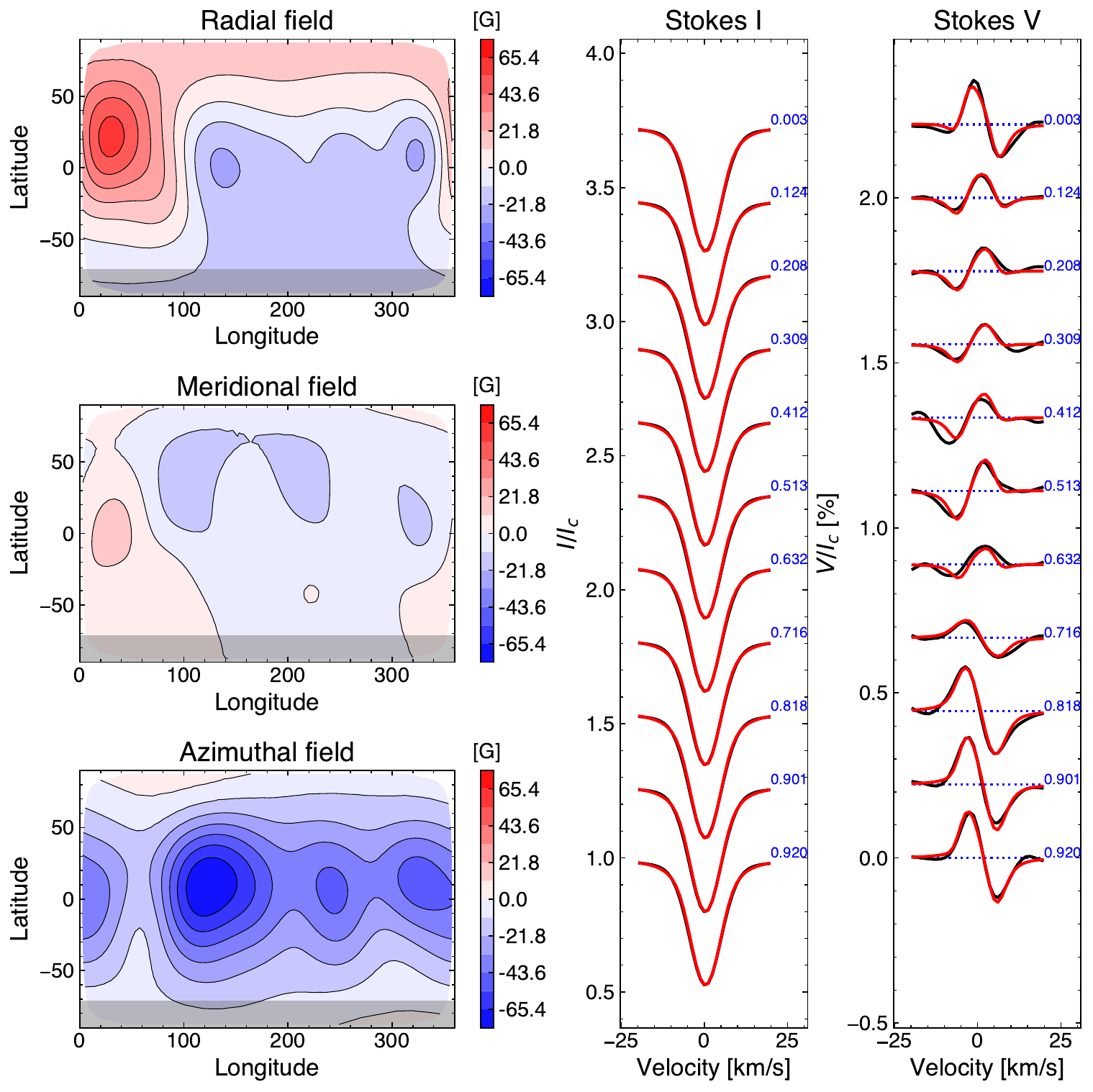}
    \caption{Same as in Fig.~\ref{fig:zdi_133_2020}, but for RSP~95 in 2022.}
    \label{fig:zdi_95_2022}
\end{figure}

Figures~\ref{fig:zdi_133_2020}--\ref{fig:zdi_95_2022} in this section show the reconstructed ZDI maps for all the Hyades targets in our sample. 

\clearpage

\bibliography{main}{}
\bibliographystyle{aasjournal-compact}

\end{document}